\documentclass[aps,prd,twocolumn,superscriptaddress,nofootinbib,floatfix,longbibliography]{revtex4-2}

\usepackage{amsmath,amssymb,bm}
\usepackage{graphicx}

\newcommand{\dd}{\mathrm{d}}
\newcommand{\emax}{\varepsilon_{\rm max}}
\newcommand{\lz}{\lambda_0}
\newcommand{\wplus}{w_{+}}
\newcommand{\mucur}{\textsc{mucur}}
\newcommand{\tablecomments}[1]{\par\smallskip\begin{minipage}{\linewidth}\footnotesize\raggedright #1\end{minipage}}

\begin{document}

\title{Time-dependent general-relativistic simulations of charged and magnetized tori as fluid counterparts of Vlasov disks in the Wald magnetosphere of Kerr black holes}

\author{Orhan D\"onmez}
\email{orhan.donmez@aum.edu.kw}
\affiliation{College of Engineering and Technology, American University of the Middle East, Kuwait}

\author{G. Mustafa}
\email{gmustafa3828@gmail.com}
\affiliation{Department of Physics, Zhejiang Normal University, Jinhua, Zhejiang 321004, China}

\begin{abstract}
Stationary solutions of the general-relativistic Vlasov equation describe disks of collisionless test charges in the Wald magnetic field of a Kerr black hole, but whether these equilibria are dynamically stable, and how they evolve when perturbed, is not known.
We show that the disks with a single canonical angular momentum have an exact fluid counterpart: a perfect fluid with uniform specific charge and the canonical energy and angular momentum of the particles has the enthalpy $h=\sqrt{1+\zeta^2}$, where $\zeta$ is the meridional momentum of the kinetic problem.
The fluid torus shares the boundary, the cusp, the surface of rotation reversal and the configurations that are open along the field lines with the kinetic disk, and for weak coupling its angular velocity differs from the kinetic one by about 1\%.
Starting from this solution, we evolve neutral, charged and magnetized tori in axisymmetry with the general-relativistic magnetohydrodynamics code \mucur\ in Kerr--Schild coordinates.
Weakly coupled tori remain in equilibrium for 8.6 and 11.2 orbital periods for the two signs of the coupling, whereas the same torus without the Lorentz force falls into the black hole within half an orbit.
For strongly coupled tori the discretization of the azimuthal torque decides the outcome.
When the torque is applied separately from the transport of momentum, the canonical angular momentum diffuses and the torus spreads, with an error that decreases with resolution at an effective order of 1.5--1.9; when the canonical angular momentum is transported in conservation form, the equilibrium is kept to $1.4\times10^{-6}$ of the angular momentum on the same grid, four orders of magnitude better.
With this formulation a relativistically hot torus and an open disk that extends along the field lines to infinity remain in equilibrium for 6.6 and 2.3 orbits, with residual errors that come from ultra-relativistic surface layers and from the outer boundary of the open column.
A marginal charged torus overflows its cusp intermittently and less than its neutral counterpart.
When the same torus is made of a perfectly conducting plasma threaded by the Wald field, it accretes at $4\times10^3$--$4\times10^4$ times the rate of the neutral torus for plasma beta 1000 and 100, and for plasma beta 10 it loses its inner part within about three orbits, reaches a magnetically arrested state and then accretes in episodes.
Test charges in a fixed field therefore form long-lived tori, whereas a plasma that carries the same field is accreted rapidly.
A test of block-structured adaptive refinement reaches an accuracy between those of the two finest uniform grids with one fifth of their cells.
\end{abstract}

\maketitle

\section{Introduction}\label{sec:intro}

Astrophysical black holes are immersed in magnetic fields, either carried by the accretion flow or anchored in the large-scale environment of the host galaxy or binary.
The simplest exact model of such an environment is the solution of \citet{Wald:1974np}, a vacuum field on the Kerr space-time~\cite{Kerr:1963ud} that is uniform and aligned with the spin axis at large distances.
Near a rotating hole this field has an electric component induced by frame dragging, so that charged matter feels both magnetic and electric forces, and the motion of charged particles in it is in general chaotic and can accelerate them to escape along the field lines~\cite{Stuchlik:2015nlt}.
The same field governs the charging of the black hole and of its surroundings~\cite{Wald:1974np,Zajacek:2018ycb,Kolos:2026est} and is a standard background for studies of electromagnetic energy extraction from rotating black holes~\cite{Komissarov:2004ms,Komissarov:2007rc,Parfrey:2018dnc}.

Equilibria of charged matter in such fields have been studied in two complementary descriptions.
In the fluid description, charged perfect-fluid tori with a uniform specific charge and no conductivity have been constructed around Reissner--Nordstr\"om black holes~\cite{Kovar:2011uh}, in rigid rotation in a uniform field~\cite{Kovar:2014tla}, in dipole fields~\cite{Kovar:2016kqh,Schroven:2018agz}, around Kerr black holes in an asymptotically uniform field~\cite{Trova:2018bsf}, around static black holes with a test charge in a uniform field~\cite{Trova:2020ual}, with nonconstant angular momentum~\cite{Trova:2024nis} and with approximate self-fields~\cite{Tlemissov:2026dyr}, and self-gravitating figures of equilibrium of a rigidly rotating charged fluid with vanishing conductivity in the Wald magnetosphere have been obtained by \citet{Doruchowski:2026sjm}.
Their linear stability has been analyzed in the Newtonian limit, where the Solberg--H\o iland conditions generalize to the canonical angular momentum~\cite{Schroven:2024eco}.
In the kinetic description, stationary solutions of the general-relativistic Vlasov equation have been obtained for accretion of collisionless gas onto Schwarzschild and Kerr black holes~\cite{Rioseco:2016jwc,Mach:2020wtm,Cieslik:2022wok,Mach:2025ytd} and for axisymmetric configurations that include disks~\cite{Gabarrete:2022fbf}.
Most recently, \citet{Doruchowski:2026bes} constructed stationary, axisymmetric Vlasov disks of test charges in the Wald field of a Kerr black hole.
Their disks show that even a weak coupling between the charges and the field changes the shape of the disk substantially, that the disks consist of two counter-rotating parts separated by a surface on which the azimuthal current vanishes, and that for strong coupling the disks can extend to infinity along the field lines.

All of these configurations are stationary by construction.
Whether they are dynamically stable, how they respond to perturbations, and whether and how they accrete onto the black hole cannot be decided within the stationary theory.
Time-dependent general-relativistic simulations of collisionless plasma are possible with particle-in-cell methods~\cite{Parfrey:2018dnc,Galishnikova:2022mjg,Kolos:2026est}, and analytic collisionless tori in Kerr have recently been constructed and evolved in this way~\cite{Luepker:2025efw,Mehlhaff:2026hic}, but such simulations are costly and do not isolate the role of the test-charge force.
Time-dependent general-relativistic magnetohydrodynamic (GRMHD) simulations of tori embedded in large-scale, asymptotically uniform fields of the Wald type exist~\cite{DeVilliers:2006zm,Kolos:2020cxt,James:2024bib}, but there the gas is neutral and perfectly conducting, which is the opposite limit of the test-charge problem.
To our knowledge, no time-dependent simulation of a charged, nonconducting torus has been published, and no dynamical counterpart of the Vlasov disks exists.

In this paper we provide such a counterpart and evolve it.
We first show that the Vlasov disks with a single canonical angular momentum have an exact fluid analog: a perfect fluid with uniform specific charge whose canonical energy and angular momentum are those of the particles is in equilibrium with an enthalpy given in closed form by the meridional momentum of the kinetic problem.
This fluid torus has the same boundary, cusp, surface of rotation reversal and open configurations as the kinetic disk, so that the stationary kinetic solutions can be followed in time with a fluid code from an exact initial state.
We then evolve, with the meridional-plane GRMHD code \mucur~\cite{Donmez2026MUCUR}, the same initial torus under three descriptions: as a neutral fluid, as a charged fluid in the fixed Wald field, and as a perfectly conducting plasma threaded by a dynamical Wald field.
The models range from weakly coupled tori, for which we include a control without the Lorentz force and a model with the opposite sign of the coupling, to strongly coupled, relativistically hot and open configurations, and they include runs at several resolutions.
For the strongly coupled tori we show that the way in which the azimuthal Lorentz torque is discretized decides whether the equilibrium is preserved, and we introduce a formulation that transports the canonical angular momentum in conservation form.
Finally, we test block-structured adaptive mesh refinement on one of the strongly coupled models.

The paper is organized as follows.
Section~\ref{sec:astro} discusses the astrophysical relevance and the range of validity of the test-charge picture.
Section~\ref{sec:model} presents the physical model, the Vlasov disks and their exact fluid counterpart, and Sec.~\ref{sec:code} the numerical method.
The initial models are described in Sec.~\ref{sec:models}, and Sec.~\ref{sec:compare} relates the fluid and kinetic descriptions, places the work among other numerical studies, discusses the expected stability and defines the diagnostics.
The results are presented in Sec.~\ref{sec:results} and summarized in Sec.~\ref{sec:conclusions}.
The appendices give the Wald field, the effective potential and the edges of the disks, the derivation of the exact fluid torus, the relation between kinetic and fluid moments, the initial data and force terms in Kerr--Schild coordinates, the test of adaptive mesh refinement, and the physical units.

\section{Astrophysical relevance}\label{sec:astro}

Black holes in nature are surrounded by magnetized plasma, and the field near the horizon is anchored either in the accretion flow or in the large-scale environment of the host.
In the Wald field described in Sec.~\ref{sec:intro}, charged matter feels both a magnetic and an electric force.
Whether such matter can form long-lived equilibria, how it is accreted, and whether it is ejected along the field lines are questions that bear on the structure of the inner accretion flow, on the charge of astrophysical black holes and on the loading of jets with matter.

The strength of the coupling between a particle of charge $q$ and mass $m$ and a field of asymptotic strength $B_0$ is measured by the dimensionless parameter $\beta=qB_0M/(2m)$ in geometrized units (Sec.~\ref{sec:wald}).
Restoring units, $\beta=qB_0r_g/(2mc^2)$ with $r_g=GM/c^2$, so that
\begin{equation}
B_0(\beta=1)=\frac{2mc^2}{q\,r_g}\simeq42.4\left(\frac{m}{m_p}\right)\left(\frac{e}{q}\right)\left(\frac{M_\odot}{M}\right)\ \mathrm{G} .
\label{eq:Bscale}
\end{equation}
For M87$^*$ ($M\simeq6.5\times10^9M_\odot$~\cite{EventHorizonTelescope:2019ggy}) this is $6.5\times10^{-9}$\,G for protons.
The field near the horizon of M87$^*$ is estimated at $B\sim1$--$30$\,G~\cite{EventHorizonTelescope:2021srq}, so that thermal protons have $\beta\sim10^8$--$5\times10^9$ and electrons $\beta\sim10^{11}$--$10^{13}$ (Table~\ref{tab:scales} in Appendix~\ref{app:scales}).
The bulk plasma of a low-luminosity accretion flow is therefore deep in the ideal magnetohydrodynamic (MHD) regime, $\beta\to\infty$, in which the gyroradius is negligible and the field is frozen into the gas; this is the regime of the general-relativistic MHD (GRMHD) models used to interpret horizon-scale images~\cite{Porth:2019wxk}.
Configurations with $|\beta|\lesssim1$ describe a different population.
Around M87$^*$ they correspond to a component with a very small charge-to-mass ratio, $q/m\sim10^{-12}$--$10^{-8}\,e/m_p$ for $\beta=0.01$--$1$, such as charged dust grains or a small net charge of an otherwise quasi-neutral gas; to very energetic particles, whose effective coupling $\beta/W$ is reduced by their Lorentz factor $W$ so that their gyroradius approaches $r_g$~\cite{Stuchlik:2015nlt}; or to a plasma in a weak field.

The test-charge picture, in which the field is external and fixed, also has a limited range of validity.
It requires the self-field of the charged gas to be small compared with $B_0$.
Gauss's law gives $\mathcal{E}_{\rm self}\sim4\pi(q/m)\rho\,r$, and with the definition of $\beta$
\begin{equation}
\frac{\mathcal{E}_{\rm self}}{B_0}\sim 2\beta\,\frac{r}{M}\,\frac{1}{\sigma_0},\qquad \sigma_0\equiv\frac{B_0^2}{4\pi\rho c^2},
\label{eq:selffield}
\end{equation}
while the magnetic self-field generated by the azimuthal current is of the same order times the orbital velocity.
At $r\sim10\,M$ the test-charge configurations with $\beta=0.01$ are therefore self-consistent only if $\sigma_0\gtrsim0.2$, that is, in a tenuous, magnetically dominated environment such as the magnetosphere and the funnel of the hole, and not in a dense accretion disk ($\sigma\ll1$).
The same limitation motivates the self-field corrections of \citet{Tlemissov:2026dyr}, and it is one reason why the net charge of astrophysical black holes and of their surroundings is controlled by kinetic plasma processes~\cite{Zajacek:2018ycb,Kolos:2026est}.

Within these limits the problem connects to observed systems in three ways.
First, the accretion flows of Sgr~A$^*$ and M87$^*$ are hot and collisionless~\cite{Yuan:2014gma}.
Kinetic equilibria and general-relativistic particle-in-cell (GRPIC) simulations provide their first-principles description~\cite{Parfrey:2018dnc,Galishnikova:2022mjg,Luepker:2025efw,Mehlhaff:2026hic}, whereas ideal GRMHD is the standard working model.
A fluid model that has the same boundary and current structure as a kinetic equilibrium lies between the two and can be compared with both.
Second, regions of net charge and unscreened electric field are expected near a spinning black hole immersed in a magnetic field~\cite{Wald:1974np,Parfrey:2018dnc,Kolos:2026est}; the charged tori studied here, and in particular the open configuration that extends along the field lines, are idealized models of such charged components and of their outflow along the axis.
Third, the literature on charged tori emphasizes the trapping of charged dust and particles in black-hole magnetospheres~\cite{Kovar:2011uh,Kovar:2014tla,Trova:2018bsf}, and time-dependent simulations test whether such structures survive.
Because the external field is fixed in the charged models, they do not predict images or polarization.
Their astrophysical value lies in the dynamical stability of the configurations, in their accretion through the cusp and in the mass loading of open field lines, which stationary kinetic models cannot address.

\section{Physical model}\label{sec:model}

We use geometrized units $G=c=M=1$, so that lengths are measured in $M\equiv GM/c^2$ and times in $GM/c^3$.
The metric signature is $(-,+,+,+)$; Greek indices run over $0$--$3$ and Latin indices over $1$--$3$.
In the MHD equations the field is in Heaviside--Lorentz units, so that the magnetic pressure is $b^2/2$; the Wald potential and the kinetic theory are written, as in \citet{Doruchowski:2026bes}, in geometrized Gaussian units, with $B_{\rm G}=\sqrt{4\pi}\,B_{\rm HL}$.

\subsection{Space-time}\label{sec:ks}

All simulations are performed on the Kerr space-time~\cite{Kerr:1963ud} in ingoing Kerr--Schild (KS) coordinates $(t,r,\theta,\phi)$,
\begin{equation}
\begin{split}
\dd s^2 ={}& -(1-Z)\,\dd t^2 + 2Z\,\dd t\,\dd r - 2aZ\sin^2\theta\,\dd t\,\dd\phi \\
&+ (1+Z)\,\dd r^2 - 2a(1+Z)\sin^2\theta\,\dd r\,\dd\phi + \Sigma\,\dd\theta^2 \\
&+ \left(r^2+a^2+a^2Z\sin^2\theta\right)\sin^2\theta\,\dd\phi^2 ,
\end{split}
\label{eq:ks}
\end{equation}
with $\Sigma=r^2+a^2\cos^2\theta$, $Z=2r/\Sigma$ and $\Delta=r^2-2r+a^2$ (see, e.g., Ref.~\cite{McKinney:2004ka}).
The metric is regular at the event horizon $r_+=1+\sqrt{1-a^2}$, so that the inner boundary of the grid can be placed inside the horizon, where all characteristics point inward~\cite{Papadopoulos:1998up}.
In the $3+1$ split $\dd s^2=-\alpha^2\dd t^2+\gamma_{ij}(\dd x^i+\beta^i\dd t)(\dd x^j+\beta^j\dd t)$ the lapse and shift are $\alpha=(1+Z)^{-1/2}$, $\beta^r=Z/(1+Z)$ and $\beta^\theta=\beta^\phi=0$, and $\sqrt{-g}=\alpha\sqrt{\gamma}=\Sigma\sin\theta$.
KS and Boyer--Lindquist (BL) coordinates share $r$, $\theta$ and the Killing vectors $k=\partial_t$ and $\eta=\partial_\phi$, and differ by $\dd t_{\rm KS}=\dd t_{\rm BL}+(2r/\Delta)\,\dd r$ and $\dd\phi_{\rm KS}=\dd\phi_{\rm BL}+(a/\Delta)\,\dd r$.
The covariant components $u_t$, $u_\phi$, $A_t$ and $A_\phi$, and therefore the constants of motion, are the same in both systems.
This allows us to construct all initial data analytically in BL coordinates, where the theory is formulated, and to transform them exactly to the KS grid (Appendix~\ref{app:ks}).

\subsection{The Wald field and charged particles}\label{sec:wald}

\citet{Wald:1974np} constructed, from the Killing vectors of the space-time, the field of a Kerr black hole immersed in a magnetic field that is uniform at infinity and aligned with the spin axis; the Killing vectors, taken as vector potentials, satisfy the vacuum Maxwell equations.
For an uncharged hole the potential is
\begin{equation}
A_\mu=\tfrac12 B_0\left(\eta_\mu+2a\,k_\mu\right),
\label{eq:wald}
\end{equation}
that is, $A_t=\tfrac12 B_0(g_{t\phi}+2a\,g_{tt})$ and $A_\phi=\tfrac12 B_0(g_{\phi\phi}+2a\,g_{t\phi})$, with explicit components in Appendix~\ref{app:wald}.
The coupling between the field and a particle of charge $q$ and mass $m$ is measured by
\begin{equation}
\beta\equiv\frac{qB_0M}{2m},
\label{eq:beta}
\end{equation}
so that the Larmor frequency in the asymptotic field is $\omega_L=2|\beta|/M$ and the gyroradius of a particle whose four-velocity has the component $u_\perp$ perpendicular to the field is $r_L/M\simeq u_\perp/(2|\beta|)$.
The symbol $\beta$ is used only for this coupling; the plasma beta of the MHD models is written $\beta_{\rm pl}=2p/b^2$, and the shift vector $\beta^i$ always carries an index.

For a stationary, axisymmetric field the motion of a charged particle has the conserved canonical energy and angular momentum
\begin{equation}
E=-p_t-qA_t,\qquad L=p_\phi+qA_\phi .
\label{eq:EL}
\end{equation}
The momentum in the meridional plane has the magnitude $\zeta$ given by
\begin{equation}
\begin{split}
\zeta^2={}&g^{rr}p_r^2+g^{\theta\theta}p_\theta^2=-m^2-g^{tt}(E+qA_t)^2\\
&+2g^{t\phi}(E+qA_t)(L-qA_\phi)-g^{\phi\phi}(L-qA_\phi)^2
\end{split}
\label{eq:zeta}
\end{equation}
[Eq.~(58) of Ref.~\cite{Doruchowski:2026bes}].
Motion is allowed where $\zeta^2\ge0$, i.e., where $E\ge V_+(L;r,\theta)$, with the effective potential
\begin{equation}
\begin{split}
V_\pm&=-\frac{1}{g^{tt}}\left[g^{tt}qA_t-g^{t\phi}(L-qA_\phi)\pm\sqrt{V_0}\right],\\
V_0&=(L-qA_\phi)^2\left[(g^{t\phi})^2-g^{tt}g^{\phi\phi}\right]-m^2g^{tt}
\end{split}
\label{eq:wpm}
\end{equation}
[their Eq.~(67)].
We use the dimensionless quantities $\varepsilon=E/m$, $\lambda=L/(mM)$ and $w_\pm=V_\pm/m$.

\subsection{Vlasov disks}\label{sec:kinetic}

\citet{Doruchowski:2026bes} constructed stationary, axisymmetric solutions of the general-relativistic Vlasov equation for a collisionless gas of test charges in the Wald field.
For a distribution function that depends only on $E$ and $L$, the particle current density $J_\mu=\int\mathcal{F}\,p_\mu\,\dd\mathrm{vol}$ has vanishing $r$ and $\theta$ components.
For the family with a single value of the angular momentum,
\begin{equation}
\mathcal{F}=C\,\delta(L-L_0)\,H(\emax-\varepsilon),\quad \wplus(\lz;r,\theta)\le\varepsilon\le\emax ,
\label{eq:F}
\end{equation}
with the part of the support that is connected to the horizon removed, the integrals can be evaluated in closed form [their Eq.~(72)]:
\begin{align}
J_t&=-\mathcal{P}\left[\tfrac12\left(\emax^2-\wplus^2\right)+\frac{q}{m}A_t\left(\emax-\wplus\right)\right],\label{eq:Jt}\\
J_\phi&=\mathcal{P}\,M\left(\lz-\frac{q}{mM}A_\phi\right)\left(\emax-\wplus\right),\label{eq:Jphi}
\end{align}
with $\mathcal{P}=2\pi m^3C\,H(\emax-\wplus)/(M\sqrt{\bar\Delta}\sin\theta)$ and $\bar\Delta=\Delta/M^2$, where $H$ is the Heaviside step function.
The disk is bounded by the surface $\wplus(\lz;r,\theta)=\emax$.

Three properties of these disks are central to what follows.
First, even a weak coupling changes the shape of the disk substantially: for the parameters of Fig.~1 of \citet{Doruchowski:2026bes} the outer edge moves from $29.6\,M$ at $\beta=0$ to $23.8\,M$ at $\beta=0.01$, and for $\beta\lesssim-0.004$ no bound disk exists (Fig.~\ref{fig:kinfl}d).
Second, $J_\phi$ changes sign on the surface $\lz=(q/mM)A_\phi$, so that the disk consists of two counter-rotating parts.
Third, for strong coupling the effective potential has no barrier along the field lines: as $z=r\cos\theta\to\infty$ at fixed cylindrical radius $R=r\sin\theta$, $\wplus$ tends to $w_\infty(R)=2a\beta+(1+R^2\beta^2-2\beta\lz+\lz^2/R^2)^{1/2}$ [their Eq.~(73)], and disks that extend to infinity along the axis exist (their Fig.~3).
\citet{Doruchowski:2026bes} also discuss disks with a single energy and disks with a general $\mathcal{F}(E,L)$ in the Schwarzschild metric; these have no single-fluid counterpart (Sec.~\ref{sec:compare}) and are not simulated here.

\subsection{The exact charged-fluid torus}\label{sec:fluid}

A fluid code cannot evolve a distribution function, but the disks~(\ref{eq:F}) have an exact fluid counterpart.
Consider a perfect fluid with a uniform specific charge $q/m$ and zero electrical conductivity, so that the current is purely convective, moving in the fixed field $F_{\mu\nu}=\partial_\mu A_\nu-\partial_\nu A_\mu$~\cite{Kovar:2011uh,Trova:2018bsf}.
Its equations are
\begin{equation}
\nabla_\mu(\rho u^\mu)=0,\qquad \nabla_\mu T^{\mu}_{{\rm fl}\,\nu}=f_\nu\equiv\frac{q}{m}\,\rho\,F_{\nu\lambda}u^\lambda ,
\label{eq:charged}
\end{equation}
where $T^{\mu\nu}_{\rm fl}=\rho h\,u^\mu u^\nu+p\,g^{\mu\nu}$, $\rho$ is the rest-mass density, $p$ the pressure, $h=1+\epsilon+p/\rho$ the specific enthalpy and $f_\nu$ the Lorentz-force density.
Because $u^\nu f_\nu=0$, the force does no work in the fluid frame and does not heat the gas.
For a barotropic fluid, Eq.~(\ref{eq:charged}) can be written in the Carter--Lichnerowicz form~\cite{Lichnerowicz1967,Gourgoulhon:2006bn,Markakis:2016udr}
\begin{equation}
u^\nu\left(\partial_\nu\pi_\mu-\partial_\mu\pi_\nu\right)=0,\qquad \pi_\mu\equiv h\,u_\mu+\frac{q}{m}A_\mu ,
\label{eq:carter}
\end{equation}
which expresses the conservation of the canonical vorticity, the charged-fluid analog of the circulation theorems of Bekenstein and Oron~\cite{Bekenstein1978,Bekenstein:2000sf}.
For a stationary, axisymmetric, circular flow, Eq.~(\ref{eq:carter}) is satisfied identically when both canonical components are constant (Appendix~\ref{app:fluid}):
\begin{equation}
-\left(h\,u_t+\frac{q}{m}A_t\right)=\emax,\qquad h\,u_\phi+\frac{q}{m}A_\phi=M\lz .
\label{eq:canon}
\end{equation}
These are the same two constants that define the kinetic disk.
The normalization $u_\mu u^\mu=-1$ then gives the enthalpy in closed form,
\begin{equation}
h(r,\theta)=\sqrt{1+\zeta^2(\emax,\lz;r,\theta)} ,
\label{eq:h}
\end{equation}
for any barotropic equation of state, with $\zeta^2$ from Eq.~(\ref{eq:zeta}) for $m=1$.
Equation~(\ref{eq:h}) is an exact stationary solution of Eq.~(\ref{eq:charged}): evaluated by central differences, the residual of the radial Euler equation falls as the square of the step and, for a step of $10^{-4}M$, is $\sim10^{-9}$ of the pressure gradient in the torus of Fig.~1 of \citet{Doruchowski:2026bes} and $\sim10^{-7}$ in the strongly coupled torus Q3a.
For a polytrope $p=K\rho^\Gamma$ the density follows as
\begin{equation}
\begin{split}
\rho&=\left[\frac{(\Gamma-1)(h-1)}{\Gamma K}\right]^{1/(\Gamma-1)},\\
K&=\frac{(\Gamma-1)(h_{\max}-1)}{\Gamma},
\end{split}
\label{eq:rho}
\end{equation}
normalized to $\rho_{\max}=1$, and the velocity from $u_t=-(\emax+\tfrac{q}{m}A_t)/h$, $u_\phi=(M\lz-\tfrac{q}{m}A_\phi)/h$ and $u^r=u^\theta=0$.

\begin{figure*}[t]
\centering
\includegraphics[width=0.85\textwidth]{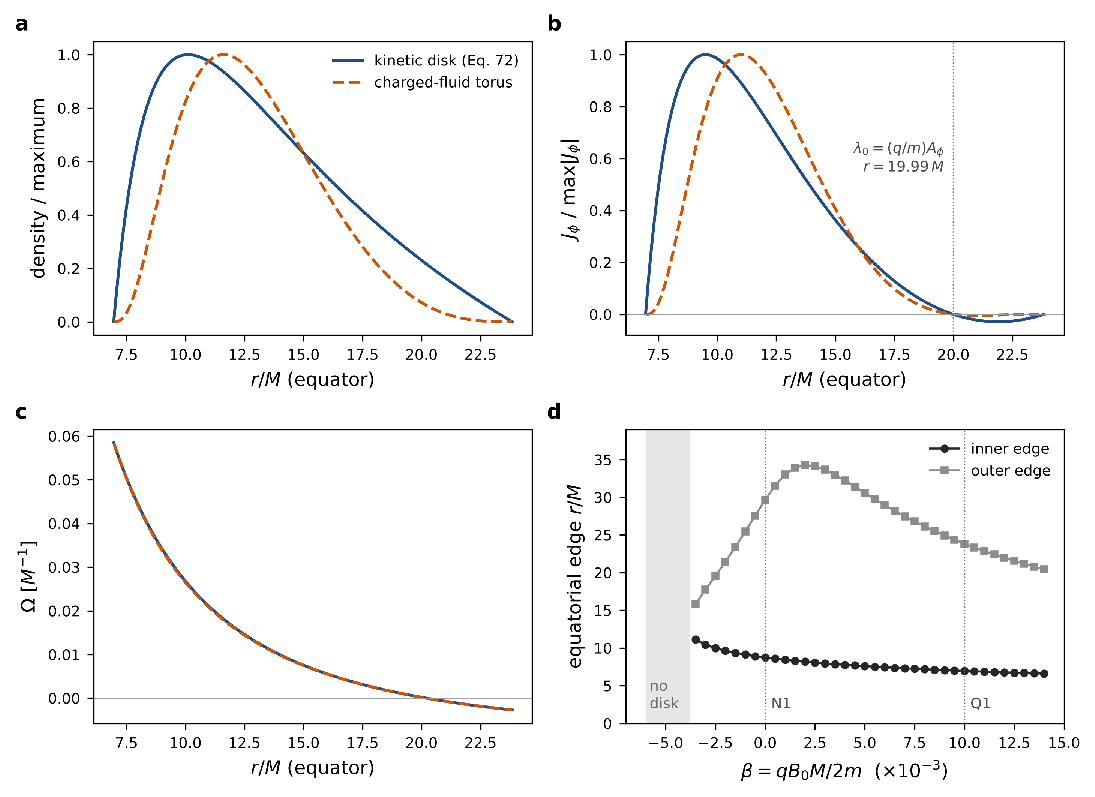}
\caption{Kinetic disk of \citet{Doruchowski:2026bes} [Eq.~(\ref{eq:F}), solid; computed here from their distribution function] and its exact charged-fluid counterpart [Eq.~(\ref{eq:h}), $\Gamma=4/3$, dashed] on the equator, for the parameters of Fig.~1 of \citet{Doruchowski:2026bes} ($a=0.8$, $\beta=0.01$, $\lz=4$, $\emax=\sqrt{0.95}$; model Q1).
(a)~Density scaled to its maximum: kinetic $n=\sqrt{-J_\mu J^\mu}$, fluid $\rho$.
(b)~Azimuthal current $J_\phi$ (kinetic) and $\rho u_\phi$ (fluid), scaled to their maxima; both change sign at $\lz=(q/m)A_\phi$, $r=19.99\,M$.
(c)~Angular velocity $\Omega=J^\phi/J^t$ and $u^\phi/u^t$.
(d)~Equatorial edges of the disk as functions of $\beta$ for the same $a$, $\lz$ and $\emax$; the edges are identical in the two descriptions, and no bound disk exists for $\beta\lesssim-0.004$.}
\label{fig:kinfl}
\end{figure*}

This solution is the natural fluid counterpart of the kinetic disk for three reasons.
The fluid surface $h=1$ coincides with $\zeta^2(\emax)=0$, that is, with the kinetic boundary $\wplus=\emax$, so that the two configurations share the inner and outer edges, the cusp and the open, cylindrical configurations.
The azimuthal velocity $u_\phi=(M\lz-\tfrac{q}{m}A_\phi)/h$ changes sign on the same surface as $J_\phi$, so that the rotation reversal is identical.
Finally, for $\beta=0$ the solution reduces to the classical constant-angular-momentum torus~\cite{Abramowicz1978,Kozlowski1978} with $\ell=-u_\phi/u_t=M\lz/\emax$ and $h\,u_t=-\emax$.
The interiors differ (Appendix~\ref{app:moments}).
The kinetic density vanishes linearly at the edge, $n\propto(\emax-\wplus)$, whereas for a polytrope with $\Gamma=4/3$, $\rho\propto(h-1)^3\propto(\emax-\wplus)^3$.
The kinetic angular velocity equals the fluid one evaluated at the mean energy $\bar\varepsilon=\tfrac12(\emax+\wplus)$ instead of $\emax$, so that the two agree at the edge and differ by 0.4--1.2\% at the density maximum of the neutral and weakly coupled disks (Table~\ref{tab:derived}).
Figure~\ref{fig:kinfl} compares the two descriptions for the parameters of Fig.~1 of \citet{Doruchowski:2026bes}.

We have not found this correspondence in the literature on charged tori.
In particular, \citet{Tlemissov:2026dyr} integrate the Euler equation for prescribed angular-momentum profiles in a cold-fluid approximation, in which the Lorentz term is $q\,u^\phi\partial A_\phi$ instead of $(q/h)\,u^\phi\partial A_\phi$.
Inserting the profile implied by Eq.~(\ref{eq:canon}) into their equations, we find that their integrability condition is violated at the $10^{-2}$ level for $qB\sim0.02$; Eq.~(\ref{eq:h}) agrees with their solutions only to leading order in $\ln h$.

\subsection{Evolution equations}\label{sec:grmhd}

The equations of ideal GRMHD are the conservation of rest mass and energy--momentum and the homogeneous Maxwell equations,
\begin{equation}
\nabla_\mu(\rho u^\mu)=0,\qquad \nabla_\mu T^{\mu\nu}=0,\qquad \nabla_\mu{}^*\!F^{\mu\nu}=0,
\label{eq:grmhd}
\end{equation}
with the stress--energy tensor
\begin{equation}
T^{\mu\nu}=\left(\rho h+b^2\right)u^\mu u^\nu+\left(p+\tfrac12 b^2\right)g^{\mu\nu}-b^\mu b^\nu ,
\label{eq:tmunu}
\end{equation}
where $b^\mu$ is the magnetic field in the fluid frame.
We use an ideal-gas equation of state $p=(\Gamma-1)\rho\epsilon$ with $\Gamma=4/3$.
In the Valencia formulation~\cite{Banyuls:1997zz,Anton:2005gi,Font:2008fka}, with the Eulerian three-velocity $v^i$, the Lorentz factor $W=\alpha u^t$ and the Eulerian field $B^i$, Eqs.~(\ref{eq:grmhd}) take, in axisymmetry, the conservative form
\begin{equation}
\partial_t\bm{U}+\partial_r\bm{F}^r+\partial_\theta\bm{F}^\theta=\bm{S},\qquad \bm{U}=\sqrt{\gamma}\,(D,S_j,\tau,B^k),
\label{eq:cons}
\end{equation}
where $D=\rho W$ is the conserved density, $S_j$ the momentum density and $\tau$ the energy density minus $D$. All three components of $v^i$ and $B^i$ are evolved, and $\bm{S}$ contains the geometric sources; the explicit fluxes are given by Ant\'on et al.~\cite{Anton:2005gi} and in Ref.~\cite{Donmez2026MUCUR}.
The charged-fluid models solve the same system with $B^i=0$ and with the external force of Eq.~(\ref{eq:charged}), which adds
\begin{equation}
S_{S_j}\;\to\;S_{S_j}+\alpha\sqrt{\gamma}\,f_j ,\qquad
S_\tau\;\to\;S_\tau+\sqrt{\gamma}\left(-f_t+\beta^if_i\right)
\label{eq:forcesrc}
\end{equation}
to the momentum and energy sources (Appendix~\ref{app:ks}).
In these models $F_{\mu\nu}$ is the analytic Wald field and is not evolved.

\section{Numerical method}\label{sec:code}

All simulations use the meridional-plane version of the GRMHD code \mucur, which is described and verified by \citet{Donmez2026MUCUR}; we summarize here only what matters for the present problem and refer to that paper and to the user manual~\cite{MUCURmanual} for details.
\mucur\ solves Eqs.~(\ref{eq:cons}) with a conservative finite-volume scheme on a grid that is uniform in $r\in[r_{\min},r_{\max}]$ and $\theta\in[0,\pi]$ and distributed over processors with the block-structured \textsc{paramesh} library~\cite{MacNeice2000}, inherited from the adaptive-mesh framework of \citet{Donmez:2004ss}.
All runs in the main text use uniform grids; a test of the adaptive refinement with model Q3a is described in Appendix~\ref{app:amr}.
Primitive variables are reconstructed with a minmod-limited piecewise-linear scheme~\cite{vanLeer1979}, and the fluxes are computed with the HLLE solver~\cite{Harten1983,Einfeldt1988} with fast-magnetosonic signal speeds, as in \textsc{harm}~\cite{Gammie:2003rj}.
The solenoidal constraint is preserved to round-off with the flux-interpolated constrained transport of T\'oth~\cite{Toth2000}, as adapted to GRMHD in \textsc{harm}~\cite{Gammie:2003rj}.
The primitive variables are recovered with the one-dimensional scheme of \citet{Noble:2005gf}, with an entropy-based inversion where the energy equation has no physical root, and with density and magnetization floors whose mass is added at rest in the frame of the normal observer; the Lorentz factor is limited to $W\le10$, and to $W\le20$ in Q3b, whose exact initial state already has $W\approx12$ in the thin surface layer at its inner edge.
The geometric sources, and here also the Lorentz-force sources, are split from the flux update in a second-order Strang-type scheme, with a two-stage Runge--Kutta step for each half step of the sources, the second-order midpoint Runge--Kutta scheme for the fluxes, and a Courant number of $0.3$ ($0.15$ for Q3b and Q4).
Because $\partial_\phi g_{\mu\nu}=0$, the geometric source of the azimuthal momentum vanishes identically, and the code imposes this exactly, so that the angular momentum is conserved to round-off in the absence of external torques.
The inner boundary lies inside the event horizon, the polar axis is treated with reflecting conditions with zero flux and zero electric field on the axis, and an optional absorbing layer damps outgoing waves near $r_{\max}$.
The grid, the refinement level and all physical parameters are set in a run header.

\citet{Donmez2026MUCUR} verified the code with six test problems in the meridional plane, each with an exact solution, a conserved quantity or published results to compare with; together they cover every ingredient needed here.
Split-monopole magnetospheres with $a=0.5$--$0.99$ give a mean Poynting power of $0.94$--$0.96$ of the Blandford--Znajek value~\cite{Blandford:1977ds}.
Michel accretion onto a Schwarzschild black hole is reproduced with a relative one-norm density error of $0.04$\% on the coarsest grid and with second-order convergence (measured orders $2.1$--$2.2$), and Bondi accretion onto a Kerr black hole with $a=0.9$, evolved through the horizon in the full Kerr metric, gives an accretion rate that is constant to $0.3$\% between $r=2\,M$ and $50\,M$.
A split-monopole field added to the Michel flow leaves the density and velocity of the unmagnetized flow unchanged to $3\times10^{-5}$, and the slow decay of its hemispheric flux, on a time scale of order $10^5\,M$, measures the numerical reconnection at the equatorial current sheet.
Kerr black holes in a uniform field, the background of the present problem~\cite{Wald:1974np,Komissarov:2005wj,Komissarov:2007rc}, show Blandford--Znajek energy extraction and the retention of horizon flux by a conducting magnetosphere.
Finally, a magnetized Fishbone--Moncrief torus~\cite{Fishbone1976} gives an accreted energy and angular momentum per unit rest mass of $0.932$ and $2.74$, compared with $0.933$ and $2.58$ in the axisymmetric runs of \citet{McKinney:2004ka}.
The present simulations use the meridional $(r,\theta)$ version of the code; the meridional, equatorial $(r,\phi)$ and three-dimensional versions, with their manuals and tests, are described on the code web page~\cite{MUCURweb}.

For the present problem a module was added that provides the analytic initial state of Sec.~\ref{sec:fluid} and the Lorentz-force source~(\ref{eq:forcesrc}).
The force density $f_\mu$ is evaluated from the analytic potential, in the form $(q/m)A_\mu=2\beta A_\mu/B_0$, and from the four-velocity recovered from the primitive variables at every stage of the source step (Appendix~\ref{app:ks}).
The module is switched on and off in the run header, and with it switched off the code is unchanged.

Because the potential of the Wald field is stationary and axisymmetric, the azimuthal component of the force can be written as $\sqrt{-g}\,f_\phi=-(q/m)\,F_D^i\,\partial_iA_\phi$, where $F_D^i$, the component of the flux vector $\bm{F}^i$ of Eq.~(\ref{eq:cons}) that belongs to $D$, is the flux of the densitized conserved density $\sqrt{\gamma}\,D = \sqrt{\gamma}\,\rho W$.
The combination $S_\phi+(q/m)A_\phi D$ therefore obeys a conservation law, the discrete counterpart of the constancy of the canonical angular momentum $L_c=hu_\phi+(q/m)A_\phi$ along flow lines.
In the strongly coupled models, where $(q/m)A_\phi$ varies across the torus by an amount comparable to $\lz$, a split treatment of this torque, together with the reconstruction of $v^\phi$, lets $L_c$ diffuse and the torus spread.
The code therefore offers an option in which the torque is computed from the same mass fluxes as the flux update and the reconstructed variables are $u_r$, $u_\theta$ and $L_c$; with these choices the exact equilibrium is preserved to round-off by the azimuthal update.
With the option switched off, the new version reproduces the original scheme cell by cell: a repetition of the first $125\,M$ of model Q3a on the same grid gave identical density, temperature and velocity fields to machine precision.
For each run, Sec.~\ref{sec:results} states which formulation was used.
The Fortran implementation of the initial state agrees with an independent Python implementation to $10^{-11}$ in $h$, $\rho$ and the velocities.

Outside the torus the grid is filled with a nonrotating atmosphere, $\rho=10^{-5}r^{-3/2}$ and $p=3.3\times10^{-8}r^{-5/2}$, with floors $\rho\ge10^{-8}$ and $p\ge10^{-14}$.
In the charged models this atmosphere is not in equilibrium with the force: it is a charged fluid that starts at rest in the Wald field.
To keep the force from acting on the near-vacuum, it is applied with full weight only where $\rho\ge\rho_f$ and with the weight $(\rho/\rho_f)^2$ below.
We use $\rho_f=10^{-6}$, two orders of magnitude above the density floor and six below the density maximum, so that the force acts with full weight on the torus and on any gas that leaves it.
In Q3b the ultra-relativistic surface layer extends below this density, and there the force is applied with full weight down to $\rho_f=10^{-10}$, below the density floor; with $\rho_f=10^{-6}$ and $W\le10$ this model fails after about $1\,M$.
Cells inside a radius $r_{\rm vt}$, chosen between the cusp and the inner edge, are never part of the initial torus; this removes, as in the kinetic construction, the part of the support that is connected to the horizon.

\section{Initial models}\label{sec:models}

\begin{figure*}[t]
\centering
\includegraphics[width=0.92\textwidth]{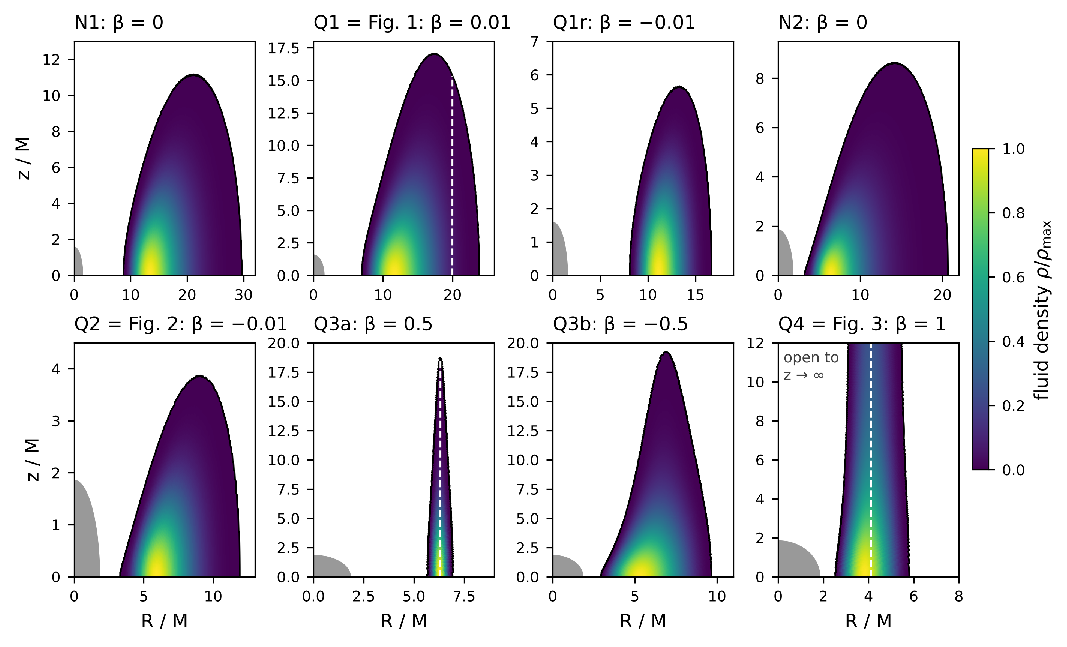}
\caption{Initial rest-mass density, scaled to its maximum, of the N and Q models in the meridional quadrant, $R=r\sin\theta$, $z=r\cos\theta$. Dashed lines: surface of rotation reversal $\lz=(q/mM)A_\phi$. Gray: the black hole. Q4 extends to $z\to\infty$ along the field. The boundaries coincide with those of the kinetic disks of \citet{Doruchowski:2026bes} (their Figs.~1--3); the figure is computed here from Eqs.~(\ref{eq:canon})--(\ref{eq:rho}).}
\label{fig:models}
\end{figure*}

The kinetic disks and the fluids that can be evolved with \mucur\ are related through a chain of approximations.
We therefore evolve the same initial torus under three physical descriptions (Table~\ref{tab:models} and Fig.~\ref{fig:models}).
The neutral models (N) solve the equations of general-relativistic hydrodynamics for the constant-$\ell$ torus with the same $\lz$ and $\emax$ as the charged disk.
They serve as a control that isolates the effects of the hydrodynamics, the atmosphere and the grid.
The charged models (Q) solve Eq.~(\ref{eq:charged}) with the analytic Wald field and start from the exact state~(\ref{eq:canon})--(\ref{eq:rho}).
They are the dynamical counterparts of the kinetic disks: the field is external and fixed, and the gas carries a uniform specific charge without conductivity, exactly as in the test-particle problem.
The magnetized models (M) thread the neutral torus with a dynamical Wald field and solve the equations of ideal GRMHD.
Because the gyroradius vanishes in ideal MHD, they correspond to the limit $|\beta|\to\infty$; the magnetorotational instability~\cite{Balbus:1991ay} is expected to grow and drive accretion, so that the M models bracket the kinetic regime from the opposite side.

The models form a hierarchy of increasing difficulty.
The neutral models N1 and N2 are the uncharged counterparts of Figs.~1 and~2 of \citet{Doruchowski:2026bes} and test the hydrostatic equilibrium in KS coordinates; models N1L3 and N2L3 repeat N1 and N2 with half the resolution in each direction.
Models M1--M3 add to the N1 torus a Wald field with $B_0$ chosen to give $\beta_{\rm pl}=1000$, $100$ and $10$ at the density maximum, initialized from the azimuthal component $A_\phi$ of the Wald potential in KS coordinates~\cite{Komissarov:2004ms}, so that the toroidal field is built up by the rotation of the hole~\cite{Komissarov:2005wj}, in magnetized atmospheres, with the absorbing outer layer of the N models, and with a random pressure perturbation of total width $4\%$ to seed the instability; the evolution of the Wald field alone in a magnetized atmosphere is described by the Wald tests of \citet{Donmez2026MUCUR}.
The weakly coupled charged tori are Q1, which reproduces Fig.~1 of \citet{Doruchowski:2026bes}; Q1r, which has the opposite sign of $\beta$; and Q2, the marginal disk of their Fig.~2, which lies just below its cusp energy ($\emax=0.971944$ against $0.972097$) and therefore tests overflow through the cusp; model Q2L3 repeats Q2 with half the resolution in each direction.
The strongly coupled tori Q3a and Q3b ($|\beta|=0.5$) are elongated along the field, and Q4 is the open, cylindrical disk of Fig.~3 of \citet{Doruchowski:2026bes}, whose outer guard cells are held at the analytic torus.
For these three models the azimuthal torque requires the canonical formulation of Sec.~\ref{sec:code}.
Q3a is evolved with the original formulation at three resolutions ($\ell_{\rm ref}=4$, $5$ and $6$), with the canonical formulation at $\ell_{\rm ref}=5$ (model Q3aC), and once on an adaptive grid with levels 3--6 (Q3aAMR, Appendix~\ref{app:amr}), so that the effect of the formulation and of the resolution can be separated; Q3b and Q4 are evolved with the canonical formulation.

All models use KS coordinates, $\Gamma=4/3$, a uniform grid and $\theta\in[0,\pi]$.
The grid has $N_r=256\,n_{\rm root}\times2^{\ell_{\rm ref}-4}$ and $N_\theta=256\times2^{\ell_{\rm ref}-4}$ cells for refinement level $\ell_{\rm ref}$, where $n_{\rm root}$ is the number of root blocks in the radial direction.
The torus models use $\ell_{\rm ref}=4$ ($N_\theta=256$, $\Delta\theta=0.70^\circ$), except Q4 and the Q3a series, which use $\ell_{\rm ref}=5$ and $\ell_{\rm ref}=4$--$6$, and N1L3, N2L3 and Q2L3, which use $\ell_{\rm ref}=3$ ($N_\theta=128$); the radial spacing is $\Delta r=0.013$--$0.115\,M$ (Table~\ref{tab:grid}).
Q4 is evolved on a smaller domain, $r\le20\,M$, so that its grid at $\ell_{\rm ref}=5$ has $512\times512$ cells.
The gyration period $\pi M/|\beta|$ is comparable to the orbital period for $|\beta|=0.01$ and much shorter for $|\beta|\ge0.5$.
The run times correspond to 1.6--23.5 orbital periods at the density maximum for the neutral and weakly coupled models; for the strongly coupled models, whose orbital periods are long, they correspond to $0.2$--$7$ orbital periods but to $20$--$220$ gyration periods, the time scale on which the Lorentz force acts.
Table~\ref{tab:derived} gives the properties of the initial tori derived from the analytic solution, Table~\ref{tab:initial} the complete initial data as set in the run headers, and Table~\ref{tab:profiles} the initial equatorial profiles of N1 and Q1, the reference models of the neutral and charged sequences.

Several parameter choices require comment.
Q1 uses the energy of Fig.~1 of \citet{Doruchowski:2026bes}, $\emax=\sqrt{0.95}=0.974679$, which lies $0.024$ above the minimum of $\wplus$, $\varepsilon_{\min}=0.9503$ (Table~\ref{tab:derived}).
For $\emax=\sqrt{0.95}$ and $\beta=-0.01$ no bound disk exists (Fig.~\ref{fig:kinfl}d), so Q1r uses $\emax=1.0$.
Model Q2 lies $1.5\times10^{-4}$ below the cusp energy, because at exactly the published value the disk touches its cusp and is numerically ill-defined.
For the M models the plasma beta is quoted at the density maximum.

\begin{table*}[t]
\centering
\caption{Physical parameters of the models. $^{\dagger}$Figure of \citet{Doruchowski:2026bes}.}
\label{tab:models}
\footnotesize
\begin{tabular}{llllllll}
\hline\hline
Model & Class & Counterpart & Physics & $a$ & $\beta$ & $\lz$ & $\emax$\\
\hline
N1 & 1 & Fig.~1$^{\dagger}$ with $\beta=0$ & GRHD & 0.8 & 0 & 4.0 & 0.974679 ($\sqrt{0.95}$)\\
N1L3 & 1 & N1 at half resolution & GRHD & 0.8 & 0 & 4.0 & 0.974679\\
N2 & 1 & Fig.~2$^{\dagger}$ with $\beta=0$ & GRHD & 0.5 & 0 & 3.2 & 0.962078\\
N2L3 & 1 & N2 at half resolution & GRHD & 0.5 & 0 & 3.2 & 0.962078\\
M1 & 2 & N1, $\beta_{\rm pl}=1000$ & ideal GRMHD & 0.8 & ($\infty$) & 4.0 & 0.974679\\
M2 & 2 & N1, $\beta_{\rm pl}=100$ & ideal GRMHD & 0.8 & ($\infty$) & 4.0 & 0.974679\\
M3 & 2 & N1, $\beta_{\rm pl}=10$ & ideal GRMHD & 0.8 & ($\infty$) & 4.0 & 0.974679\\
Q1 & 3 & Fig.~1$^{\dagger}$ & GRHD + Lorentz force & 0.8 & $+0.01$ & 4.0 & 0.974679 ($\sqrt{0.95}$)\\
Q1r & 3 & Fig.~1$^{\dagger}$, field reversed & GRHD + Lorentz force & 0.8 & $-0.01$ & 4.0 & 1.0\\
Q2 & 3 & Fig.~2$^{\dagger}$ (marginal) & GRHD + Lorentz force & 0.5 & $-0.01$ & 3.2 & 0.971944\\
Q2L3 & 3 & Q2 at half resolution & GRHD + Lorentz force & 0.5 & $-0.01$ & 3.2 & 0.971944\\
Q3a & 4 & strong coupling, $\beta>0$; $\ell_{\rm ref}=4$--$6$ & GRHD + Lorentz force & 0.5 & $+0.5$ & 20.0 & 1.4\\
Q3aC & 4 & Q3a, canonical formulation & GRHD + Lorentz force & 0.5 & $+0.5$ & 20.0 & 1.4\\
Q3b & 4 & strong coupling, $\beta<0$ & GRHD + Lorentz force & 0.5 & $-0.5$ & 24.0 & 6.2\\
Q4 & 5 & Fig.~3$^{\dagger}$ (open disk) & GRHD + Lorentz force & 0.5 & $+1.0$ & 17.0 & 3.2\\
\hline
\end{tabular}
\tablecomments{Class: position of the model in the hierarchy of Sec.~\ref{sec:models}, from the neutral reference tori (1) to the open disk (5). Counterpart: the corresponding disk of \citet{Doruchowski:2026bes}; figure numbers marked $^{\dagger}$ refer to the figures of that paper. Spin $a$, coupling $\beta=qB_0M/2m$, canonical angular momentum $\lz$ and maximal canonical energy $\emax$ [Eq.~(\ref{eq:canon})]. For the ideal-MHD models the coupling is formally $\beta\to\infty$. All models: KS coordinates, $\Gamma=4/3$, $\rho_{\max}=1$.}
\end{table*}

\begin{table*}[t]
\centering
\caption{Properties of the initial tori from the analytic solution}
\label{tab:derived}
\footnotesize
\begin{tabular}{lrrrrrrrrrrrr}
\hline\hline
Model & $r_{\rm cusp}$ & $\varepsilon_{\rm cusp}$ & $r_{\rm ctr}$ & $\varepsilon_{\min}$ & $r_{\rm in}$ & $r_{\rm out}$ & $z_{\max}$ & $r_{\rho\max}$ & $h_{\max}$ & $K$ & $\Omega_{\rm fl}$ & $\Omega_{\rm kin}$\\
\hline
N1 & 1.921 & 1.3076 & 13.77 & 0.96509 & 8.761 & 29.65 & 11.1 & 13.42 & 1.0108 & 0.00271 & 0.02003 & 0.02012\\
N2 & 3.096 & 0.9623 & 7.13 & 0.93828 & 3.238 & 20.63 & 8.6 & 6.41 & 1.0313 & 0.00781 & 0.05971 & 0.06040\\
Q1 & 1.916 & 1.3047 & 12.07 & 0.95031 & 6.996 & 23.81 & 17.0 & 11.61 & 1.0273 & 0.00684 & 0.01792 & 0.01814\\
Q1r & 1.927 & 1.3105 & 11.29 & 0.99223 & 8.124 & 16.66 & 5.6 & 11.16 & 1.0095 & 0.00236 & 0.03524 & 0.03537\\
Q2 & 3.191 & 0.9721 & 6.35 & 0.95677 & 3.287 & 11.89 & 3.9 & 5.93 & 1.0213 & 0.00532 & 0.07378 & 0.07432\\
Q3a & 2.242 & 4.5480 & 6.29 & 1.24746 & 5.681 & 6.90 & 18.7 & 6.27 & 1.1847 & 0.0462 & 0.00887 & 0.00927\\
Q3b & 2.517 & 6.3067 & 5.76 & 5.53469 & 2.945 & 9.64 & 19.2 & 5.34 & 3.6841 & 0.671 & 0.1375 & 0.1445\\
Q4 & 2.145 & 3.5234 & 4.10 & 1.47515 & 2.554 & 5.78 & open & 3.82 & 3.4415 & 0.610 & 0.04732 & 0.06232\\
\hline
\end{tabular}

\vspace{0.6em}
\begin{tabular}{lrrrrrrrr}
\hline\hline
 & N1 & N2 & Q1 & Q1r & Q2 & Q3a & Q3b & Q4\\
\hline
Orbital period at $r_{\rho\max}$ $[M]$ & 313.7 & 105.2 & 350.5 & 178.3 & 85.2 & 708.7 & 45.7 & 132.8\\
Gyration period $\pi M/|\beta|$ & -- & -- & 314.2 & 314.2 & 314.2 & 6.28 & 6.28 & 3.14\\
Reversal radius $r_{\rm rev}$ (equator) & -- & -- & 19.99 & -- & -- & 6.32 & -- & 4.12\\
\hline
\end{tabular}
\tablecomments{Cusp (local maximum of $\wplus$ on the equator) and potential minimum (center of the potential well, $r_{\rm ctr}$, with $\varepsilon_{\min}=\wplus(r_{\rm ctr})$), equatorial inner and outer edges, maximal height, position of the density maximum, maximal enthalpy and polytropic constant, and angular velocity of the fluid and of the kinetic disk at the density maximum (Appendices~\ref{app:pot}--\ref{app:moments}); lower part: orbital period at the density maximum, gyration period and radius of rotation reversal. N1L3 and M1--M3 have the N1 torus.}
\end{table*}

\begin{table*}[t]
\centering
\caption{Grids and run parameters}
\label{tab:grid}
\begin{tabular}{lrrrrrrrrrrl}
\hline\hline
Model & $r_+$ & $r_{\min}$ & $r_{\max}$ & $N_r\times N_\theta$ & $\ell_{\rm ref}$ & $\Delta r$ & $N_{\rm in}$ & $t_{\max}$ & Orbits & $\Delta t_{\rm out}$ & $\rho_{\rm atm}$ / field\\
\hline
N1 & 1.600 & 1.1 & 80 & $1536\times256$ & 4 & 0.051 & 10 & 2550 & 8.1 & 50 & $10^{-5}$\\
N1L3 & 1.600 & 1.1 & 80 & $768\times128$ & 3 & 0.103 & 5 & 500 & 1.6 & 50 & $10^{-5}$\\
N2 & 1.866 & 1.2 & 60 & $1024\times256$ & 4 & 0.057 & 12 & 2000 & 19.0 & 50 & $10^{-5}$\\
N2L3 & 1.866 & 1.2 & 60 & $512\times128$ & 3 & 0.115 & 6 & 2000 & 19.0 & 50 & $10^{-5}$\\
M1 & 1.600 & 1.1 & 80 & $1536\times256$ & 4 & 0.051 & 10 & 1685 & 5.4 & 50 & $2\times10^{-4}$; $B_0=0.00263$\\
M2 & 1.600 & 1.1 & 80 & $1536\times256$ & 4 & 0.051 & 10 & 1621 & 5.2 & 50 & $2\times10^{-3}$; $B_0=0.00831$\\
M3 & 1.600 & 1.1 & 80 & $1536\times256$ & 4 & 0.051 & 10 & 1515 & 4.8 & 50 & $2\times10^{-2}$; $B_0=0.0263$\\
Q1 & 1.600 & 1.1 & 60 & $1024\times256$ & 4 & 0.058 & 9 & 3000 & 8.6 & 50 & $10^{-5}$\\
Q1r & 1.600 & 1.1 & 50 & $1024\times256$ & 4 & 0.048 & 10 & 2000 & 11.2 & 50 & $10^{-5}$\\
Q2 & 1.866 & 1.2 & 40 & $1024\times256$ & 4 & 0.038 & 18 & 2000 & 23.5 & 50 & $10^{-5}$\\
Q2L3 & 1.866 & 1.2 & 40 & $512\times128$ & 3 & 0.076 & 9 & 2000 & 23.5 & 50 & $10^{-5}$\\
Q3a & 1.866 & 1.2 & 40 & $768\times256$ & 4 & 0.051 & 13 & 1400 & 2.0 & 25 & $10^{-5}$\\
Q3aL5 & 1.866 & 1.2 & 40 & $1536\times512$ & 5 & 0.025 & 26 & 125 & 0.18 & 5 & $10^{-5}$\\
Q3aL6 & 1.866 & 1.2 & 40 & $3072\times1024$ & 6 & 0.013 & 53 & 125 & 0.18 & 5 & $10^{-5}$\\
Q3aAMR$^{a}$ & 1.866 & 1.2 & 40 & $3072\times1024$ & 3--6 & 0.013 & 53 & 125 & 0.18 & 5 & $10^{-5}$\\
Q3aC$^{c}$ & 1.866 & 1.2 & 40 & $1536\times512$ & 5 & 0.025 & 26 & 125 & 0.18 & 5 & $10^{-5}$\\
Q3b$^{c}$ & 1.866 & 1.2 & 40 & $1024\times256$ & 4 & 0.038 & 18 & 300 & 6.6 & 1--10 & $10^{-5}$\\
Q4$^{c}$ & 1.866 & 1.2 & 20 & $512\times512$ & 5 & 0.037 & 18 & 300 & 2.3 & 5--10 & $10^{-5}$\\
\hline
\end{tabular}
\tablecomments{$r_{\min}$ and $r_{\max}$: inner and outer radius of the grid; $\ell_{\rm ref}$: refinement level; $N_{\rm in}$: cells inside $r_+$; $t_{\max}$ and the number of orbits at the density maximum; $\Delta t_{\rm out}$: interval between snapshots. $^{a}$: adaptive grid with levels 3--6; the grid size and $\Delta r$ are those of the finest level (Appendix~\ref{app:amr}). $^{c}$: canonical formulation of the azimuthal torque (Sec.~\ref{sec:code}); all other runs use the original formulation. Q3aL5, Q3aL6 and Q3aC have the initial state of Q3a, and N2L3 and Q2L3 those of N2 and Q2. Courant number $0.3$, except $0.15$ for Q3b and Q4. Atmosphere $\rho_{\rm atm}r^{-3/2}$ (magnetized for the M models); floors $\rho\ge10^{-8}$. The outer boundary is zero-gradient outflow for N and Q and is held at the Wald field for M; N, Q and M have an absorbing layer over the outermost $10\%$ of the radial range ($72\le r\le80\,M$ for N1 and M), and Q4 is held at the analytic torus without an absorbing layer.}
\end{table*}

\begin{table*}[t]
\centering
\caption{Initial data of the models as set in the run headers}
\label{tab:initial}
\footnotesize\setlength{\tabcolsep}{3.5pt}
\begin{tabular}{lllllllllllll}
\hline\hline
Model & Initial state & Force & $B_0$ & $\beta_{\rm pl}$ & $r_{\rm vt}$ & $\delta p/p$ & $\rho_{\rm atm}$ & $p_{\rm atm}$ & $\rho_f$ & $\rho_{\rm fl}$ & $\sigma_{\max}$ & $\Theta_{\min}$\\
\hline
N1 & torus & off & 0 & -- & 6.709 & 0 & $10^{-5}$ & $3.3\times10^{-8}$ & -- & $10^{-8}$ & 50 & $10^{-6}$\\
N1L3 & torus & off & 0 & -- & 6.709 & 0 & $10^{-5}$ & $3.3\times10^{-8}$ & -- & $10^{-8}$ & 50 & $10^{-6}$\\
N2 & torus & off & 0 & -- & 3.195 & 0 & $10^{-5}$ & $3.3\times10^{-8}$ & -- & $10^{-8}$ & 50 & $10^{-6}$\\
M1 & torus + Wald & off & 0.002628 & 1000 & 6.709 & 0.04 & $2\times10^{-4}$ & $6.7\times10^{-7}$ & -- & $10^{-8}$ & 50 & $10^{-6}$\\
M2 & torus + Wald & off & 0.008309 & 100 & 6.709 & 0.04 & $2\times10^{-3}$ & $6.7\times10^{-6}$ & -- & $10^{-8}$ & 50 & $10^{-6}$\\
M3 & torus + Wald & off & 0.026276 & 10 & 6.709 & 0.04 & $2\times10^{-2}$ & $6.7\times10^{-5}$ & -- & $10^{-8}$ & 50 & $10^{-6}$\\
Q1 & torus & on & 0 & -- & 5.472 & 0 & $10^{-5}$ & $3.3\times10^{-8}$ & $10^{-6}$ & $10^{-8}$ & 50 & $10^{-6}$\\
Q1r & torus & on & 0 & -- & 6.265 & 0 & $10^{-5}$ & $3.3\times10^{-8}$ & $10^{-6}$ & $10^{-8}$ & 50 & $10^{-6}$\\
Q2 & torus & on & 0 & -- & 3.258 & 0 & $10^{-5}$ & $3.3\times10^{-8}$ & $10^{-6}$ & $10^{-8}$ & 50 & $10^{-6}$\\
Q3a & torus & on & 0 & -- & 4.649 & 0 & $10^{-5}$ & $3.3\times10^{-8}$ & $10^{-6}$ & $10^{-8}$ & 50 & $10^{-6}$\\
Q3b & torus & on & 0 & -- & 2.816 & 0 & $10^{-5}$ & $3.3\times10^{-8}$ & $10^{-10}$ & $10^{-8}$ & 50 & $10^{-6}$\\
Q4 & torus (open) & on & 0 & -- & 2.431 & 0 & $10^{-5}$ & $3.3\times10^{-8}$ & $10^{-6}$ & $10^{-8}$ & 50 & $10^{-6}$\\
\hline
\end{tabular}
\tablecomments{Initial state: ``torus'' denotes the exact solution of Eqs.~(\ref{eq:canon})--(\ref{eq:rho}) with $\rho_{\max}=1$, and ``torus + Wald'' the same torus threaded by the vacuum Wald field in a magnetized atmosphere. $r_{\rm vt}$: cells at $r<r_{\rm vt}$ are never torus. $\delta p/p$: total width of the random pressure perturbation. $B_0$: Wald field strength in code (Heaviside--Lorentz) units, $\beta_{\rm pl}$ the resulting plasma beta at the density maximum. Atmosphere $\rho=\rho_{\rm atm}r^{-3/2}$, $p=p_{\rm atm}r^{-5/2}$. $\rho_f$: density above which the Lorentz force acts with full weight. Floors: density $\rho_{\rm fl}$, magnetization ceiling $\sigma_{\max}$ and minimum temperature $\Theta_{\min}=p/\rho$. Common to all models: $\Gamma=4/3$, KS coordinates, $p_{\rm fl}=10^{-14}$, Lorentz factor $W\le10$ ($W\le20$ for Q3b); Courant number in Table~\ref{tab:grid}. N1L3, N2L3, Q2L3 and the Q3a series have the initial data of N1, N2, Q2 and Q3a.}
\end{table*}

\begin{table*}[t]
\centering
\caption{Initial state on the equator for models N1 and Q1}
\label{tab:profiles}
\footnotesize\setlength{\tabcolsep}{3.5pt}
\begin{tabular}{lrrrrrrrrrrrr}
\hline\hline
Model & $r$ & $\rho$ & $p$ & $h$ & $u_t$ & $u_\phi$ & $\Omega$ & $W$ & $v^r$ & $v^\phi$ & $n_{\rm kin}/n_{\max}$ & $\Omega_{\rm kin}$\\
\hline
N1 & 9.00 & 0.00421 & $1.84\times10^{-6}$ & 1.0017 & $-0.97298$ & 3.9930 & 0.04157 & 1.1209 & 0.2010 & 0.04596 & 0.217 & 0.04160\\
 & 10.00 & 0.2109 & $3.40\times10^{-4}$ & 1.0064 & $-0.96844$ & 3.9744 & 0.03439 & 1.0975 & 0.1826 & 0.03767 & 0.733 & 0.03448\\
 & 12.00 & 0.8606 & $2.21\times10^{-3}$ & 1.0103 & $-0.96475$ & 3.9592 & 0.02464 & 1.0676 & 0.1543 & 0.02662 & 1.000 & 0.02475\\
 & \textbf{13.42} & \textbf{1.0000} & $2.71\times10^{-3}$ & 1.0108 & $-0.96425$ & 3.9572 & 0.02003 & 1.0541 & 0.1390 & 0.02147 & 0.950 & 0.02012\\
 & 16.00 & 0.7629 & $1.89\times10^{-3}$ & 1.0099 & $-0.96514$ & 3.9608 & 0.01440 & 1.0382 & 0.1178 & 0.01527 & 0.737 & 0.01446\\
 & 20.00 & 0.2610 & $4.51\times10^{-4}$ & 1.0069 & $-0.96799$ & 3.9725 & 0.00943 & 1.0246 & 0.0953 & 0.00989 & 0.416 & 0.00946\\
 & 25.00 & 0.0230 & $1.77\times10^{-5}$ & 1.0031 & $-0.97169$ & 3.9877 & 0.00614 & 1.0159 & 0.0770 & 0.00638 & 0.149 & 0.00615\\
 & 29.00 & $5.2\times10^{-5}$ & $5.24\times10^{-9}$ & 1.0004 & $-0.97429$ & 3.9984 & 0.00461 & 1.0119 & 0.0667 & 0.00476 & 0.017 & 0.00461\\
\hline
Q1 & 7.50 & 0.0329 & $7.20\times10^{-5}$ & 1.0088 & $-0.95247$ & 3.4030 & 0.05033 & 1.1374 & 0.2369 & 0.05664 & 0.428 & 0.05050\\
 & 9.00 & 0.5176 & $2.84\times10^{-3}$ & 1.0220 & $-0.93983$ & 3.1166 & 0.03396 & 1.0846 & 0.2010 & 0.03754 & 0.934 & 0.03426\\
 & 10.00 & 0.8236 & $5.28\times10^{-3}$ & 1.0256 & $-0.93628$ & 2.9200 & 0.02648 & 1.0628 & 0.1826 & 0.02900 & 0.999 & 0.02677\\
 & \textbf{11.61} & \textbf{1.0000} & $6.84\times10^{-3}$ & 1.0273 & $-0.93451$ & 2.5763 & 0.01790 & 1.0396 & 0.1591 & 0.01938 & 0.936 & 0.01812\\
 & 14.00 & 0.7830 & $4.93\times10^{-3}$ & 1.0252 & $-0.93623$ & 1.9845 & 0.00983 & 1.0204 & 0.1336 & 0.01051 & 0.726 & 0.00994\\
 & 17.00 & 0.3426 & $1.64\times10^{-3}$ & 1.0191 & $-0.94161$ & 1.0835 & 0.00383 & 1.0090 & 0.1113 & 0.00405 & 0.456 & 0.00386\\
 & 20.00 & 0.0720 & $2.05\times10^{-4}$ & 1.0114 & $-0.94869$ & $-0.0056$ & 0.00019 & 1.0050 & 0.0953 & 0.00020 & 0.230 & 0.00019\\
 & 23.00 & 0.00087 & $5.70\times10^{-7}$ & 1.0026 & $-0.95687$ & $-1.2926$ & $-0.00220$ & 1.0054 & 0.0834 & $-0.00229$ & 0.046 & $-0.00220$\\
\hline
\end{tabular}
\tablecomments{From the exact solution [Eqs.~(\ref{eq:canon})--(\ref{eq:rho}), $\Gamma=4/3$, $\rho_{\max}=1$]. $u_t$ and $u_\phi$ are the covariant components (equal in BL and KS coordinates), $\Omega=u^\phi/u^t$; $W=\alpha u^t$, $v^r$ and $v^\phi$ are the KS code velocities (Appendix~\ref{app:ks}), and $v^\theta=0$. The last two columns give the kinetic number density of the disk of \citet{Doruchowski:2026bes}, scaled to its maximum, and its angular velocity. Bold: the density maximum. In Q1, $u_\phi$ changes sign at $r=19.99$.}
\end{table*}

\section{Comparison between theory and numerical models}\label{sec:compare}

\subsection{Similarities and differences with the kinetic disks}\label{sec:simdiff}

The present work and \citet{Doruchowski:2026bes} study the same physical configuration, a gas of test charges in the Wald field of a Kerr black hole, but with complementary methods.
\citet{Doruchowski:2026bes} solve the stationary Vlasov equation and obtain exact kinetic equilibria; they are stationary by construction and say nothing about the stability or the evolution of these equilibria.
We solve the time-dependent equations of a charged perfect fluid, and of ideal GRMHD, starting from the exact fluid counterpart of their disks, and follow the evolution nonlinearly in full general relativity.

The two descriptions share everything that follows from the conservation laws alone.
The kinetic disk and the charged fluid have the same constants of motion, $\emax$ and $\lz$, the same boundary $\wplus=\emax$, the same cusp, the same open configurations along the field lines and the same surface of rotation reversal $\lz=(q/mM)A_\phi$ (Sec.~\ref{sec:fluid} and Fig.~\ref{fig:kinfl}).
In both, the external field is fixed and the self-field of the gas is neglected, and both reduce to the classical constant-angular-momentum torus for $\beta=0$.
The angular velocities agree on the boundary and differ by 0.4--1.2\% at the density maximum of the weakly coupled disks Q1, Q1r and Q2 (Table~\ref{tab:derived}); the differences reach 4--5\% for the strongly coupled disks Q3a and Q3b and 32\% for the open disk Q4, in which the internal energy spread is large.

The descriptions differ in the interior and in the microphysics.
The fluid has one velocity at each point and an isotropic pressure, and its structure depends on the equation of state.
The kinetic disk contains, at each point, particles of all energies between $\wplus$ and $\emax$ with the same canonical angular momentum; its momentum spread lies in the meridional plane and in energy at fixed $p_\phi$, so that its stress tensor is anisotropic.
As a result, the kinetic density falls linearly toward the edge, whereas the fluid density with $\Gamma=4/3$ falls as the cube of the distance in energy, and the density maxima lie at different radii (Fig.~\ref{fig:kinfl}a).
A fluid also needs collisions, or a stronger collective process, to isotropize the pressure; for a collisionless gas the fluid model is a closure, not a derivation.
The kinetic disks with a single energy, or with a general $\mathcal{F}(E,L)$, contain several streams at one point and have no single-fluid analog, and they are not considered here.
Ideal GRMHD differs from both: the field is dynamical and frozen into the gas, there is no gyroradius, and the torus is expected to become turbulent through the magnetorotational instability.

The three descriptions are therefore most realistic in different regimes.
The kinetic disk is the exact description of a dilute, collisionless population of test charges in a given field, appropriate for charged dust or energetic particles in a magnetosphere as long as the self-field is negligible [Eq.~(\ref{eq:selffield})].
The charged fluid shares the geometry and the conservation laws of the kinetic disk and, in addition, can be evolved in time, so that stability, overflow through the cusp and outflow along the field can be studied; its interior is less realistic for a collisionless gas, and it shares the test-charge limitation.
Ideal GRMHD is the most realistic description of the bulk accretion flow near astrophysical black holes, for which $\beta\sim10^8$--$10^{13}$ (Sec.~\ref{sec:astro}), but it cannot describe the regime $|\beta|\lesssim1$ of the kinetic disks.
The models of Sec.~\ref{sec:models} follow the same torus across these regimes, with an exact analytic reference at every step.

\subsection{Relation to other numerical work}\label{sec:othernum}

Of the work summarized in Sec.~\ref{sec:intro}, the charged-fluid tori and the Vlasov disks are stationary equilibria, and we have found no time-dependent simulation of a charged, nonconducting torus.
The GRPIC simulations follow collisionless plasma from first principles, and the ideal-GRMHD simulations of tori in Wald-type fields describe a neutral, perfectly conducting gas, the opposite limit of the test-charge picture, which corresponds to our M models.
The Q models therefore fill the gap between stationary charged-fluid equilibria and the dynamical GRMHD and GRPIC simulations.

\subsection{Expected stability}\label{sec:stability}

A linear stability analysis of charged tori exists only in the Newtonian, nonconducting case~\cite{Schroven:2024eco}.
It generalizes the Solberg--H\o iland criteria with the canonical angular momentum $\hat L=u_\phi+\hat q A_\phi$, which is conserved along flow lines, and shows that, as for neutral fluids, a charge distribution cannot remove the instability of rotating fluids to nonaxisymmetric perturbations.
The Q tori are isentropic, their specific charge is uniform ($\nabla\hat q=0$) and, by construction, their canonical angular momentum is constant ($\nabla\hat L=0$, Eq.~(\ref{eq:canon})).
All gradients that enter the trace and the determinant of the perturbation matrix of Ref.~\cite{Schroven:2024eco} [their Eqs.~(41)--(45)] therefore vanish, and both conditions are satisfied with equality.
The Q tori therefore lie on the boundary of the region in which these conditions hold, like the uncharged constant-$\ell$ torus under the Rayleigh criterion: they are stable, but only marginally, to axisymmetric perturbations, in agreement with the linear stability of tori with constant angular momentum found in Ref.~\cite{Schroven:2024eco}.
Like all rotating fluids they are expected to be unstable to nonaxisymmetric perturbations~\cite{Papaloizou1984,Schroven:2024eco}, which axisymmetric simulations cannot capture.
The simulations therefore test, in full general relativity and nonlinearly, configurations that the Newtonian theory places exactly on the axisymmetric stability boundary.
A slow drift of the canonical constants or of the edges, or a growth of the meridional velocities, would indicate either a relativistic or electric effect absent from the Newtonian analysis or numerical diffusion; the runs at different resolutions and with the two formulations of the torque (Sec.~\ref{sec:models}) are designed to tell the two apart.

\subsection{Diagnostics}\label{sec:diag}

The comparison between theory and simulations has three parts.
First, each Q model is compared with its own exact initial state, which is a stationary solution, so that any evolution is either numerical error or a physical instability.
Second, the Q models are compared with the N and M models on the same torus.
Third, the Q models are compared with the kinetic disks of \citet{Doruchowski:2026bes}.
Table~\ref{tab:compare} lists the quantities used and the agreement expected in each case.
All diagnostics are computed from the snapshots of the simulations by evaluating the kinetic disk, the exact fluid torus and the numerical solution on the same cells.
For each model we record as functions of time the normalized one-norm of the density error, $\|\delta\rho\|_1=\sum|\delta\rho|/\sum\rho_{\rm exact}$ with $\delta\rho=\rho-\rho_{\rm exact}$; the density-weighted spreads of the canonical energy $E_c=-(hu_t+\tfrac{q}{m}A_t)$ and angular momentum $L_c=hu_\phi+\tfrac{q}{m}A_\phi$ of Eq.~(\ref{eq:canon}), $\langle|E_c-\emax|\rangle$ and $\langle|L_c-M\lz|\rangle$, which vanish for the exact solution; the equatorial inner and outer edges, defined at $\rho=10^{-3}\rho_{\max}$; the radius of rotation reversal; the angular velocity at the density maximum; the accretion rate $\dot M(r)=-2\pi\int\sqrt{-g}\,\rho u^r\,\dd\theta$; and the mass outside the volume of the exact torus.
The rest mass on the grid is written $\mathcal{M}$, with initial value $\mathcal{M}_0$, to distinguish it from the mass $M$ of the black hole, and $\mathcal{M}_{\rm in}$ is the rest mass inside the volume of the exact torus.
Two controls test the force itself: Q1 evolved without the Lorentz force must leave its equilibrium within one or two orbits, whereas Q1 and Q1r, which have opposite signs of $\beta$, must both remain close to equilibrium.
The comparisons of N1, N2 and Q2 with N1L3, N2L3 and Q2L3, which differ only in resolution, show whether a slow departure from equilibrium is numerical; for a second-order scheme it should be about four times larger at the lower resolution.
For the strongly coupled torus Q3a, the series at $\ell_{\rm ref}=4$, $5$ and $6$ with the original formulation and the run Q3aC with the canonical formulation separate the error of the formulation from that of the resolution.

\begin{table*}[t]
\centering
\caption{Quantities used to compare the simulations with the analytic solutions}
\label{tab:compare}
{\renewcommand{\arraystretch}{1.0}\setlength{\tabcolsep}{5pt}
\begin{tabular}{p{4.4cm}p{4.6cm}p{7.0cm}}
\hline\hline
Quantity & Kinetic disk vs.\ fluid torus & Use in the comparison\\
\hline
\noalign{\vskip 2pt}
\raggedright Disk boundary, cusp, inner and outer edges & \raggedright identical & \raggedright numerical accuracy and stability; drift of the edges in time\tabularnewline \noalign{\vskip 4pt}
\raggedright Surface of rotation reversal, $\lz=(q/mM)A_\phi$ & \raggedright identical & \raggedright direct test of the Lorentz force and of its sign\tabularnewline \noalign{\vskip 4pt}
\raggedright Canonical energy and angular momentum [Eq.~(\ref{eq:canon})] & \raggedright identical constants & \raggedright conserved along flow lines in the exact problem; their spread measures numerical diffusion and the effect of the atmosphere\tabularnewline \noalign{\vskip 4pt}
\raggedright Angular velocity $\Omega$ & \raggedright equal at the edge; differ by $\approx1\%$ inside (Q1, Q1r, Q2) & \raggedright orbital frequency; time scale of any instability\tabularnewline \noalign{\vskip 4pt}
\raggedright Density profile & \raggedright different: linear (kinetic) vs.\ cubic (fluid) decline at the edge & \raggedright not expected to agree; measures how much of the kinetic structure a fluid retains\tabularnewline \noalign{\vskip 4pt}
\raggedright Shape of the azimuthal current $J_\phi$ & \raggedright similar, with different weighting & \raggedright compared after scaling to the maximum\tabularnewline \noalign{\vskip 4pt}
\raggedright Accretion rate through the cusp (Q2) & \raggedright no kinetic counterpart (stationary disk) & \raggedright overflow rate as a function of $\emax-\varepsilon_{\rm cusp}$ in the presence of the force\tabularnewline \noalign{\vskip 4pt}
\raggedright Open column along the field lines (Q4) & \raggedright edges given by $w_\infty=\emax$ [Eq.~(73) of Ref.~\cite{Doruchowski:2026bes}] & \raggedright width of the column far from the black hole; stability of the open disk\tabularnewline[2pt]
\hline
\end{tabular}}
\end{table*}

\section{Results}\label{sec:results}

We present the models in the order of increasing complexity of their physics (Table~\ref{tab:models}): the neutral reference tori N1 and N2, the weakly coupled charged tori Q2 and Q1 with their controls, the strongly coupled tori Q3a, Q3b and Q4, and the magnetized tori M1--M3.

\subsection{The neutral reference torus N1}\label{sec:resN1}

\begin{figure*}[t]
\centering
\includegraphics[width=0.92\textwidth]{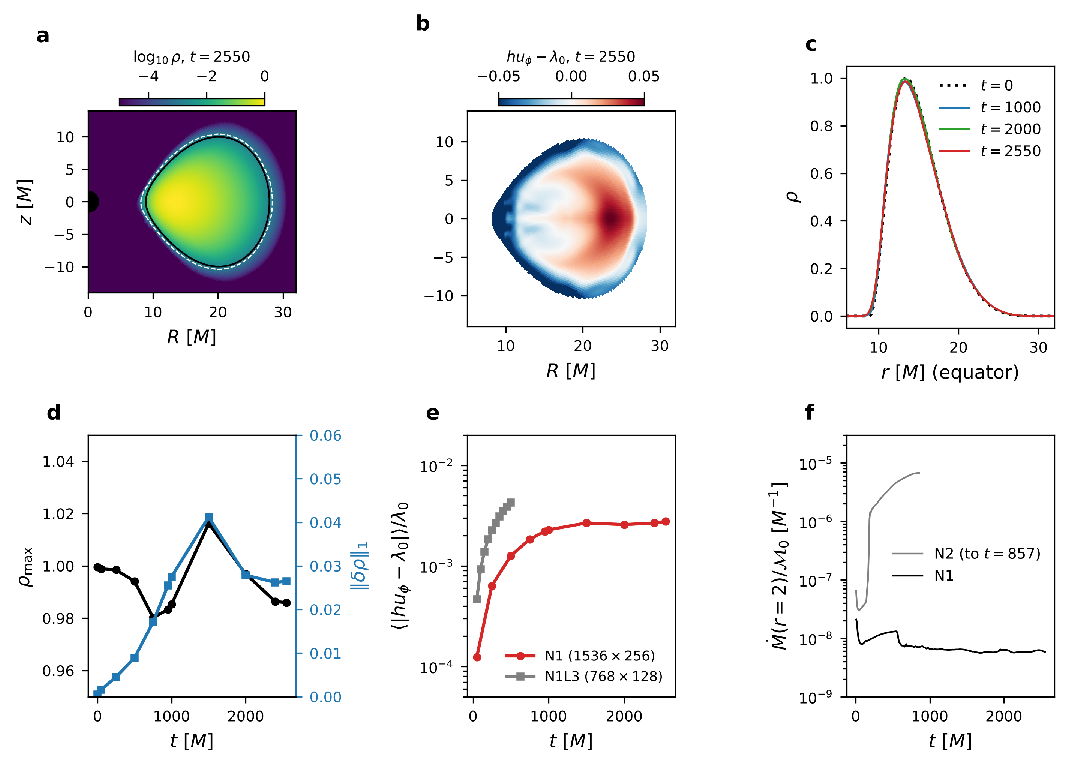}
\caption{Model N1. (a) Logarithm of the rest-mass density at $t=2550\,M$, with the surface $\rho=10^{-3}\rho_{\max}$ at $t=2550\,M$ (white, dashed) and at $t=0$ (black); the black disk is the horizon. (b) Deviation of the specific angular momentum $hu_\phi$ from $\lz=4$ at $t=2550\,M$ where $\rho>10^{-3}\rho_{\max}$. (c) Density along the equator at $t=0$, $1000$, $2000$ and $2550\,M$. (d) Maximum density (black) and density error $\|\delta\rho\|_1$ (blue). (e) Density-weighted spread of $hu_\phi$ relative to $\lz$ over $\rho>10^{-3}\rho_{\max}$, for N1 and for N1L3 at half the resolution. (f) Rest-mass accretion rate through $r=2\,M$ relative to the initial rest mass on the grid, averaged over $10\,M$, for N1 and, for comparison, N2 during its first $857\,M$.}
\label{fig:N1}
\end{figure*}

Model N1 is the uncharged counterpart of the disk of Fig.~1 of \citet{Doruchowski:2026bes}: a constant-$\ell$ torus around a black hole with $a=0.8$, with $\lz=4.0$ and $\emax=0.974679$, extending on the equator from $r=8.76$ to $29.65$ with its density maximum at $r=13.42$ (Table~\ref{tab:derived}).
In contrast to N2, it lies far below its cusp ($\varepsilon_{\rm cusp}=1.308$ at $r=1.92$), so that it cannot overflow, and it is the torus that M1--M3 thread with the Wald field.
We evolved it on the $1536\times256$ grid of Table~\ref{tab:grid}, with the absorbing layer at $72\le r\le80\,M$, to $t=2550\,M$, which is 8.1 orbital periods at the density maximum; the run was stopped there, after its diagnostics had stopped changing.
The run completed without failures of the primitive-variable inversion and without the limiters on the Lorentz factor or the temperature acting anywhere; the entropy fallback acted only in six cells in the first step, and the safeguards of the inversion near the horizon acted only inside the horizon.
Table~\ref{tab:N1} lists the diagnostics at intervals of $500\,M$, and Fig.~\ref{fig:N1} shows the final state and the evolution.

The torus remains in its equilibrium for the whole run.
The density maximum stays between $0.980$ and $1.016$ and within five radial cells of its initial position, at $r=13.20$--$13.45$; the angular velocity at the density maximum agrees with that of the exact torus at the same position to better than 0.4\% at all times; and 99.96\% of the rest mass remains inside the volume of the initial torus.
The equatorial profiles at $t=1000$, $2000$ and $2550\,M$ lie on the initial one (Fig.~\ref{fig:N1}c).
The density error $\|\delta\rho\|_1$ rises to $2.8\%$ by $t=1000\,M$, reaches $4.1\%$ at $t=1500\,M$, when the density maximum is at its highest, and returns to $2.6\%$ at $t=2550\,M$; it follows a slow oscillation of the torus about its equilibrium rather than a drift (Fig.~\ref{fig:N1}d).
The specific angular momentum $hu_\phi$ deviates from $\lz$ on average by $0.011$, or $2.8\times10^{-3}\lz$, at $t=2550\,M$, and this deviation has stopped growing after $t\approx1500\,M$ (Fig.~\ref{fig:N1}e).
As in N2, the deviation is organized in a smooth pattern, with $hu_\phi$ slightly below $\lz$ near the inner edge and slightly above it toward the outer edge (Fig.~\ref{fig:N1}b), the signature of a weak outward transport of angular momentum by numerical viscosity.
Its only visible consequence is a slow spreading of the inner edge: the edge at $\rho=10^{-3}\rho_{\max}$ moves inward by $0.77\,M$, from $r=8.93$ to $8.16$, the outer edge outward by $0.46\,M$, and the rest mass inside $r=10\,M$ grows from $2.2\times10^{-3}$ to $3.9\times10^{-3}\mathcal{M}_0$.

The torus does not accrete.
The rate through $r=2\,M$ is $1.1\times10^{-8}\mathcal{M}_0$ per unit time during the first $500\,M$ and $6\times10^{-9}\mathcal{M}_0$ after $t\approx1500\,M$, and the accreted gas carries a specific angular momentum $\dot L/\dot M=0.19$, twenty times below $\lz$: it is gas of the atmosphere, not of the torus (Fig.~\ref{fig:N1}f).
In $2550\,M$ the accreted mass is $1.9\times10^{-5}\mathcal{M}_0$ and the floors add $1.5\times10^{-5}\mathcal{M}_0$, almost all of it in the atmosphere beyond $r=10\,M$, so that the rest mass on the grid changes by only $-4.5\times10^{-6}$ of its initial value.
This contrasts with N2, which lies $2.4\times10^{-4}$ below its cusp and overflows at about $2\times10^{-5}\mathcal{M}_0$ per unit time, more than three thousand times the rate of N1 (Sec.~\ref{sec:resN2}).
The two neutral tori thus separate the two effects of the numerical viscosity: in both it redistributes angular momentum at the level of a few $10^{-3}\lz$, but only in a torus that nearly fills its Roche lobe does this open the cusp.

Model N1L3, which repeats N1 at half the resolution in each direction to $t=500\,M$, shows that these deviations are numerical.
At $t=500\,M$ the spread of $hu_\phi$ is 3.4 times and $\|\delta\rho\|_1$ 3.7 times larger in N1L3, corresponding to orders of convergence of 1.75 and 1.87, and the inner edge of N1L3 has moved inward twice as far, to $r=8.14$ against $8.52$ (Fig.~\ref{fig:N1}e).
The weakly coupled torus Q1r, with the same black hole and $\beta=-0.01$, reaches a comparable state, with a spread of $L_c$ of $2.0\times10^{-3}\lz$ and $\|\delta\rho\|_1=1.9$--$3.1\%$ at $t=2000\,M$ (Sec.~\ref{sec:resQ1}), so that a weak test-charge force does not degrade the equilibrium.

\begin{table}[t]
\centering
\caption{Diagnostics of model N1}
\label{tab:N1}
\footnotesize\setlength{\tabcolsep}{3pt}
\begin{tabular}{rcccccc}
\hline\hline
$t$ & $\rho_{\max}$ & $r(\rho_{\max})$ & $\mathcal{M}/\mathcal{M}_0$ & $\|\delta\rho\|_1$ & $\langle|hu_\phi-\lz|\rangle$ & $\Omega/\Omega_{\rm exact}$\\
\hline
0    & 1.000 & 13.45 & 1.0000 & 0.0005 & $1\times10^{-7}$ & 1.0000\\
500  & 0.994 & 13.45 & 1.0000 & 0.009 & 0.0050 & 1.0036\\
1000 & 0.985 & 13.20 & 1.0000 & 0.028 & 0.0091 & 1.0003\\
1500 & 1.016 & 13.20 & 1.0000 & 0.041 & 0.0107 & 0.9996\\
2000 & 0.997 & 13.25 & 1.0000 & 0.028 & 0.0103 & 1.0000\\
2550 & 0.986 & 13.35 & 1.0000 & 0.026 & 0.0111 & 1.0006\\
\hline
\end{tabular}
\tablecomments{$\mathcal{M}/\mathcal{M}_0$: rest mass on the grid relative to its initial value; $\|\delta\rho\|_1$ and the density-weighted spread of $hu_\phi$ are computed where $\rho>10^{-3}\rho_{\max}$ (Sec.~\ref{sec:diag}); $\Omega/\Omega_{\rm exact}$: angular velocity at the density maximum relative to that of the exact torus at the same position. $\mathcal{M}/\mathcal{M}_0$ changes by less than $5\times10^{-6}$ during the run, which was stopped at $t=2550\,M$.}
\end{table}

\subsection{The neutral reference torus N2}\label{sec:resN2}

\begin{figure*}[t]
\centering
\includegraphics[width=0.92\textwidth]{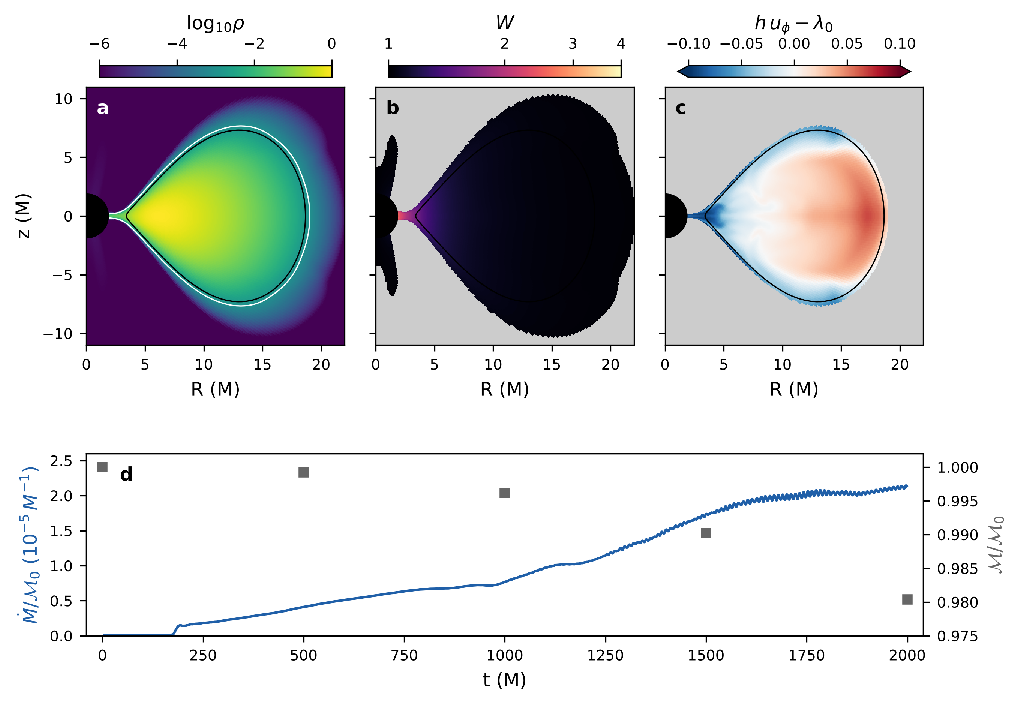}
\caption{Model N2. (a)--(c) State at $t=2000\,M$ in the meridional plane, $R=r\sin\theta$, $z=r\cos\theta$: (a) logarithm of the rest-mass density, with the surface $\rho=10^{-3}\rho_{\max}$ at $t=2000\,M$ (white) and the initial surface (black); (b) Lorentz factor where $\rho>10^{-6}$; (c) deviation of the specific angular momentum $hu_\phi$ from $\lz=3.2$ where $\rho>10^{-3}\rho_{\max}$. The black disk is the horizon. (d) Rest-mass accretion rate through the inner boundary relative to the initial rest mass on the grid, averaged over $10\,M$ (line, left axis), and the rest mass on the grid (squares, right axis).}
\label{fig:N2}
\end{figure*}

Model N2 is the uncharged counterpart of the marginal disk of Fig.~2 of \citet{Doruchowski:2026bes}: a constant-$\ell$ torus around a black hole with $a=0.5$, with $\lz=3.2$ and $\emax=0.962078$, which lies only $2.4\times10^{-4}$ below the energy of the cusp, $\varepsilon_{\rm cusp}=0.962318$ at $r=3.10$ (Table~\ref{tab:derived}).
The torus therefore nearly fills its Roche lobe, and its inner edge at $r=3.24$ lies close to the cusp.
We evolved it on the $1024\times256$ grid of Table~\ref{tab:grid} to $t=2000\,M$, which corresponds to 19 orbital periods at the density maximum.
The run completed without failures of the primitive-variable inversion, without the entropy fallback, and without the limiters on the Lorentz factor or the temperature acting in any cell outside the horizon.
Table~\ref{tab:N2} lists the diagnostics of Sec.~\ref{sec:diag} at intervals of $500\,M$, and Fig.~\ref{fig:N2} shows the final state and the accretion history.

The body of the torus remains close to the exact equilibrium for the whole run.
The density maximum stays within 2\% of its initial value and moves inward by $0.18\,M$, about three radial cells, from $r=6.40$ to $6.22$.
The angular velocity at the density maximum agrees with that of the exact torus at the same position to better than 0.5\% at all times.
The surface $\rho=10^{-3}\rho_{\max}$ at $t=2000\,M$ follows the initial surface closely, apart from the region near the cusp (Fig.~\ref{fig:N2}a), and 99.9\% of the rest mass remains inside the volume of the initial torus.
The specific angular momentum $hu_\phi$, which equals $\lz$ in the exact solution, deviates from it by $0.016$ on average, or 0.5\%; the deviation is organized in a smooth pattern in which $hu_\phi$ is slightly lower than $\lz$ near the inner tip and slightly higher toward the outer edge (Fig.~\ref{fig:N2}c), as expected from a weak outward transport of angular momentum.
The density error $\|\delta\rho\|_1$ grows to 7.8\% at $t=2000\,M$, mostly because of the small inward displacement of the density profile.

The main evolution is a steady overflow through the cusp.
After $t\approx175\,M$ a thin stream leaves the inner tip of the torus, crosses the cusp along the equator and falls into the black hole, where it reaches Lorentz factors of 2--4 (Fig.~\ref{fig:N2}a,b).
The accretion rate through the inner boundary, normalized by the initial rest mass on the grid $\mathcal{M}_0$, rises from $2\times10^{-7}\,M^{-1}$ during the first $200\,M$ to $1.7\times10^{-5}\,M^{-1}$ at $t\approx1500\,M$ and levels off at about $2\times10^{-5}\,M^{-1}$ after $t\approx1600\,M$ (Fig.~\ref{fig:N2}d).
The time integral of this rate, $0.0198\,\mathcal{M}_0$, equals the decrease of the rest mass on the grid, $0.0196\,\mathcal{M}_0$, so that the mass is lost almost entirely by accretion and the floors contribute a negligible amount.
The accreted gas carries a specific angular momentum $\dot L/\dot M=3.12$, about 2.5\% below $\lz$, consistent with the deficit of $hu_\phi$ at the inner tip.

This behavior is the overflow of a torus that nearly fills its Roche lobe~\cite{Abramowicz1978,Kozlowski1978}: a relative change of the binding energy of order $10^{-4}$ near the inner edge is enough to open the cusp, and the slow numerical redistribution of angular momentum provides such a change.
The rate of overflow in N2 is therefore set by the numerical viscosity of the scheme and is not a physical prediction; its role in this paper is that of a reference for model Q2, which has the same black hole and lies as close to its cusp ($\emax-\varepsilon_{\rm cusp}=-1.5\times10^{-4}$); the two models are compared in Sec.~\ref{sec:resQ2}.
Model N2L3, which repeats N2 at half the resolution in each direction, tests this interpretation: if the overflow is driven by numerical viscosity, it must start earlier and be faster in N2L3. This is what we find. In N2L3 the accretion rate exceeds $10^{-6}\mathcal{M}_0$ per unit time at $t\approx110\,M$, against $t\approx185\,M$ in N2; averaged over $200\,M$ it is 17 times larger than in N2 at $t=200$--$400\,M$ and still 4.6 times larger at the end of the run, and N2L3 loses 13.4\% of its rest mass in $2000\,M$, against 2.0\% for N2. As in N2, the time integral of the accretion rate equals the decrease of the rest mass on the grid, and the accreted gas carries $\dot L/\dot M=3.09$. The spread of $hu_\phi$ is 2.7--3.0 times larger at the lower resolution, which corresponds to an order of convergence of about 1.5 (Fig.~\ref{fig:res}a, c and d).

\begin{table}[t]
\centering
\caption{Diagnostics of model N2}
\label{tab:N2}
\footnotesize\setlength{\tabcolsep}{3pt}
\begin{tabular}{rcccccc}
\hline\hline
$t$ & $\rho_{\max}$ & $r(\rho_{\max})$ & $\mathcal{M}/\mathcal{M}_0$ & $\|\delta\rho\|_1$ & $\langle|hu_\phi-\lz|\rangle$ & $\Omega/\Omega_{\rm exact}$\\
\hline
0    & 1.000 & 6.40 & 1.0000 & 0.0005 & $1\times10^{-7}$ & 1.0000\\
500  & 1.010 & 6.17 & 0.9992 & 0.044 & 0.0085 & 0.9954\\
1000 & 1.007 & 6.28 & 0.9962 & 0.048 & 0.0110 & 0.9953\\
1500 & 0.980 & 6.22 & 0.9902 & 0.060 & 0.0132 & 0.9971\\
2000 & 0.980 & 6.22 & 0.9804 & 0.078 & 0.0158 & 0.9957\\
\hline
\end{tabular}
\tablecomments{As Table~\ref{tab:N1}.}
\end{table}

\subsection{The marginal charged torus Q2}\label{sec:resQ2}

Model Q2 is the fluid counterpart of the marginal disk of Fig.~2 of \citet{Doruchowski:2026bes}, with $a=0.5$, $\beta=-0.01$, $\lz=3.2$ and $\emax=0.971944$.
Its energy lies $1.5\times10^{-4}$ below that of the cusp, $\varepsilon_{\rm cusp}=0.972097$ at $r=3.19$, so that Q2 is even closer to filling its Roche lobe than N2; its inner edge is at $r=3.29$, about three radial cells from the cusp.
With $|\beta|=0.01$ the gyration period, $\pi M/|\beta|\approx314\,M$, exceeds the orbital period at the density maximum, $85\,M$, so that the Lorentz force is a correction to the balance between gravity, pressure and rotation rather than its dominant term.
We evolved Q2 on the $1024\times256$ grid of Table~\ref{tab:grid} to $t=2000\,M$, or 23.5 orbits.
In this run the azimuthal component of the Lorentz force is applied in the source step together with the other components (Sec.~\ref{sec:code}).
Apart from three cell updates at $t=0$ and $t\approx300\,M$ that required the entropy inversion, the run proceeded without failures of the primitive-variable inversion and without the limiters on the Lorentz factor or the temperature acting outside the horizon.
Table~\ref{tab:Q2} lists the diagnostics, and Fig.~\ref{fig:Q2} shows the final state and the accretion history together with that of N2.

The charged torus remains close to its exact equilibrium for the whole run.
The canonical angular momentum $L_c=hu_\phi+(q/m)A_\phi$, which equals $\lz$ in the exact solution, deviates from it by $0.44\%$ of $\lz$ on average at $t=2000\,M$, with a pattern similar to that of N2: slightly below $\lz$ in the inner part of the torus and slightly above it near the outer edge (Fig.~\ref{fig:Q2}c).
The angular velocity at the density maximum agrees with that of the exact fluid torus at the same position to better than $0.5\%$, and it stays $0.7$--$1.1\%$ below that of the kinetic disk, the difference between the fluid and the kinetic disk found already in the initial state (Table~\ref{tab:derived}).
The correlation between the azimuthal current $\rho u_\phi$ of the run and the current of the kinetic disk, evaluated on the cells of the kinetic disk, remains at $0.91$, its initial value.
The density maximum moves inward by six radial cells, from $r=5.92$ to $5.69$, and its value varies by a few percent, reaching $1.044$ at $t=2000\,M$; the surface $\rho=10^{-3}\rho_{\max}$ remains close to the initial surface (Fig.~\ref{fig:Q2}a), and $99.96\%$ of the rest mass stays inside the volume of the initial torus.

Q2 overflows through its cusp, as N2 does, but much more weakly and in a different manner.
Its accretion rate is intermittent: thin streams open across the cusp at $t\approx560$--$800\,M$, $1250$--$1400\,M$ and after $1800\,M$, and nearly close in between, so that the rate, averaged over $10\,M$, varies between $4\times10^{-8}$ and $4.5\times10^{-6}$ of the initial rest mass per unit time (Fig.~\ref{fig:Q2}d).
N2, in contrast, accretes steadily after $t\approx175\,M$ at a rate that grows to $2\times10^{-5}\,M^{-1}$.
Over $2000\,M$ Q2 loses $0.21\%$ of its rest mass, about ten times less than N2 on the same grid, although it lies closer to its cusp; this factor holds at $\ell_{\rm ref}=4$ only and decreases to two at $\ell_{\rm ref}=3$ (see below).
As in N2, the time integral of the accretion rate equals the decrease of the rest mass on the grid, and the accreted gas carries a specific angular momentum $\dot L/\dot M=3.11$, close to $\lz$.

\begin{figure*}[t]
\centering
\includegraphics[width=0.92\textwidth]{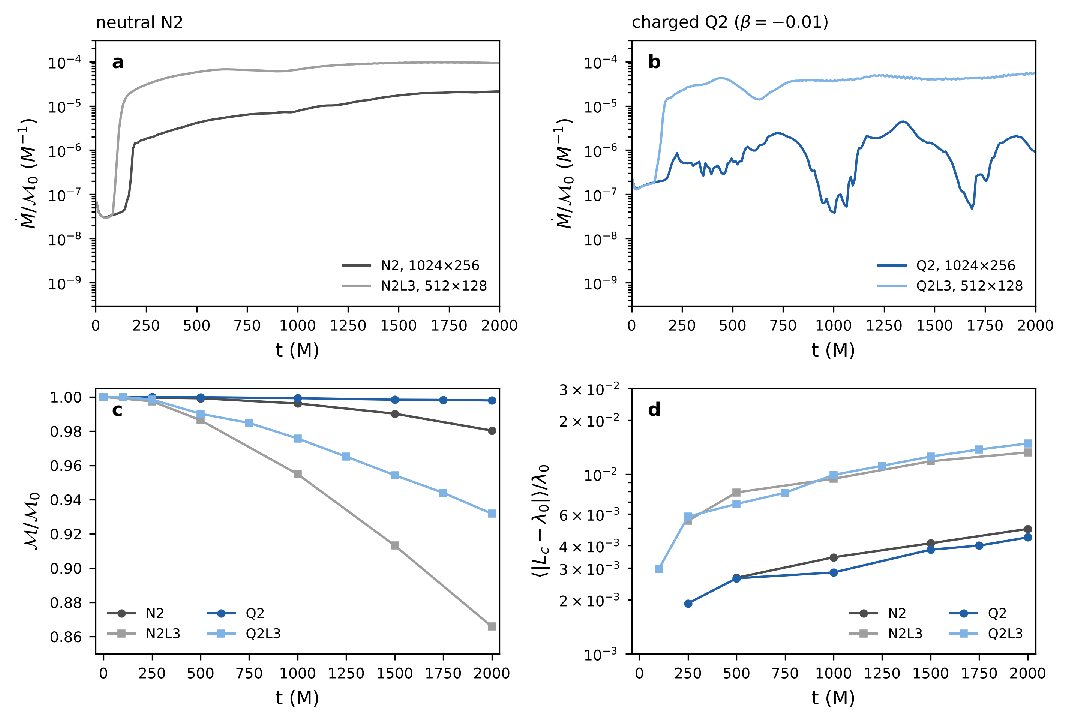}
\caption{Resolution dependence of the overflow through the cusp. (a), (b) Rest-mass accretion rate through $r=2$ relative to the initial rest mass on the grid, averaged over $10\,M$, for N2 and Q2 on the $1024\times256$ grid (dark) and N2L3 and Q2L3 on the $512\times128$ grid (light). (c) Rest mass on the grid relative to its initial value. (d) Density-weighted spread of the canonical angular momentum relative to $\lz$ over $\rho>10^{-3}\rho_{\max}$ ($hu_\phi$ for the neutral tori).}
\label{fig:res}
\end{figure*}

\begin{figure*}[t]
\centering
\includegraphics[width=0.92\textwidth]{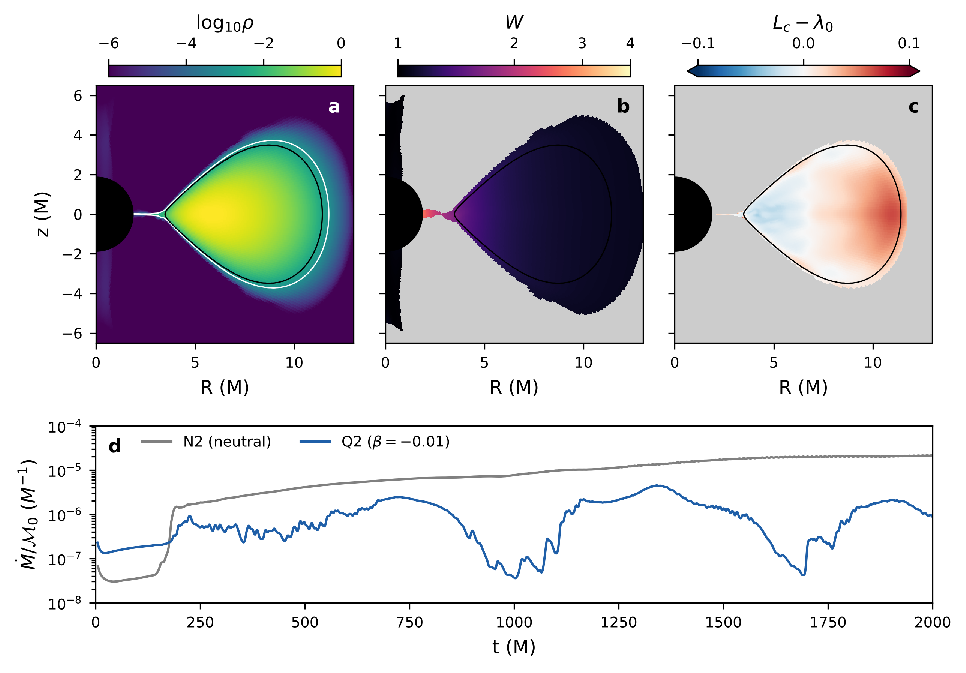}
\caption{Model Q2. (a)--(c) State at $t=2000\,M$, as in Fig.~\ref{fig:N2}, with (c) the deviation of the canonical angular momentum $L_c=hu_\phi+(q/m)A_\phi$ from $\lz=3.2$. (d) Rest-mass accretion rate through the inner boundary relative to the initial rest mass on the grid, averaged over $10\,M$, for Q2 (blue) and N2 (gray).}
\label{fig:Q2}
\end{figure*}

The weaker and intermittent overflow of Q2 is consistent with the additional confinement that the Lorentz force provides at the inner edge, but the comparison does not isolate the force.
The two tori share the black hole and $\lz$, but they differ in energy, size and mass, with outer edges at $r=11.9$ and $20.7$, and in both runs the rate of overflow is set by the numerical viscosity of the scheme.
The ratio of the two rates might be expected to depend less on the scheme than either rate; models N2L3 and Q2L3, which repeat N2 and Q2 at half the resolution, test whether it is independent of the grid.
It is not.
At half the resolution Q2L3 overflows continuously after $t\approx140\,M$, instead of intermittently after $t\approx560\,M$ as Q2, at $2$--$5\times10^{-5}$ of its initial rest mass per unit time, and it loses $6.8\%$ of its rest mass in $2000\,M$, 33 times more than Q2, whereas N2L3 loses 6.8 times more than N2 (Fig.~\ref{fig:res}).
The ratio of the mass lost by N2 to that lost by Q2 is therefore $2.0$ at the lower resolution and $9.5$ at the higher one.
As in N2, the time integral of the accretion rate of Q2L3 equals the decrease of its rest mass, the accreted gas carries $\dot L/\dot M=3.17$, and the spread of the canonical angular momentum is $3.0$--$3.5$ times larger than in Q2 (Fig.~\ref{fig:res}d).
At each resolution the spreads of N2 and Q2 agree to within $15\%$ at $t=2000\,M$ ($0.50\%$ and $0.44\%$ of $\lz$ at $\ell_{\rm ref}=4$, $1.3\%$ and $1.5\%$ at $\ell_{\rm ref}=3$), so that the departure from equilibrium inside the torus is set by the grid and not by the charge, whereas the overflow through the cusp is not.
Both rates of overflow are numerical and neither is converged at $\ell_{\rm ref}=4$; what the two resolutions establish is that the charged torus overflows less than the neutral one at both resolutions, and that the difference grows with resolution, so that the overflow of Q2 decreases faster than that of N2 as the numerical viscosity is reduced.

\begin{table}[t]
\centering
\caption{Diagnostics of model Q2}
\label{tab:Q2}
\footnotesize\setlength{\tabcolsep}{2.5pt}
\begin{tabular}{rcccccc}
\hline\hline
$t$ & $\rho_{\max}$ & $r(\rho_{\max})$ & $\mathcal{M}/\mathcal{M}_0$ & $\|\delta\rho\|_1$ & $\langle|L_c-\lz|\rangle/\lz$ & $\Omega/\Omega_{\rm exact}$\\
\hline
0    & 0.999 & 5.92 & 1.0000 & 0.0008 & $4\times10^{-8}$ & 1.0000\\
500  & 1.005 & 5.61 & 0.9998 & 0.065 & 0.0026 & 0.9959\\
1000 & 1.005 & 5.80 & 0.9993 & 0.033 & 0.0028 & 0.9995\\
1500 & 1.011 & 5.69 & 0.9984 & 0.049 & 0.0038 & 0.9973\\
2000 & 1.044 & 5.69 & 0.9979 & 0.054 & 0.0044 & 0.9970\\
\hline
\end{tabular}
\tablecomments{As Table~\ref{tab:N1}, with the canonical angular momentum $L_c=hu_\phi+(q/m)A_\phi$ in place of $hu_\phi$ and its spread given relative to $\lz$.}
\end{table}

\subsection{The weakly coupled torus Q1 and its controls}\label{sec:resQ1}

Model Q1 is the fluid counterpart of the disk of Fig.~1 of \citet{Doruchowski:2026bes}, with $a=0.8$, $\beta=+0.01$, $\lz=4$ and $\emax=\sqrt{0.95}$; its density maximum lies at $r=11.6$, where the orbital period is $350\,M$, and the gyration period is $\pi M/|\beta|\approx314\,M$.
Although the coupling is weak, the Lorentz force is not a small correction for this torus.
At the density maximum the vector-potential term of the canonical angular momentum is $(q/m)A_\phi=1.36$, so that the kinetic part $hu_\phi=\lz-(q/m)A_\phi=2.65$ is far below the value $3.72$ of a circular geodesic at the same radius; the rotation alone cannot balance gravity, and the radial Lorentz force supplies the missing support.
Q1 is evolved together with two controls, all on grids of $1024\times256$ cells: the same initial torus without the Lorentz force, and model Q1r, in which the sign of $\beta$ is reversed.

\begin{figure*}[t]
\centering
\includegraphics[width=0.92\textwidth]{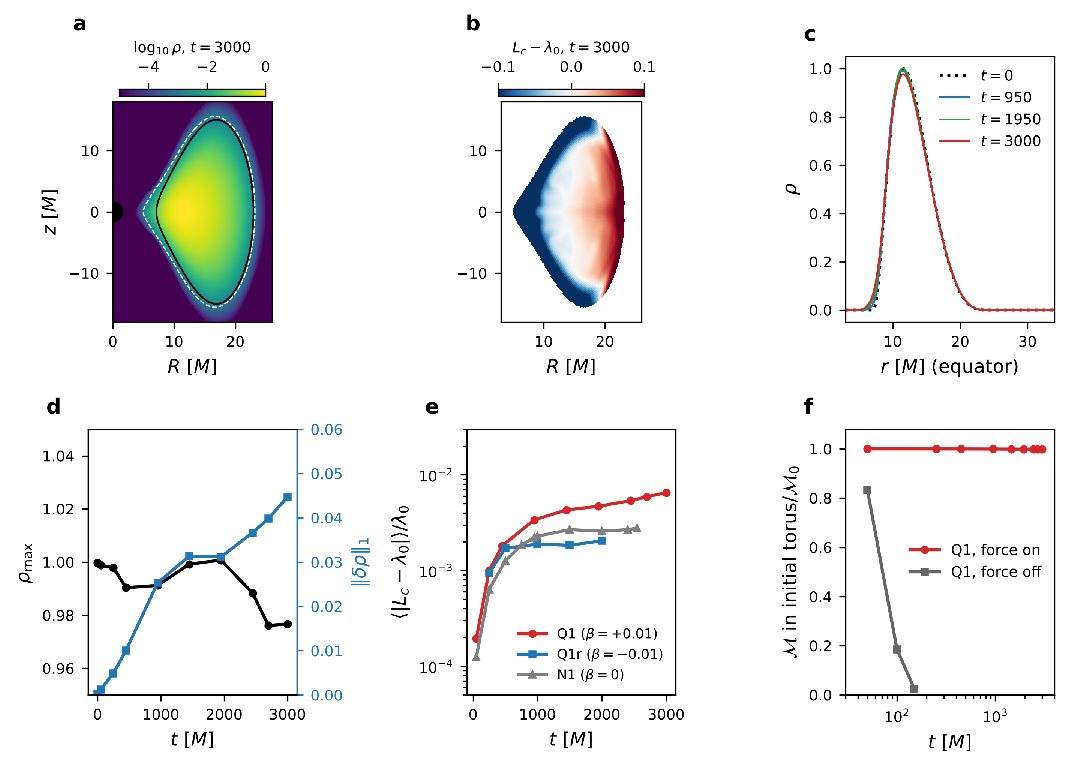}
\caption{Model Q1 with the Lorentz force. (a) Logarithm of the rest-mass density at $t=3000\,M$, with the surface $\rho=10^{-3}\rho_{\max}$ at $t=3000\,M$ (white, dashed) and at $t=0$ (black); the black disk is the horizon. (b) Deviation of the canonical angular momentum $L_c=hu_\phi+(q/m)A_\phi$ from $\lz=4$ at $t=3000\,M$ where $\rho>10^{-3}\rho_{\max}$. (c) Density along the equator at $t=0$, $950$, $1950$ and $3000\,M$. (d) Maximum density (black) and density error $\|\delta\rho\|_1$ (blue). (e) Density-weighted spread of $L_c$ relative to $\lz$ over $\rho>10^{-3}\rho_{\max}$ for Q1, Q1r and N1 ($hu_\phi$ for N1). (f) Fraction of the initial rest mass inside the volume of the initial torus for Q1 with and without the Lorentz force.}
\label{fig:Q1}
\end{figure*}

With the Lorentz force, Q1 was evolved to $t=3000\,M$, which is 8.6 orbital periods and 9.5 gyration periods at the density maximum; the run was stopped there.
It completed without failures of the primitive-variable inversion, the limiter on the Lorentz factor acted only in a few cells of the atmosphere in the first step, and the safeguards of the inversion near the horizon acted only inside the horizon (Table~\ref{tab:Q1ctrl}, Fig.~\ref{fig:Q1}).
The torus stays in its equilibrium for the whole run.
The density maximum remains between $0.977$ and $1.001$ and within three radial cells of its initial position, at $r=11.48$--$11.65$, and the angular velocity there agrees with that of the exact torus to within $0.8\%$ during the first $500\,M$ and to within $0.4\%$ afterwards.
The equatorial profiles at $t=950$, $1950$ and $3000\,M$ lie on the initial one, the outer edge moves outward by only $0.23\,M$, and $99.83\%$ of the rest mass remains inside the volume of the initial torus at $t=3000\,M$ (Fig.~\ref{fig:Q1}a,c).
The torus does not accrete: the rate through $r=2\,M$ settles at about $4\times10^{-9}\mathcal{M}_0$ per unit time, and the accreted gas carries a specific angular momentum $\dot L/\dot M=0.57$, seven times below $\lz$, so that it is gas of the atmosphere; in $3000\,M$ the accreted mass is $1.3\times10^{-5}\mathcal{M}_0$, the floors add $1.1\times10^{-5}\mathcal{M}_0$ in the atmosphere beyond $r=10\,M$, and the rest mass on the grid changes by $-2\times10^{-6}$ of its initial value.

The deviations from the exact solution grow slowly and, unlike in N1 and Q1r, have not stopped growing by the end of the run.
The spread of the canonical angular momentum reaches $0.34\%$ of $\lz$ at $t=950\,M$ and increases nearly linearly afterwards, to $0.47\%$ at $t=1950\,M$ and $0.65\%$ at $t=3000\,M$, while the density error $\|\delta\rho\|_1$ rises from $2.5\%$ to $3.1\%$ and $4.5\%$ (Fig.~\ref{fig:Q1}d,e).
The deviation has the same structure as in N1: $L_c$ is slightly below $\lz$ near the inner edge and at the surface, and slightly above it in the outer part of the torus (Fig.~\ref{fig:Q1}b).
Its visible consequence is a steady creep of the inner edge, which moves inward from $r=7.17$ to $5.90$ at $t=950\,M$, $5.39$ at $t=1950\,M$ and $4.98$ at $t=3000\,M$, at about $0.4\,M$ per $1000\,M$ in the second half of the run; the gas involved is tenuous, and the rest mass inside $r=6\,M$ is $8\times10^{-5}\mathcal{M}_0$ at the end.
For comparison, at the same black hole and $\lz$ the spread of $L_c$ levels off at $0.20\%$ in Q1r and at $0.28\%$ in N1, whose inner edge moves inward by $0.77\,M$ in $2550\,M$, and the inner edge of Q1r does not move at all.
The creep in Q1 is therefore the numerical transport of angular momentum that is present in all the tori, acting more strongly in a torus whose rotation alone cannot support it: in Q1 the kinetic angular momentum at the density maximum is 29\% below the geodesic value, so that gas that loses a little $L_c$ near the inner edge has less centrifugal support to stop it than in N1, and none of the extra confinement that the field provides in Q1r.
Separating the contributions of the torque and of the resolution requires a run with the canonical formulation or at a higher resolution; the main result of this section does not depend on this separation.
With the force, the torus remains in equilibrium for 8.6 orbits, with 99.8\% of its mass in place, while the same torus without the force loses 97.5\% of its mass from the volume of the initial torus within $150\,M$ (Fig.~\ref{fig:Q1}f).

Without the Lorentz force the torus has no equilibrium.
It starts with the angular momentum of Q1 but loses the radial support of the field, and it falls toward the black hole within a fraction of an orbit.
At $t=50\,M$ the density maximum has moved from $r=11.6$ to $5.8$ and risen to $1.77$, the inner edge has moved from $r=7.2$ to $4.3$, and 17\% of the rest mass has left the volume of the initial torus; the spread of the canonical angular momentum has grown from $5\times10^{-8}$ to $0.15\,\lz$.
At $t=100\,M$ the gas is concentrated near the black hole, with a density maximum of $82$ at $r=2.5$ and 56\% of the rest mass at $r<4$, and by $t=150\,M$, less than half of the orbital period, 79\% of the initial rest mass has crossed the horizon (Table~\ref{tab:Q1ctrl}).
The run was stopped by the safety check of the code at $t=173\,M$, when a cell of the plunging gas at $r=2.34$, $\theta=0.33$ exceeded the stopping limits of the code; the evolution up to $t=150\,M$ is unaffected.
This control confirms that the equilibrium of Q1 rests on the Lorentz force, and that a code without the force cannot hold this torus even for one orbit.

\begin{figure*}[t]
\centering
\includegraphics[width=0.92\textwidth]{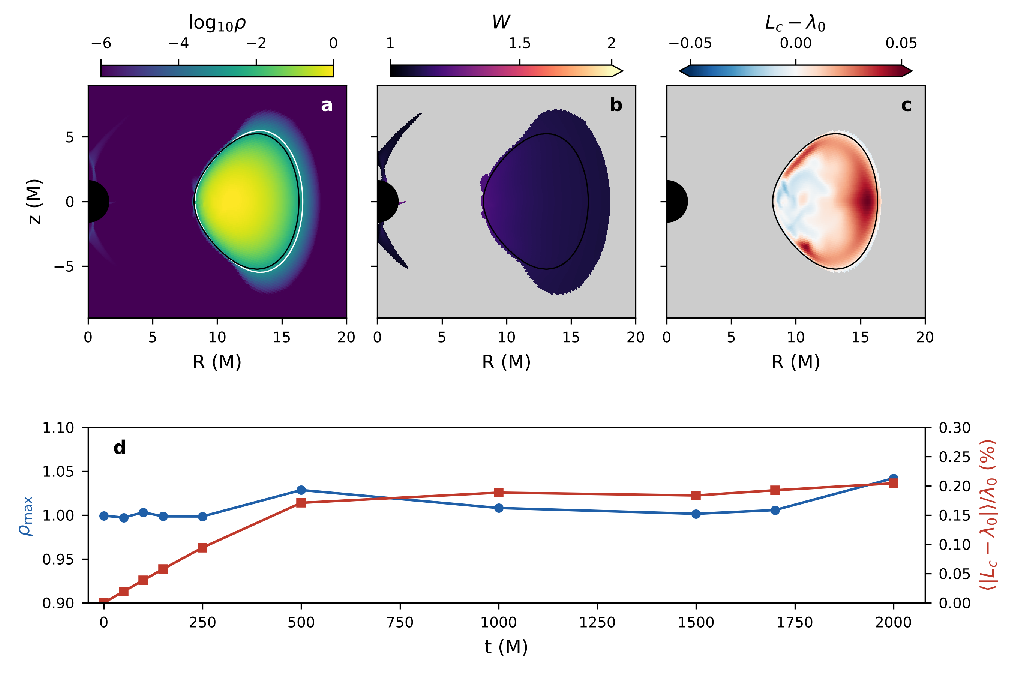}
\caption{Model Q1r. (a)--(c) State at $t=2000\,M$, as in Fig.~\ref{fig:Q2}, with (c) the deviation of the canonical angular momentum from $\lz=4$. (d) Maximum density (circles, left axis) and density-weighted spread of the canonical angular momentum relative to $\lz$ (squares, right axis) as functions of time.}
\label{fig:Q1r}
\end{figure*}

In model Q1r, with $\beta=-0.01$, the force has the opposite sign and confines the gas instead of supporting it.
For $\emax=\sqrt{0.95}$ no bound torus exists with this sign (Sec.~\ref{sec:models}), and Q1r uses $\emax=1.0$; its density maximum lies at $r=11.1$, where $(q/m)A_\phi=-1.25$ and $hu_\phi=5.25$ exceeds the geodesic value $3.65$, so that the rotation would fling the gas outward and the field holds it in.
We evolved Q1r to $t=2000\,M$, or 11.2 orbits at the density maximum, with the azimuthal force applied in the source step.
The run completed without failures of the primitive-variable inversion and without the limiters on the Lorentz factor or the temperature acting outside the horizon, and the torus remains close to its exact equilibrium throughout (Table~\ref{tab:Q1ctrl}, Fig.~\ref{fig:Q1r}).
The spread of the canonical angular momentum grows to $0.17\%$ of $\lz$ during the first $500\,M$ and then levels off at $0.18$--$0.20\%$; it is largest near the outer surface of the torus, and no cell inside $\rho=10^{-3}\rho_{\max}$ deviates from $\lz$ by more than $0.05$ (Fig.~\ref{fig:Q1r}c).
The angular velocity at the density maximum agrees with that of the exact fluid torus at the same position to within $0.21\%$, the density maximum moves by at most $0.24\,M$, or five radial cells, and its value varies between $1.00$ and $1.04$, and the equatorial edges at $\rho=10^{-3}\rho_{\max}$ move by less than $0.3\,M$.
The torus has no cusp near its inner edge, and the accretion through $r=2$ remains negligible: after an initial adjustment the rate settles at about $1.2\times10^{-8}$ of the initial rest mass per unit time, and the mass accreted over the run is $3.8\times10^{-5}\mathcal{M}_0$; the rest mass on the grid decreases by $2.6\times10^{-5}\mathcal{M}_0$, and $99.97\%$ of it remains inside the volume of the initial torus.
Both signs of the coupling therefore produce tori that stay in equilibrium, while the same torus without the force collapses, as expected if the fluid model captures the dynamical role of the Lorentz force in the kinetic disks.

\begin{table}[t]
\centering
\caption{Diagnostics of model Q1 and its controls}
\label{tab:Q1ctrl}
\footnotesize\setlength{\tabcolsep}{2pt}
\begin{tabular}{rcccccc}
\hline\hline
$t$ & $\rho_{\max}$ & $r(\rho_{\max})$ & $\mathcal{M}/\mathcal{M}_0$ & $\mathcal{M}_{\rm in}/\mathcal{M}$ & $\langle|L_c-\lz|\rangle/\lz$ & $\Omega/\Omega_{\rm exact}$\\
\hline
\multicolumn{7}{l}{Q1 with the Lorentz force}\\
0    & 1.000 & 11.60 & 1.00000 & 1.0000 & $3\times10^{-8}$ & 1.0000\\
450  & 0.990 & 11.65 & 1.00000 & 0.9998 & 0.0018 & 1.0080\\
950  & 0.991 & 11.54 & 1.00000 & 0.9995 & 0.0034 & 1.0008\\
1950 & 1.001 & 11.48 & 1.00000 & 0.9989 & 0.0047 & 0.9967\\
3000 & 0.977 & 11.54 & 1.00000 & 0.9983 & 0.0065 & 0.9977\\
\hline
\multicolumn{7}{l}{Q1 without the Lorentz force}\\
0    & 1.000 & 11.60 & 1.0000 & 1.000 & $3\times10^{-8}$ & 1.0000\\
50   & 1.77 & 5.85 & 1.0000 & 0.833 & 0.15 & --\\
100  & 82.1 & 2.45 & 1.0000 & 0.185 & 0.41 & --\\
150  & 27.4 & 1.13 & 0.215 & 0.115 & 0.59 & --\\
\hline
\multicolumn{7}{l}{Q1r ($\beta=-0.01$)}\\
0    & 0.999 & 11.15 & 1.00000 & 1.0000 & $5\times10^{-8}$ & 1.0000\\
500  & 1.028 & 10.91 & 0.99999 & 0.9999 & 0.0017 & 1.0021\\
1000 & 1.008 & 11.01 & 0.99999 & 0.9998 & 0.0019 & 0.9996\\
1500 & 1.001 & 11.06 & 0.99998 & 0.9998 & 0.0018 & 1.0000\\
2000 & 1.042 & 10.91 & 0.99997 & 0.9997 & 0.0020 & 1.0008\\
\hline
\end{tabular}
\tablecomments{As Table~\ref{tab:Q2}; $\mathcal{M}_{\rm in}/\mathcal{M}$: fraction of the rest mass inside the volume of the initial torus. Without the force the density maximum lies inside the horizon at $t=150\,M$, and $\Omega/\Omega_{\rm exact}$ is not defined once the torus has left its equilibrium position.}
\end{table}

\subsection{The strongly coupled torus Q3a: formulation and resolution}\label{sec:resQ3a}

Model Q3a has $a=0.5$, $\beta=+0.5$, $\lz=20$ and $\emax=1.4$.
Its equatorial edges lie at $r=5.68$ and $6.90$, but it extends along the field lines to $|z|=18.7$, and its density maximum lies at $r=6.27$, where the orbital period is $709\,M$ and the gyration period $\pi M/|\beta|$ is $6.3\,M$ (Table~\ref{tab:derived}).
At this coupling the canonical angular momentum is almost entirely carried by the field.
On the equator the vector-potential term $(q/m)A_\phi$ rises from $16.2$ at the inner edge to $24.2$ at the outer edge, so that the kinetic part $hu_\phi=\lz-(q/m)A_\phi$ falls from $+3.8$ to $-4.2$ across the torus; it changes sign at the reversal radius $r_{\rm rev}=6.32$, close to the density maximum, where $hu_\phi\approx0.2$.
The inner part of the torus therefore co-rotates with the black hole and the outer part counter-rotates, and the Lorentz force, not the rotation, holds the gas in place.

\begin{figure*}[t]
\centering
\includegraphics[width=0.92\textwidth]{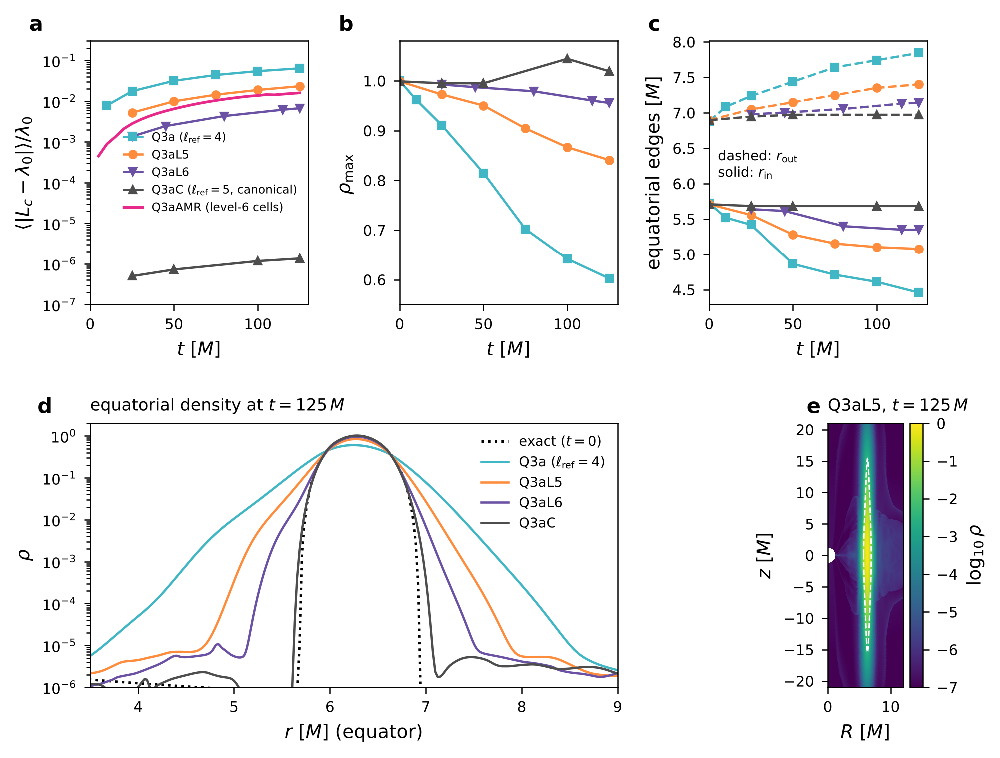}
\caption{The Q3a series. (a) Density-weighted spread of the canonical angular momentum relative to $\lz$ over $\rho>10^{-3}\rho_{\max}$ for Q3a at $\ell_{\rm ref}=4$, Q3aL5 and Q3aL6 (original formulation), Q3aC (canonical formulation, $\ell_{\rm ref}=5$) and the adaptive run Q3aAMR (level-6 cells, Appendix~\ref{app:amr}). (b) Maximum density. (c) Equatorial inner (solid) and outer (dashed) edges at $\rho=10^{-3}\rho_{\max}$. (d) Density along the equator at $t=125\,M$, with the exact initial profile (dotted). (e) Density of Q3aL5 at $t=125\,M$; the dashed line is the $\rho=10^{-3}$ contour of the initial torus.}
\label{fig:Q3a}
\end{figure*}

This structure makes Q3a a sensitive test of how the azimuthal torque is discretized.
In the exact torus every fluid element carries the same canonical angular momentum $L_c=\lz$, although its kinetic and field parts each vary across the torus by about 40\% of $\lz$.
In the original formulation the kinetic part is transported by the fluxes of $S_\phi$, and the torque of the field is added afterwards in the source step.
The two updates are computed from different quantities at different stages of the step, so that they do not cancel exactly; each step leaves a small residual in $L_c$, the residuals accumulate as a drift of $L_c$, and the torus spreads.
In the canonical formulation of Sec.~\ref{sec:code} the code transports $L_c$ itself, with the torque computed from the same mass fluxes as the flux update, so that the sum of the two parts stays at $\lz$ and the torus keeps its shape.
To separate the effect of the formulation from that of the resolution, Q3a was evolved with the original formulation on grids of $768\times256$ ($\ell_{\rm ref}=4$) and $1536\times512$ cells (Q3aL5), and with the canonical formulation on the $1536\times512$ grid (Q3aC), and the runs are compared at $t=125\,M$, or 0.18 orbital periods and 20 gyration periods at the density maximum (Table~\ref{tab:Q3a}, Fig.~\ref{fig:Q3a}).

With the original formulation neither run keeps the equilibrium, although both complete without failures of the primitive-variable inversion.
The density-weighted spread of the canonical angular momentum grows almost linearly in time, from $5.2\times10^{-3}\lz$ at $t=25\,M$ to $2.3\times10^{-2}\lz$ at $t=125\,M$ in Q3aL5, and from $1.8\times10^{-2}\lz$ to $6.4\times10^{-2}\lz$ at $\ell_{\rm ref}=4$ (Fig.~\ref{fig:Q3a}a).
The torus spreads accordingly: by $t=125\,M$ the density maximum has fallen to $0.84$ in Q3aL5 and to $0.60$ at $\ell_{\rm ref}=4$, the inner edge has moved inward to $r=5.08$ and $4.46$, the outer edge outward to $r=7.40$ and $7.84$, and 4.2\% and 14.3\% of the rest mass have left the volume of the initial torus (Fig.~\ref{fig:Q3a}b--d).
Doubling the resolution reduces the spread by a factor of 3.4 at $t=25\,M$ and 2.7 at $t=125\,M$, which corresponds to an effective order of convergence of 1.5--1.75; the departure from equilibrium is therefore a discretization error and not a physical instability.
The uniform run at $\ell_{\rm ref}=6$ (Q3aL6, $3072\times1024$ cells), evolved to $t=125\,M$, continues this convergence.
Its spread grows linearly in time, by $5.4\times10^{-5}\lz$ per unit time, from $1.4\times10^{-3}\lz$ at $t=25\,M$ to $6.7\times10^{-3}\lz$ at $t=125\,M$; it is 3.8 and 3.5 times smaller than in Q3aL5 at these times, which corresponds to an effective order of 1.9 and 1.8 between $\ell_{\rm ref}=5$ and $\ell_{\rm ref}=6$.
At $t=125\,M$ its density maximum is $0.956$, its edges are at $r=5.35$ and $7.14$, $\|\delta\rho\|_1=0.073$, and 99.0\% of the rest mass remains inside the volume of the initial torus (Fig.~\ref{fig:Q3a}).
The primitive-variable inversion never failed in Q3aL6, and neither the limit on the Lorentz factor nor that on the temperature was applied.

With the canonical formulation the torus stays in its exact equilibrium on the same grid.
The spread of $L_c$ is $5\times10^{-7}\lz$ at $t=25\,M$ and $1.4\times10^{-6}\lz$ at $t=125\,M$, about $1.7\times10^4$ times smaller than in Q3aL5.
The inner edge moves by one radial cell, from $r=5.71$ to $5.68$, the outer edge by three cells, from $6.90$ to $6.97$, the density maximum stays between $0.995$ and $1.044$, and 99.96\% of the rest mass remains inside the volume of the initial torus.
The density error $\|\delta\rho\|_1$ reaches $0.015$ within the first $25\,M$ and grows only to $0.020$ by $t=125\,M$, compared with $0.24$ for Q3aL5 and $0.57$ at $\ell_{\rm ref}=4$.
In all four uniform runs the rest mass on the grid changes by $5\times10^{-6}$ of its initial value; in Q3aL5 the mass accreted through the horizon is $7.7\times10^{-6}\mathcal{M}_0$.
In Q3aL5 the outer atmosphere beyond $r\approx25$ drains during the run and is held at the density floor; this region does not reach the torus by $t=125\,M$, and the mass added by the floors is of order $10^{-5}$ of the rest mass.

For strongly coupled tori the formulation of the torque, not the resolution, therefore decides whether the equilibrium is preserved: halving the cell size reduces the error by a factor of three to four, while the canonical formulation reduces it by four orders of magnitude on the same grid.
The adaptive run of Appendix~\ref{app:amr}, which uses the original formulation with the finest cells at the edges and surfaces of the torus, lies between Q3aL5 and Q3aL6: over the whole run its spread is 1.4--2.3 times smaller than in Q3aL5 and 1.7--2.6 times larger than in Q3aL6, with about one fifth of the cells of Q3aL6.
The other strongly coupled models, Q3b and Q4, are therefore evolved with the canonical formulation (Secs.~\ref{sec:resQ3b} and~\ref{sec:resQ4}).

\begin{table*}[t]
\centering
\caption{Diagnostics of the Q3a series at $t=125\,M$}
\label{tab:Q3a}
\footnotesize\setlength{\tabcolsep}{3pt}
\begin{tabular}{lcccccc}
\hline\hline
Run & $\rho_{\max}$ & $r_{\rm in}$ & $r_{\rm out}$ & $\mathcal{M}_{\rm in}/\mathcal{M}$ & $\|\delta\rho\|_1$ & $\langle|L_c-\lz|\rangle/\lz$\\
\hline
$t=0$ (exact) & 0.999 & 5.71 & 6.90 & 1.000 & 0.001 & $5\times10^{-8}$\\
Q3a ($\ell_{\rm ref}=4$) & 0.603 & 4.46 & 7.84 & 0.857 & 0.571 & $6.4\times10^{-2}$\\
Q3aL5 & 0.841 & 5.08 & 7.40 & 0.958 & 0.240 & $2.3\times10^{-2}$\\
Q3aL6 & 0.956 & 5.35 & 7.14 & 0.990 & 0.073 & $6.7\times10^{-3}$\\
Q3aC & 1.019 & 5.68 & 6.97 & 0.9996 & 0.020 & $1.4\times10^{-6}$\\
Q3aAMR$^{a}$ & 0.878 & 5.32 & 7.18 & 0.985 & 0.149 & $1.6\times10^{-2}$\\
\hline
\end{tabular}
\tablecomments{Q3a at $\ell_{\rm ref}=4$ ($768\times256$), Q3aL5 ($1536\times512$) and Q3aL6 ($3072\times1024$) use the original formulation of the azimuthal torque, Q3aC ($1536\times512$) the canonical formulation. $^{a}$: adaptive grid with levels 3--6 and the original formulation (Appendix~\ref{app:amr}); the spread of $L_c$ is evaluated over the cells of level-6 blocks. Edges at $\rho=10^{-3}\rho_{\max}$ on the equator; $\mathcal{M}_{\rm in}/\mathcal{M}$: fraction of the rest mass inside the volume of the initial torus; $\|\delta\rho\|_1$ and the spread of $L_c$ as defined in Sec.~\ref{sec:diag}. The first row gives the initial state on the $1536\times512$ grid.}
\end{table*}

\subsection{The hot strongly coupled torus Q3b}\label{sec:resQ3b}

\begin{figure*}[t]
\centering
\includegraphics[width=0.92\textwidth]{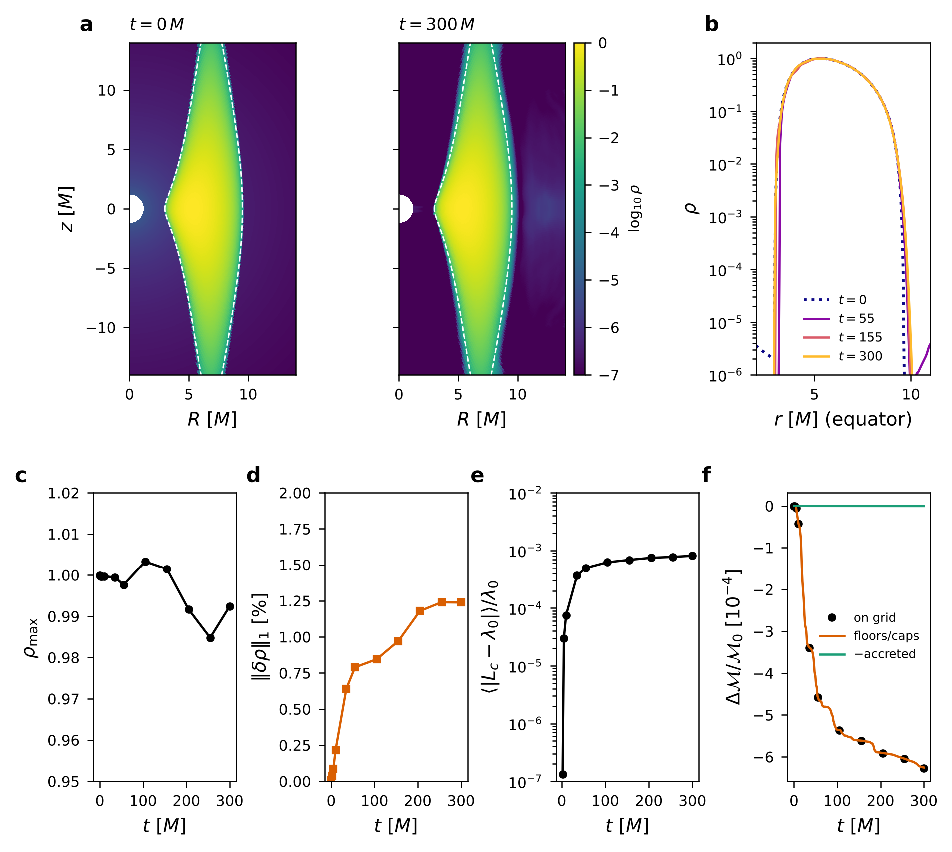}
\caption{Model Q3bC (canonical formulation, $\ell_{\rm ref}=4$). (a) Density at $t=0$ and $t=300\,M$; the dashed line is the $\rho=10^{-3}$ contour of the initial torus. (b) Density along the equator at $t=0$, $55$, $155$ and $300\,M$. (c) Maximum density. (d) Density error $\|\delta\rho\|_1$. (e) Density-weighted spread of the canonical angular momentum relative to $\lz$ over $\rho>10^{-3}\rho_{\max}$. (f) Change of the rest mass on the grid (points), the running integral of the mass added by the floors and the limits on the Lorentz factor (negative: removed), and minus the running integral of the mass accreted through the inner boundary.}
\label{fig:Q3b}
\end{figure*}

Model Q3b has $a=0.5$, $\beta=-0.5$, $\lz=24$ and $\emax=6.2$, and it is the most extreme configuration of the sample (Table~\ref{tab:derived}).
Its maximal enthalpy is $h_{\max}=3.68$, so that at the density maximum the pressure is two thirds of the rest-mass density ($p/\rho=0.67$) and the gas is relativistically hot.
Its equatorial edges lie at $r=2.95$ and $9.64$, the inner edge at only $1.6\,r_+$, and it extends along the field lines to $|z|=19.2$.
The gas also moves relativistically: the Lorentz factor is about 2.3 in the body of the torus and rises to 10--12 in the thin surface layer at the inner edge, already in the exact initial state.
With $\beta<0$ the field term in the canonical angular momentum is negative.
On the equator $(q/m)A_\phi$ falls from $-4.4$ at the inner edge to $-46.6$ at the outer edge, so that the kinetic part $hu_\phi=\lz-(q/m)A_\phi$ rises from $28.4$ to $70.6$, that is, from $1.2\lz$ to $2.9\lz$.
Each of the two parts of $L_c$ therefore varies across the torus by almost twice $\lz$, compared with 40\% of $\lz$ in Q3a, while their sum is constant.
In the terms of Sec.~\ref{sec:resQ3a}, this is the configuration in which an incomplete cancellation of the two updates would matter most, and the one in which the conservative transport of $L_c$ is most needed.
Q3b was therefore evolved only with the canonical formulation (model Q3bC), on the $1024\times256$ grid ($\ell_{\rm ref}=4$), with a Courant number of $0.15$, the Lorentz factor limited to $W\le20$ and the force applied with full weight down to $\rho_f=10^{-10}$ (Sec.~\ref{sec:code}), to $t=300\,M$, which is 6.6 orbital periods and 48 gyration periods at the density maximum (Table~\ref{tab:Q3b}, Fig.~\ref{fig:Q3b}).

The torus keeps its equilibrium over the whole run.
The density maximum stays between $0.985$ and $1.003$ and moves by three radial cells, from $r=5.31$ to $5.42$; the outer edge moves by three cells, from $r=9.52$ to $9.63$; and the inner edge fluctuates by a few cells about its initial position, between $r=2.89$ and $3.23$, and is at $r=2.96$ at $t=300\,M$ (Fig.~\ref{fig:Q3b}a--c).
The surface $\rho=10^{-3}\rho_{\max}$ at $t=300\,M$ follows the initial surface along its whole length, and 99.94\% of the rest mass remains inside the volume of the initial torus.
The density error $\|\delta\rho\|_1$ rises to $0.8\%$ during the first $50\,M$ and to $1.2\%$ by $t=200\,M$, after which it no longer grows (Fig.~\ref{fig:Q3b}d).
The spread of the canonical angular momentum behaves in the same way: it reaches $5\times10^{-4}\lz$ at $t=55\,M$ and $8\times10^{-4}\lz$ at $t=300\,M$, with a growth that has nearly stopped (Fig.~\ref{fig:Q3b}e).
There were no failures of the primitive-variable recovery.

These errors are small, but they are about 500 times larger than in Q3aC ($6.9\times10^{-4}\lz$ at $t=155\,M$, against $1.4\times10^{-6}\lz$ in Q3aC at $t=125\,M$), and their origin is not the torque.
In Q3b the ultra-relativistic surface layer, where the density falls from $10^{-3}$ to the floor, reaches the limit $W=20$: after the first $2\,M$ between 110 and 1700 cells exceed $W=15$ in the snapshots, all at $\rho<10^{-3}$, and in the snapshots between $t=5$ and $55\,M$ and at $t=205\,M$ the limit is also reached within the region $\rho>10^{-3}\rho_{\max}$ over which the diagnostics are taken.
Where the limit acts, the velocity of the cell is reduced, so that $L_c$ is not conserved there, and the limits and the fallbacks of the inversion in the same layer also change the rest mass.
The mass budget makes this explicit (Fig.~\ref{fig:Q3b}f).
The rest mass on the grid decreases by $6.3\times10^{-4}$ of its initial value by $t=300\,M$, and the bookkeeping of the floors, limits and inversion fallbacks shows that the whole of this decrease is mass removed by them in $2<r<10$, that is, in the surface layer of the torus: two thirds of it during the first $50\,M$, while the layer adjusts, and one third during the remaining $250\,M$.
The mass accreted through the inner boundary in the same time is only $4.5\times10^{-7}$ of the initial mass, three orders of magnitude less.
The canonical formulation thus removes the error of the torque in the body of the torus, but it does not remove the error that the limits on the Lorentz factor introduce in its surface layer; for this hot torus the treatment of the surface layer, and not the discretization of the force, sets the accuracy.
A higher limit on $W$, together with a finer grid in the surface layer, for instance by adaptive refinement of the kind tested in Appendix~\ref{app:amr}, is the natural way to reduce it.

Q3b also provides a contrast with the overflow of N2 and Q2.
Its inner edge lies close to the black hole, but its energy lies $0.107$ (1.7\%) below that of its cusp, $\varepsilon_{\rm cusp}=6.307$ at $r=2.52$, a relative margin 70 to 110 times larger than those of N2 ($2.5\times10^{-4}$) and Q2 ($1.5\times10^{-4}$).
The equatorial profiles show no stream at the inner tip in $300\,M$, and after $t=100\,M$ the rate of accretion through the inner boundary stays between $1.2\times10^{-6}$ and $1.9\times10^{-6}$ per unit time in code units, or about $6\times10^{-10}\mathcal{M}_0$ per unit time.
This is consistent with the interpretation of Sec.~\ref{sec:resN2}: the overflow of N2 and Q2 is driven by numerical viscosity acting on tori that nearly fill their Roche lobes, and a torus with a margin of a few percent is not affected by it on these time scales, even when it is hot, relativistically rotating and close to the horizon.

Three conclusions follow from Q3b.
First, a charged torus in which the field part and the kinetic part of the angular momentum each vary by nearly twice $\lz$, and in which the gas is relativistically hot, can be held in its exact equilibrium for many orbits by a code that transports the canonical angular momentum in conservation form.
Second, once the torque is treated in this way, the remaining errors come from the ultra-relativistic surface layer, where the limits on the Lorentz factor act, and they are of order $10^{-3}$ in $L_c$ and in the rest mass over 6.6 orbits.
Third, the evolution of Q3b is close to stationary, so that the fluid counterpart of the kinetic disk with these constants of motion is dynamically stable in axisymmetry over 6.6 orbits.
Q3b has been evolved at a single resolution and only with the canonical formulation, so that the gain from the formulation cannot be quantified for this model alone; Q3a shows it (Sec.~\ref{sec:resQ3a}).

\begin{table*}[t]
\centering
\caption{Diagnostics of model Q3bC}
\label{tab:Q3b}
\footnotesize\setlength{\tabcolsep}{2pt}
\begin{tabular}{rcccccccc}
\hline\hline
$t$ & $\rho_{\max}$ & $r_{\rho\max}$ & $r_{\rm in}$ & $r_{\rm out}$ & $\mathcal{M}_{\rm in}/\mathcal{M}$ & $\|\delta\rho\|_1$ & $\langle|\Delta L_c|\rangle/\lz$ & $\Delta\mathcal{M}/\mathcal{M}_0$\\
\hline
0 & 1.000 & 5.31 & 3.00 & 9.52 & 1.0000 & $9\times10^{-5}$ & $8\times10^{-8}$ & 0\\
55 & 0.998 & 5.31 & 3.23 & 9.55 & 0.9999 & 0.008 & $5.0\times10^{-4}$ & $-4.6\times10^{-4}$\\
155 & 1.001 & 5.31 & 3.00 & 9.63 & 0.9998 & 0.010 & $6.9\times10^{-4}$ & $-5.6\times10^{-4}$\\
300 & 0.992 & 5.42 & 2.96 & 9.63 & 0.9994 & 0.012 & $8.1\times10^{-4}$ & $-6.3\times10^{-4}$\\
\hline
\end{tabular}
\tablecomments{Canonical formulation, $1024\times256$ cells ($\ell_{\rm ref}=4$). Edges at $\rho=10^{-3}\rho_{\max}$ on the equator; $\mathcal{M}_{\rm in}/\mathcal{M}$: fraction of the rest mass inside the volume of the initial torus; $\|\delta\rho\|_1$ and the spread of $L_c$, $\langle|\Delta L_c|\rangle=\langle|L_c-\lz|\rangle$, as in Sec.~\ref{sec:diag}; $\Delta\mathcal{M}/\mathcal{M}_0$: change of the rest mass on the grid. The edges at $t=0$ are those of the initial state on the grid.}
\end{table*}

\subsection{The open disk Q4}\label{sec:resQ4}

\begin{figure*}[t]
\centering
\includegraphics[width=0.92\textwidth]{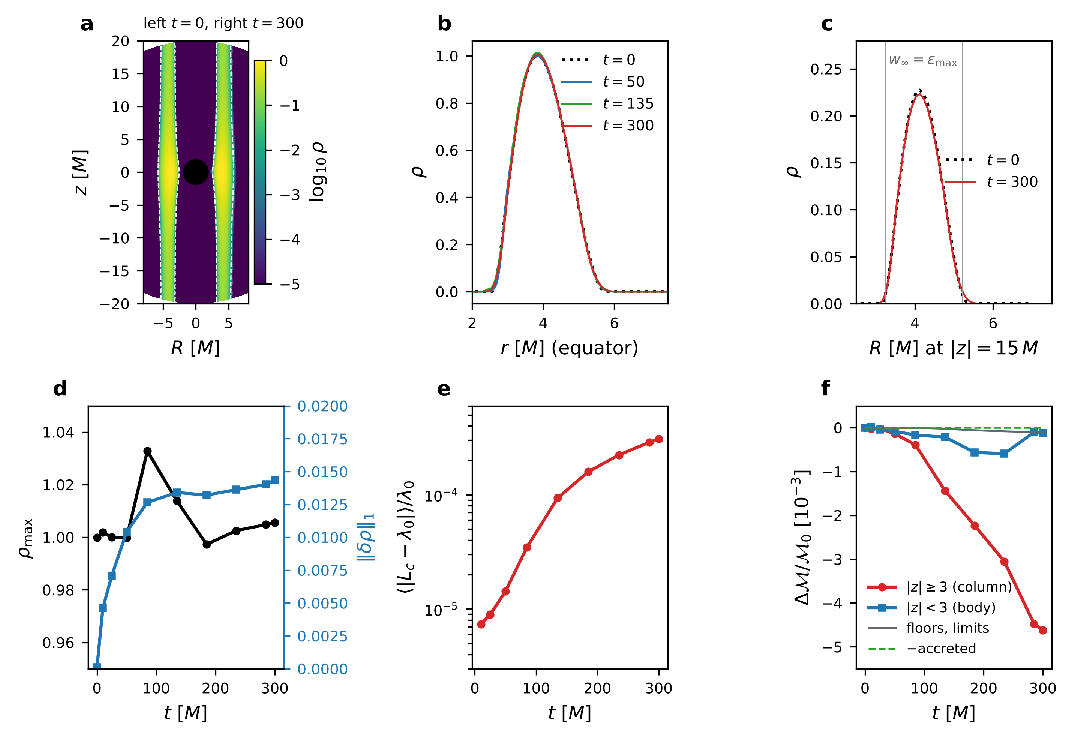}
\caption{Model Q4 (canonical formulation, $\ell_{\rm ref}=5$). (a) Density at $t=0$ (left) and $t=300\,M$ (right); the dashed lines are the $\rho=10^{-3}$ contour of the initial disk. (b) Density along the equator at $t=0$, $50$, $135$ and $300\,M$. (c) Density across the column at $|z|=15\,M$ at $t=0$ and $300\,M$; the gray lines are the edges of the column at $|z|\to\infty$, where $w_\infty=\emax$ [Eq.~(73) of Ref.~\cite{Doruchowski:2026bes}]. (d) Maximum density (black) and density error $\|\delta\rho\|_1$ (blue). (e) Density-weighted spread of the canonical angular momentum relative to $\lz$ over $\rho>10^{-3}\rho_{\max}$. (f) Change of the rest mass in the body ($|z|<3\,M$) and in the column ($|z|\ge3\,M$), the running integral of the mass added by the floors and limits (negative: removed), and minus the running integral of the mass accreted through $r=2\,M$, all relative to the initial mass.}
\label{fig:Q4}
\end{figure*}

Model Q4 is the fluid counterpart of the open disk of Fig.~3 of \citet{Doruchowski:2026bes}, with $a=0.5$, $\beta=+1$, $\lz=17$ and $\emax=3.2$.
Its energy exceeds the escape energy along the field lines, $\varepsilon_{\rm escape}=2a\beta+1=2$, so that the region $\wplus\le\emax$ is not closed: on the equator it extends from $r_{\rm in}=2.554$ to $r_{\rm out}=5.78$, and along the field lines it continues as a column to $|z|\to\infty$ (Table~\ref{tab:derived}, Fig.~\ref{fig:models}).
Far from the black hole the column occupies $3.258\le R\le5.218$, where $w_\infty(R)\le\emax$ (Appendix~\ref{app:pot}).
The disk is hot: $h_{\max}=3.44$ and $p/\rho=0.61$ at the density maximum at $r=3.82$, and the Lorentz factor of its rotation reaches $2.6$ in the region $\rho>0.1$ already in the initial state.
It is also the most strongly coupled model: the field part of the canonical angular momentum on the equator rises from $6.6$ at the inner edge to $33.6$ at the outer edge, so that the kinetic part falls from $+10.4$ to $-16.6$ and changes sign at $r_{\rm rev}=4.12$, close to the density maximum.
The gyration period, $\pi M$, is 42 times shorter than the orbital period at the density maximum, $2\pi/\Omega_{\rm fl}=133\,M$.
In the exact fluid solution the column is static, like the rest of the disk, and is held by the balance of the pressure gradient, gravity and the Lorentz force; no gas escapes along it.
Q4 is evolved with the canonical formulation on a $512\times512$ grid ($\ell_{\rm ref}=5$) for $r\le20\,M$, with a Courant number of $0.15$, to $t=300\,M$, which is 2.3 orbital periods and 95 gyration periods; the guard cells beyond $r=20\,M$ are held at the analytic solution, so that the column is fed through the outer boundary as in the exact problem (Table~\ref{tab:Q4}, Fig.~\ref{fig:Q4}).

The disk keeps its equilibrium over the whole run.
The density maximum stays within one cell of $r=3.83$ and between $0.997$ and $1.033$, the outer edge moves outward by six radial cells, from $r=5.70$ to $5.92$, and the equatorial profile at $t=300\,M$ lies on the initial one (Fig.~\ref{fig:Q4}b,d).
The column keeps its position and width: at $|z|=15\,M$ its density profile is unchanged (Fig.~\ref{fig:Q4}c), and between $|z|=18$ and $19.5\,M$ its edges move from $R=3.21$ and $5.29$ at $t=0$ to $3.16$ and $5.43$ at $t=300\,M$, close to the asymptotic edges $3.26$ and $5.22$.
At the end of the run 99.88\% of the rest mass is inside the volume of the initial disk.
The density error $\|\delta\rho\|_1$ rises to $1.0\%$ by $t=50\,M$ and to $1.4\%$ by $t=300\,M$, and the spread of the canonical angular momentum grows from $1.4\times10^{-5}\lz$ at $t=50\,M$ to $3.1\times10^{-4}\lz$ at $t=300\,M$ (Fig.~\ref{fig:Q4}e); unlike in Q3b, this growth has not stopped by the end of the run.
The spread of the canonical energy reaches $0.4\%$ of $\emax$ at $t=50\,M$ and $0.8\%$ at $t=300\,M$, with a growth that slows down.
Poloidal motions with a density-weighted root-mean-square $|u^r|$ and $r|u^\theta|$ of about $0.02$, a Mach number of about $0.04$, develop by $t\approx135\,M$ and do not grow afterwards.
There were no failures of the primitive-variable recovery, and the entropy fallback acted in at most a few thousand cell-steps per $5\,M$.

The inner edge is the only part of the disk that changes visibly.
A thin layer with $\rho\approx10^{-3}$ spreads inward from $r=2.58$ to $r=2.32$--$2.39$ after $t\approx100\,M$, and in it the Lorentz factor reaches the limit $W=10$ at $t=135$ and $185\,M$; elsewhere the limit acts only in the atmosphere, at a median density of $10^{-7}$.
This layer does not reach the black hole: Q4 lies $9.2\%$ below the energy of its cusp ($\varepsilon_{\rm cusp}=3.523$ at $r=2.145$), and the mass accreted through $r=2\,M$ in $300\,M$ is $2.5\times10^{-6}\mathcal{M}_0$.
The rest mass on the grid decreases by $4.8\times10^{-3}$ of its initial value by $t=300\,M$ (Fig.~\ref{fig:Q4}f).
The mass of the body of the disk, $|z|<3\,M$, changes by at most $6\times10^{-4}\mathcal{M}_0$ and by $1.2\times10^{-4}\mathcal{M}_0$ at $t=300\,M$, and the floors, limits and inversion fallbacks remove $1.1\times10^{-4}\mathcal{M}_0$ in total, so that $97\%$ of the decrease comes from the column, which loses $0.8\%$ of its mass, at a nearly constant rate of $1.9\times10^{-5}\mathcal{M}_0$ per unit time after $t\approx85\,M$.
Since the scheme conserves the rest mass except at the boundaries and in the floors, this mass leaves through the outer boundary at $r=20\,M$.
It is a numerical drainage of the column at the boundary where the evolved gas meets the analytic guard cells, not an escape of the fluid along the field lines, which the exact solution does not have.
A comparison with the escape of particles along the field lines in the kinetic disk is therefore not possible with the fluid model.

Together with Q3a and Q3b, Q4 completes the picture for the strongly coupled models.
In all three, the canonical formulation holds the torus in its equilibrium, and the remaining errors come from places where the problem itself is difficult rather than from the torque: the ultra-relativistic surface layer in Q3b, and in Q4 the inner surface layer and the boundary through which the column leaves the grid.
At $t=300\,M$ the spread of $L_c$ is $3.1\times10^{-4}\lz$ in Q4 and $8.1\times10^{-4}\lz$ in Q3b, and $\|\delta\rho\|_1$ is $1.4\%$ and $1.2\%$; the change of the mass of the body of Q4 is comparable to the total loss of Q3b (at most $6\times10^{-4}\mathcal{M}_0$, against $6.3\times10^{-4}\mathcal{M}_0$), while the larger total loss of Q4 is the drainage of the column.
The open disk, in which the gas is hot, rotates relativistically, reverses its direction of rotation inside the disk and extends along the field lines beyond the grid, is therefore dynamically stable in axisymmetry over 2.3 orbits.
Q4 has been evolved at a single resolution, on a domain that truncates the column at $r=20\,M$, and for a shorter time than the other models; a larger domain would show whether the drainage of the column depends on the position of the outer boundary, as we expect.

\begin{table}[t]
\centering
\caption{Diagnostics of model Q4}
\label{tab:Q4}
\footnotesize\setlength{\tabcolsep}{2pt}
\begin{tabular}{rccccccc}
\hline\hline
$t$ & $\rho_{\max}$ & $r_{\rm in}$ & $r_{\rm out}$ & $\mathcal{M}_{\rm in}/\mathcal{M}$ & $\|\delta\rho\|_1$ & $\langle|\Delta L_c|\rangle/\lz$ & $\Delta\mathcal{M}/\mathcal{M}_0$\\
\hline
0 & 1.000 & 2.58 & 5.70 & 1.0000 & $1\times10^{-4}$ & $1\times10^{-7}$ & 0\\
25 & 1.000 & 2.61 & 5.81 & 0.9996 & 0.007 & $8.9\times10^{-6}$ & $-7.2\times10^{-5}$\\
50 & 1.000 & 2.54 & 5.84 & 0.9995 & 0.010 & $1.4\times10^{-5}$ & $-2.2\times10^{-4}$\\
135 & 1.014 & 2.32 & 5.88 & 0.9991 & 0.013 & $9.4\times10^{-5}$ & $-1.7\times10^{-3}$\\
300 & 1.006 & 2.36 & 5.92 & 0.9988 & 0.014 & $3.1\times10^{-4}$ & $-4.8\times10^{-3}$\\
\hline
\end{tabular}
\tablecomments{$512\times512$ cells ($\ell_{\rm ref}=5$), $r\le20\,M$, Courant number $0.15$. Edges at $\rho=10^{-3}\rho_{\max}$ on the equator; $\mathcal{M}_{\rm in}/\mathcal{M}$: fraction of the rest mass inside the volume of the initial disk; $\|\delta\rho\|_1$ and $\langle|\Delta L_c|\rangle=\langle|L_c-\lz|\rangle$ as in Sec.~\ref{sec:diag}; $\Delta\mathcal{M}/\mathcal{M}_0$: change of the rest mass on the grid. The edges at $t=0$ are those of the initial state on the grid.}
\end{table}

\subsection{The magnetized tori M1--M3}\label{sec:resM}

\begin{figure*}[t]
\centering
\includegraphics[width=0.85\textwidth]{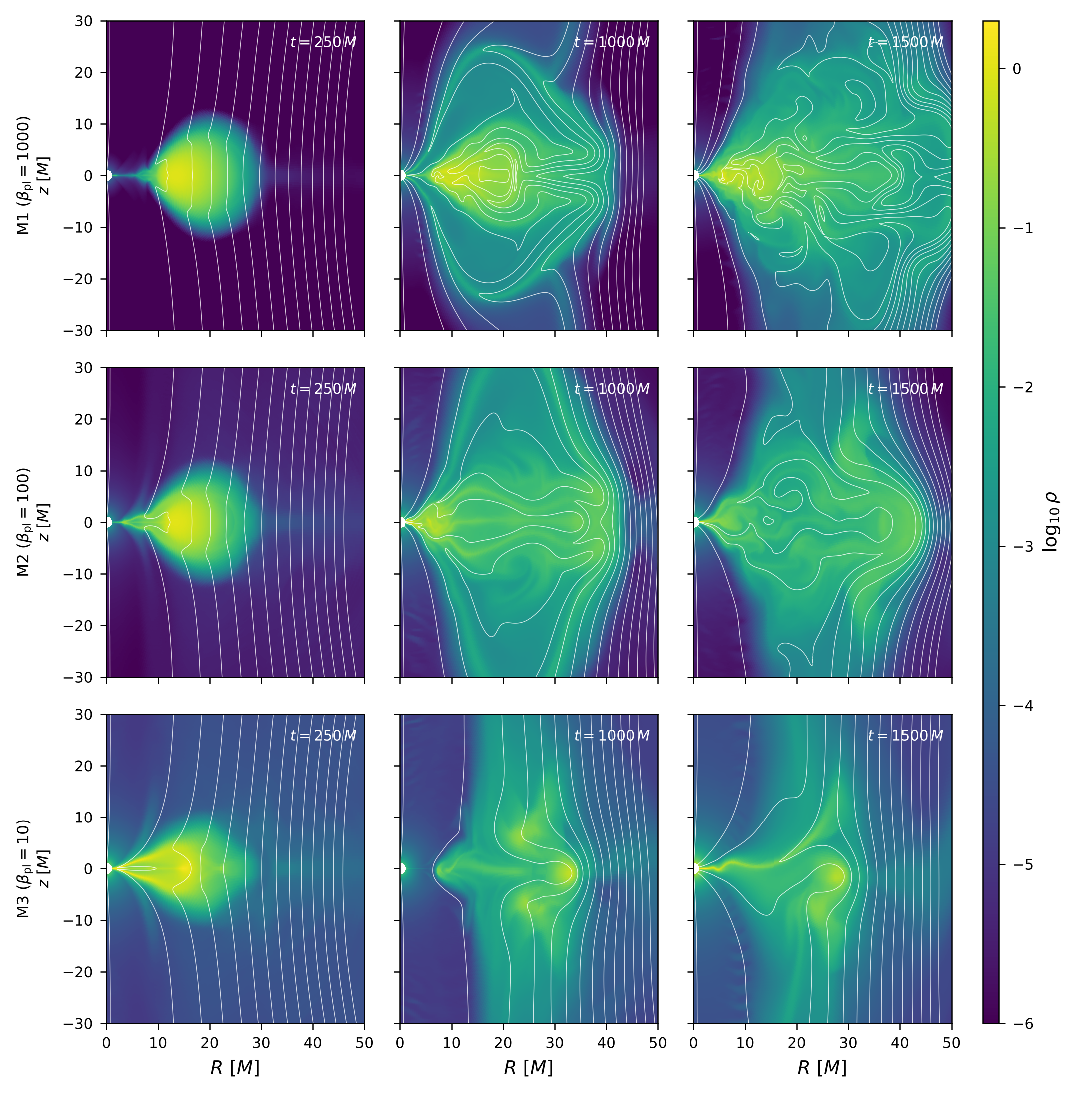}
\caption{Logarithm of the rest-mass density of the magnetized models M1 ($\beta_{\rm pl}=1000$, top), M2 ($\beta_{\rm pl}=100$, middle) and M3 ($\beta_{\rm pl}=10$, bottom) at $t=250$, $1000$ and $1500\,M$. The white lines are contours of the flux function, that is, poloidal field lines.}
\label{fig:Mmaps}
\end{figure*}

\begin{figure*}[t]
\centering
\includegraphics[width=0.92\textwidth]{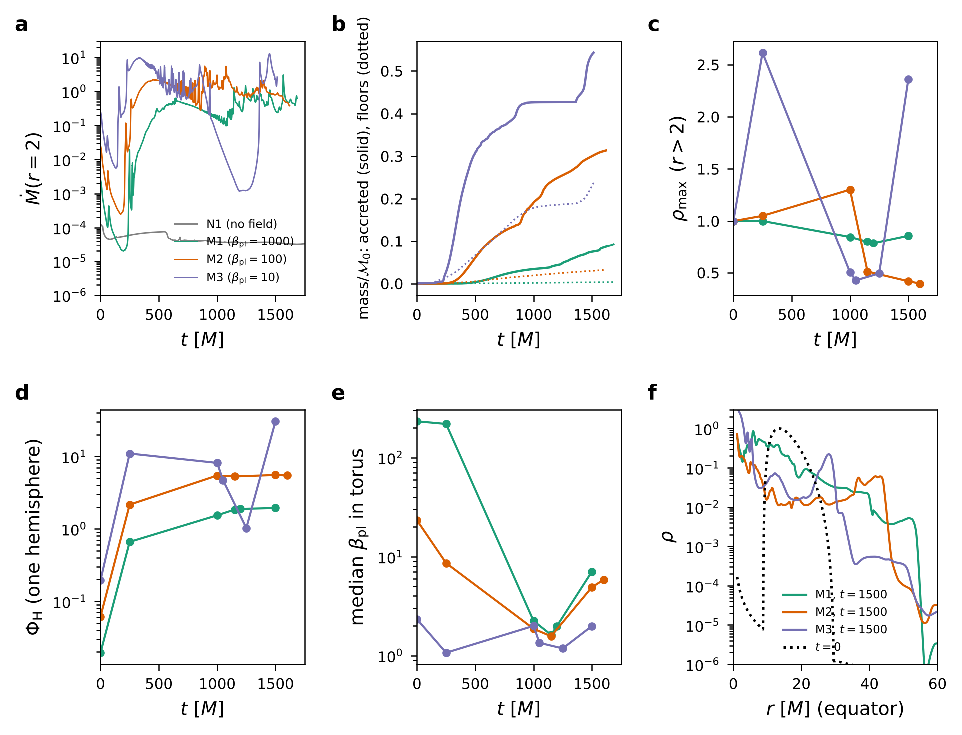}
\caption{Evolution of the magnetized models. (a) Accretion rate through $r=2$, with the unmagnetized torus N1 for comparison. (b) Accreted mass (solid) and mass added by the floors (dotted) relative to the initial rest mass on the grid. (c) Maximum density outside $r=2$. (d) Magnetic flux through one hemisphere of the horizon. (e) Median plasma beta over $\rho>0.1\rho_{\max}$. (f) Density along the equator at $t=0$ and $t=1500\,M$. Panels (c)--(f) are taken from the snapshots; the runs end at $t=1685$, $1621$ and $1515\,M$.}
\label{fig:Mts}
\end{figure*}

Models M1--M3 thread the neutral torus N1 with a dynamical Wald field whose strength gives $\beta_{\rm pl}=1000$, $100$ and $10$ at the density maximum, and evolve it in ideal GRMHD without the test-charge force (Sec.~\ref{sec:models}).
They describe the opposite limit of the Q models: the gas is neutral and perfectly conducting, so that the field is frozen into it and is transported with it, instead of acting on the charges as a fixed external field.
The runs were stopped at $t=1685$, $1621$ and $1515\,M$, or 5.4, 5.2 and 4.8 orbital periods at the initial density maximum, once the evolution described below had been established, and we compare them at $t=1500\,M$ (Table~\ref{tab:M}, Figs.~\ref{fig:Mmaps} and \ref{fig:Mts}).
For comparison, the unmagnetized torus N1 accretes at a rate of $3.6\times10^{-5}$ (code units) through $r=2$ around $t=1500\,M$ and keeps its density maximum at $1.02$ (Sec.~\ref{sec:resN1}).

All three runs proceed without failures of the primitive-variable recovery and without invalid cells, and the divergence of the magnetic field stays at round-off, $|\nabla\cdot\mathbf{B}|\,\Delta x/|B|\lesssim10^{-8}$.
The limit on the magnetization, $b^2/\rho\le50$, acts in the low-density funnel above the black hole, in 7--11\% of the cells of the grid. The limit on the temperature acts there in all three runs during the onset of accretion, at $t\approx150$--$250\,M$, and again in M3 after $t\approx1000\,M$ and in M2 during its last $120\,M$.
The mass that the floors add to the grid grows steeply with the field: by $t=1000\,M$ it is $0.2\%$, $1.9\%$ and $18\%$ of the initial rest mass on the grid, $\mathcal{M}_0$, which lies in the torus to within 0.02\%, 0.2\% and 1.8\% in M1, M2 and M3, and by $t=1500\,M$ it is $0.3\%$, $3.0\%$ and $23\%$, most of it inside $r=2$.

In M1 and M2 the torus first keeps its shape: at $t=250\,M$ its density maximum is $1.00$ and $1.05$, and its outer edge has moved by less than $1\,M$.
The initially poloidal field is meanwhile wound up by the differential rotation: the median ratio of the toroidal to the poloidal field in the torus grows from zero to $0.06$ and $0.3$ at $t=250\,M$ and to $3.6$ and $4.2$ at $t=1000\,M$, and accretion sets in: the accreted mass exceeds 1\% of $\mathcal{M}_0$ at $t=605\,M$ in M1 and at $t=346\,M$ in M2.
By $t=1000\,M$ the field has become dynamically important everywhere in the torus.
The median plasma beta over $\rho>0.1\rho_{\max}$ has fallen from 233 to 2.2 in M1 and from 23 to 1.9 in M2, and 21\% and 33\% of this region have $\beta_{\rm pl}<1$.
The torus has spread outward, with its outer edge moving from $r=28$ to $41$ and $43$, and the torus contains closed loops of poloidal field (Fig.~\ref{fig:Mmaps}).
The accretion rates, averaged over $50\,M$ around $t=1000\,M$, are $0.17$ in M1 and $1.6$ in M2, about $4\times10^3$ and $4\times10^4$ times that of N1, and 3.4\% and 19\% of $\mathcal{M}_0$ have been accreted (Fig.~\ref{fig:Mts}a,b).
The magnetic flux through the horizon has grown with the accreted gas, from $0.019$ to $1.5$ in M1 and from $0.061$ to $5.4$ in M2, that is, to 80 and 90 times the flux of the initial Wald field, so that most of the flux at the horizon has been brought in by the accretion flow (Fig.~\ref{fig:Mts}d).
The ratio $\phi_{\rm BH}=\Phi_{\rm H}/\dot M^{1/2}$ of this flux to the square root of the accretion rate is $3.8$ in M1 and $4.3$ in M2.

After $t\approx1000\,M$ the field in the torus weakens.
In M2 the rms poloidal field over $\rho>0.1\rho_{\max}$ falls by a factor of 3.0 between $t=1000$ and $1500\,M$ (3.3 by $t=1600\,M$), the median ratio of the toroidal to the poloidal field falls from $4.2$ to $1.9$ ($1.5$ at $t=1600\,M$), the median plasma beta rises from $1.9$ to $4.9$ ($5.8$), and the fraction of the torus with $\beta_{\rm pl}<1$ falls from 33\% to 19\% (10\%).
The accretion rate falls with the field, from $1.6$ at $t=1000\,M$ to $0.83$ at $t=1500\,M$ and $0.46$ at $t=1600\,M$, while the flux at the horizon stays at $5.5$, so that $\phi_{\rm BH}$ rises to $6.1$ and $8.0$; by $t=1500\,M$, 30\% of $\mathcal{M}_0$ has been accreted.
In M1 the change is weaker: the rms poloidal field is 17\% below its maximum at $t\approx1150\,M$, the median ratio of the toroidal to the poloidal field stays near $3.8$, and the median plasma beta rises from $2.2$ to $7.1$ while the fraction with $\beta_{\rm pl}<1$ falls from a maximum of 38\% at $t=1150\,M$ to 8\%.
The torus of M1 has meanwhile spread inward and outward: its density maximum has moved from $r=13.4$ to $5.9$ and its outer edge to $r=54$, and it accretes at $0.30$, about $8\times10^3$ times the rate of N1 at the same time, with 7.5\% of $\mathcal{M}_0$ accreted by $t=1500\,M$ (Figs.~\ref{fig:Mmaps} and \ref{fig:Mts}).
The meridional motions do not decay in either model: the rms ratio of the meridional to the azimuthal velocity is $6\%$ in M1 and $8\%$ in M2 at $t=1500\,M$, comparable to or larger than at $t=1000\,M$, so that the tori remain disturbed and accreting while their field decays.

M3 evolves much faster.
The accreted mass exceeds 1\% of $\mathcal{M}_0$ already at $t=229\,M$, the accretion rate peaks at $9.6$ at $t=333\,M$, and by $t=1000\,M$, 43\% of $\mathcal{M}_0$ has been accreted.
The inner part of the torus, at $R\lesssim15$, has then been removed, the field lines near the black hole are straight and vertical, and the remaining gas forms a ring at $R\approx30$ with its density maximum, $0.50$, at $r=33$ (Fig.~\ref{fig:Mmaps}).
The flux through the horizon reaches $11$ at $t=250\,M$ and is still $8.1$ at $t=1000\,M$, while the accretion rate has fallen to $0.05$, so that $\phi_{\rm BH}=35$, an order of magnitude larger than in M1 and M2.
A large flux held at the horizon that halts the inflow is the signature of a magnetically arrested flow~\cite{Narayan:2003by,Tchekhovskoy:2011zx}, and M3 reaches this state within the first $1000\,M$.
The arrested phase lasts until $t\approx1350\,M$: between $t=1050$ and $1350\,M$ the accretion rate averages $0.004$, more than three orders of magnitude below its peak, the flux at the horizon decays from $8.1$ to $1.0$ at $t=1250\,M$, $\phi_{\rm BH}$ stays between 29 and 35, and the gas remains in the ring, whose density maximum is at $r=24$ at $t=1250\,M$.
After $t\approx1350\,M$ the ring drains again: a thin stream of gas falls from the ring to the black hole along the equator (Fig.~\ref{fig:Mmaps}), the accretion rate averages $5.0$ between $t=1400\,M$ and the end of the run, the flux at the horizon rises to $31$ at $t=1500\,M$, its largest value in the run, and the accreted mass rises from 43\% of $\mathcal{M}_0$ at $t=1000\,M$ to 54\% at $t=1500\,M$.
Because 18\% of $\mathcal{M}_0$ has been added by the floors in M3 by $t=1000\,M$, and 23\% by $t=1500\,M$, much of it near the horizon, its accreted mass after $t\approx300\,M$ contains a significant fraction of floor material, and its accretion rates should be read as upper limits on the accretion of torus gas; the growing role of the floors is also why we stopped this run after the second accretion episode.

Two qualifications apply to all three models.
First, the runs are axisymmetric. The fastest-growing wavelength of the magnetorotational instability, $\lambda_{\rm MRI}=2\pi v_{A,\theta}/\Omega$, is $1.6\,M$ and $5.0\,M$ in the initial tori of M1 and M2 and is resolved by a median of 8.5 and 27 cells in $\theta$, above the six to ten cells that are needed to capture its growth~\cite{Hawley:2011tq}.
The instability does develop in these two models.
The poloidal field in the torus, which the winding does not amplify, grows by a factor of 2.2 in M1 and 1.3 in M2 by the latest snapshots, the toroidal field grows to 3.6 and 4.2 times the poloidal field by $t=1000\,M$, and the meridional velocity, which is zero in the initial equilibrium, reaches an rms value of 5\% and 8\% of the azimuthal velocity; the loops and filaments of Fig.~\ref{fig:Mmaps} are the corresponding structures.
By Cowling's theorem~\cite{Cowling1933}, however, an axisymmetric field cannot be maintained by the flow, so that the field amplified by the instability decays instead of reaching the statistically steady state of three-dimensional tori. The decay of the field in M2 after $t\approx1000\,M$, and its onset in M1, are consistent with this; the meridional motions, however, have not decayed by the end of the runs.
In M3, $\lambda_{\rm MRI}=16\,M$ exceeds the half-thickness of the torus, $z_{\max}=11.1$ (Table~\ref{tab:derived}), so that the instability is largely suppressed and the evolution is governed by the large-scale field.
The accretion in M1 and M2 is therefore driven by the transient turbulence together with the wound-up field, and in M3 by the large-scale field itself, and in all three models it represents the response of the torus to the threading Wald field rather than a turbulent steady state; three-dimensional simulations are needed to follow the subsequent evolution.
Second, the accretion rates and fluxes are given in code units, and the value of $\phi_{\rm BH}$ depends on the normalization of the field, so that only its relative values among the three runs are used here.

The contrast with the charged models is the main physical result of this comparison.
A torus of test charges in the fixed Wald field remains in its exact equilibrium for many orbits (Secs.~\ref{sec:resQ1}, \ref{sec:resQ3a} and \ref{sec:resQ3b}), whereas the same torus made of a perfectly conducting plasma threaded by the same field accretes at a rate several thousand times that of the neutral torus already at $\beta_{\rm pl}=1000$ (about $8\times10^3$ times at $t=1500\,M$), and at $\beta_{\rm pl}=10$ loses its inner part within about three orbits, arrests the flow onto the black hole and then accretes in episodes.
The stationary kinetic disks of \citet{Doruchowski:2026bes} therefore describe a regime in which the field acts as a fixed external field; once the plasma can carry the field, the same field drives rapid accretion.

\begin{table*}[t]
\centering
\caption{Diagnostics of the magnetized models at $t=1500\,M$}
\label{tab:M}
\footnotesize
\begin{tabular}{lccccccccccc}
\hline\hline
Run & $\rho_{\max}$ & $r_{\rho\max}$ & $r_{\rm out}$ & $\mathcal{M}/\mathcal{M}_0$ & $\mathcal{M}_{\rm acc}/\mathcal{M}_0$ & $\mathcal{M}_{\rm fl}/\mathcal{M}_0$ & $\beta_{\rm pl,med}$ & $\chi(\beta_{\rm pl}<1)$ & $\Phi_{\rm H}$ & $\langle\dot M\rangle$ & $\phi_{\rm BH}$\\
\hline
N1$^{a}$ & 1.02 & 13.2 & 28.6 & 1.000 & $<10^{-4}$ & $<10^{-4}$ & -- & -- & -- & $3.6\times10^{-5}$ & --\\
M1 & 0.86 & 5.9 & 54.1 & 0.917 & 0.075 & 0.003 & 7.1 & 0.08 & 1.94 & 0.30 & 3.5\\
M2 & 0.42$^{b}$ & 2.1 & 46.6 & 0.682 & 0.300 & 0.030 & 4.9 & 0.19 & 5.54 & 0.83 & 6.1\\
M3 & 2.36$^{b}$ & 2.1 & 33.3 & 0.459 & 0.538 & 0.230 & 2.0 & 0.36 & 30.6 & 2.6 & 19\\
\hline
\end{tabular}
\tablecomments{$\rho_{\max}$ and $r_{\rho\max}$: maximum density outside $r=2$ and its radius; $r_{\rm out}$: equatorial outer edge at $\rho=10^{-3}\rho_{\max}$; $\mathcal{M}/\mathcal{M}_0$: rest mass on the grid inside $r=72\,M$, the inner edge of the absorbing layer, relative to its initial value; $\mathcal{M}_{\rm acc}$: mass accreted through $r=2$; $\mathcal{M}_{\rm fl}$: mass added by the floors; $\beta_{\rm pl,med}$ and $\chi(\beta_{\rm pl}<1)$: median plasma beta and fraction of cells with $\beta_{\rm pl}<1$ over $\rho>0.1\rho_{\max}$; $\Phi_{\rm H}$: magnetic flux through one hemisphere of the horizon; $\langle\dot M\rangle$: accretion rate through $r=2$ averaged over $1475\le t\le1525\,M$; $\phi_{\rm BH}=\Phi_{\rm H}/\langle\dot M\rangle^{1/2}$. All in code units. The runs were stopped at $t=1685$, $1621$ and $1515\,M$. $^{a}$: unmagnetized reference at $t=1500\,M$ (Sec.~\ref{sec:resN1}). $^{b}$: in the accretion flow at the inner edge.}
\end{table*}

\section{Conclusions}\label{sec:conclusions}

We have constructed the exact fluid counterpart of the Vlasov disks of \citet{Doruchowski:2026bes} and evolved it, together with its neutral and magnetized analogs, in general relativity.
A perfect fluid with uniform specific charge, zero conductivity and the canonical energy and angular momentum of the particles is in equilibrium in the Wald field with the enthalpy $h=\sqrt{1+\zeta^2}$, for any barotropic equation of state.
Its boundary, cusp, surface of rotation reversal and open configurations coincide with those of the kinetic disk, and its angular velocity differs from the kinetic one by 0.4--1.2\% for the neutral and weakly coupled disks, by 4--5\% for the strongly coupled disks and by 32\% for the open disk.
The interiors differ, as they must for a single-velocity fluid with isotropic pressure, but the solution provides an exact and analytic starting point for time-dependent simulations of the kinetic configurations.

For weak coupling, $|\beta|=0.01$, the charged tori remain in equilibrium in axisymmetry.
Q1, the counterpart of Fig.~1 of \citet{Doruchowski:2026bes}, keeps 99.8\% of its rest mass inside the volume of the initial torus for 8.6 orbital periods, and Q1r, with the opposite sign of the coupling, deviates from its exact state by $2\times10^{-3}$ of the canonical angular momentum after 11.2 orbits.
Without the Lorentz force the same torus has no equilibrium and 79\% of its mass crosses the horizon within $150\,M$, less than half an orbit, so that the equilibrium of the charged torus rests on the force and the fluid model captures its dynamical role.
The marginal torus Q2 overflows its cusp intermittently and loses about ten times less mass than its neutral counterpart at the standard resolution and two times less at half the resolution.
Because the overflow of both tori is driven by numerical viscosity, this result is qualitative, but at both resolutions the charged torus overflows less than the neutral one.

For strong coupling, $|\beta|\ge0.5$, the canonical angular momentum is carried mainly by the vector potential, whose contribution varies across the torus by a large fraction of $\lz$ or by more than $\lz$ itself, and the discretization of the azimuthal torque becomes decisive.
When the torque is added in the source step and the azimuthal velocity is reconstructed, the residuals of the two updates accumulate and the torus spreads: in Q3a the spread of the canonical angular momentum reaches $2.3\times10^{-2}$ and $6.7\times10^{-3}$ of $\lz$ after $125\,M$ on the grids with $1536\times512$ and $3072\times1024$ cells, an effective order of convergence of 1.5--1.9.
When the code transports the canonical angular momentum in conservation form, with the torque computed from the same mass fluxes as the flux update, the error on the $1536\times512$ grid is $1.4\times10^{-6}\lz$, four orders of magnitude below that of the original formulation on the same grid and more than three orders below that of the original formulation on the grid with four times as many cells.
For codes that add external electromagnetic forces to the equations of hydrodynamics, this is the main numerical lesson of the present work: a strong torque must be balanced against the transport of momentum in the same conservative update.
With this formulation the hot torus Q3b, with $h_{\max}=3.7$ and Lorentz factors up to 12 in its exact state, remains in equilibrium for 6.6 orbits with errors of order $10^{-3}$ that come from the limits on the Lorentz factor in its ultra-relativistic surface layer, and the open disk Q4 remains in equilibrium for 2.3 orbits while its column keeps its position and width; the slow loss of mass from the column occurs at the outer boundary of the grid and is not an escape of fluid along the field lines.
The adaptive run of Q3a places the finest cells at the edges and surfaces of the torus and reaches an accuracy between those of the uniform grids at the two finest levels with one fifth of the cells and about one fifth of the computing time of the finest uniform grid.

The magnetized tori show the opposite behavior.
When the torus of N1 is made of a perfectly conducting plasma threaded by the Wald field, the field is wound up by the differential rotation, the magnetorotational instability develops where it is resolved, and by $t=1000\,M$ the torus accretes at $4\times10^3$ and $4\times10^4$ times the rate of the neutral torus for $\beta_{\rm pl}=1000$ and $100$.
For $\beta_{\rm pl}=10$ the torus loses its inner part within about three orbits, accumulates a large magnetic flux at the horizon that halts the inflow, as in a magnetically arrested flow, and then accretes in episodes.
The same external field that holds a torus of test charges in a long-lived equilibrium therefore drives rapid accretion once the plasma can carry it.
The stationary kinetic disks describe a population that is decoupled from the bulk plasma, such as charged dust or energetic particles in the magnetosphere, rather than the main accretion flow, and they are self-consistent only where the self-field of the charges is small, that is, in a tenuous and magnetically dominated environment [Eq.~(\ref{eq:selffield})].

The present results are subject to three limitations.
First, all runs are axisymmetric, and the charged tori, which lie exactly on the Newtonian stability boundary for axisymmetric perturbations, are expected to be unstable to nonaxisymmetric modes~\cite{Papaloizou1984,Schroven:2024eco}; for the magnetized tori, axisymmetry also prevents the field from being sustained by the turbulence.
Second, the charged models treat the gas as test charges in a fixed external field, without self-field and without conductivity.
Third, the fluid closure replaces the anisotropic momentum distribution of the kinetic disks by an isotropic pressure, and the kinetic disks with a single energy or a general distribution function have no single-fluid counterpart.
Three-dimensional simulations of the charged and magnetized tori, the inclusion of the self-field and self-gravity of the charged gas~\cite{Tlemissov:2026dyr,Doruchowski:2026sjm} and of a finite conductivity, and a direct comparison with particle-in-cell simulations of the same configurations~\cite{Mehlhaff:2026hic} are the natural extensions of this work.
 
\begin{acknowledgments}
All numerical simulations were performed using the Phoenix High Performance Computing facility at the American University of the Middle East (AUM), Kuwait.
\end{acknowledgments}

\section*{Data Availability}
The data underlying this article will be shared on reasonable request to the corresponding author. The \mucur\ codes (meridional, equatorial, three-dimensional and adaptive-mesh) are described on the author's web page, \url{https://www.orhandonmez.com}, and are available from the author on request.

\clearpage
\appendix

\section{The Wald field in Boyer--Lindquist and Kerr--Schild coordinates}\label{app:wald}

With $Z=2r/\Sigma$, the potential~(\ref{eq:wald}) reads, in BL and KS coordinates alike,
\begin{align}
A_t&=\frac{aB_0}{2}\left(2Z-2-Z\sin^2\theta\right),\label{eq:At}\\
A_\phi&=\frac{B_0}{2}\sin^2\theta\left[r^2+a^2-a^2Z\left(1+\cos^2\theta\right)\right],\label{eq:Aphi}
\end{align}
which is Eq.~(50) of Ref.~\cite{Doruchowski:2026bes} for an uncharged black hole; $A_t\to-aB_0$ and $A_\phi\to\tfrac12B_0r^2\sin^2\theta$ at infinity.
Under the coordinate change of Sec.~\ref{sec:ks} the one-form $A=A_t\,\dd t+A_\phi\,\dd\phi$ acquires, in KS coordinates, the radial component
\begin{equation}
A_r^{\rm KS}=-\frac{2r\,A_t+a\,A_\phi}{\Delta}=\frac{aB_0}{2}\left[2Z-(1+Z)\sin^2\theta\right],
\label{eq:Ar}
\end{equation}
which is regular at the horizon.
The nonzero components of $F_{\mu\nu}$ in KS coordinates are $F_{tr}=-\partial_rA_t$, $F_{t\theta}=-\partial_\theta A_t$, $F_{r\theta}=-\partial_\theta A_r$, $F_{r\phi}=\partial_rA_\phi$ and $F_{\theta\phi}=\partial_\theta A_\phi$.
In the code only the products $(q/m)A_\mu$ are needed, and they depend on the field only through $\beta$: $(q/m)A_\mu=2\beta\,A_\mu/B_0$ for $M=1$.

\section{Effective potential, edges, cusp and open disks}\label{app:pot}

Equation~(\ref{eq:zeta}) factorizes as $\zeta^2=-g^{tt}(E-V_+)(E-V_-)$ [Eq.~(66) of Ref.~\cite{Doruchowski:2026bes}], with $V_+-V_-=-2\sqrt{V_0}/g^{tt}>0$ outside the horizon.
For a given $\lz$ the disk occupies the connected part of $\{\wplus(\lz;r,\theta)\le\emax\}$ that is not connected to the horizon.
On the equator, $\partial_r\wplus=0$ has a maximum (the cusp, at $r_{\rm cusp}$ with energy $\varepsilon_{\rm cusp}$) and a minimum, the center of the potential well (at $r_{\rm ctr}$ with energy $\varepsilon_{\min}$), when $\lz$ is large enough.
A closed disk exists for $\varepsilon_{\min}<\emax<\min(\varepsilon_{\rm cusp},\varepsilon_{\rm escape})$ and fills its critical surface at $\emax=\varepsilon_{\rm cusp}$.
The edges $r_{\rm in}$ and $r_{\rm out}$ are the equatorial roots of $\wplus=\emax$ on either side of $r_{\rm ctr}$.
Along the field lines ($z=r\cos\theta\to\infty$ at fixed $R=r\sin\theta$),
\begin{equation}
w_\infty(R)=2a\beta+\sqrt{1+R^2\beta^2-2\beta\lz+\lz^2/R^2},
\end{equation}
which has its minimum at $R_0=|\lz/\beta|^{1/2}$, with $\varepsilon_{\rm escape}=2a\beta+1$ for $\beta\lz>0$ and $2a\beta+\sqrt{1-4\beta\lz}$ for $\beta\lz<0$ [Eqs.~(73) and (74) of Ref.~\cite{Doruchowski:2026bes}].
For $\emax>\varepsilon_{\rm escape}$ the disk is open along the axis (model Q4).
All values in Table~\ref{tab:derived} were computed from these relations on fine grids; the edges, cusp and reversal radius are accurate to better than $10^{-3}M$.

\section{The exact stationary charged-fluid torus}\label{app:fluid}

For the fluid of Eq.~(\ref{eq:charged}) with a barotropic equation of state ($\dd h/h=\dd p/\rho h$) and uniform $q/m$, the projection of the equation of motion orthogonal to $u^\mu$ is
\begin{equation}
h\,u^\nu\nabla_\nu u_\mu+\partial_\mu h+u_\mu u^\nu\partial_\nu h=\frac{q}{m}F_{\mu\nu}u^\nu .
\end{equation}
Because $u^\nu\nabla_\nu(hu_\mu)=h\,u^\nu\nabla_\nu u_\mu+u_\mu u^\nu\partial_\nu h$ and $u^\nu\nabla_\mu(hu_\nu)=-\partial_\mu h$, the left-hand side equals $u^\nu[\nabla_\nu(hu_\mu)-\nabla_\mu(hu_\nu)]$, and moving the force to the left with $F_{\mu\nu}=\partial_\mu A_\nu-\partial_\nu A_\mu$ gives Eq.~(\ref{eq:carter}).
For $u^\mu=u^t(1,0,0,\Omega)$ and fields independent of $t$ and $\phi$, $u^\nu\partial_\nu\pi_\mu=0$, and the remaining condition is
\begin{equation}
\partial_i\pi_t+\Omega\,\partial_i\pi_\phi=0,\qquad i=r,\theta .
\end{equation}
For a general rotation law this is an integrability condition on $\Omega$ (cf.\ Refs.~\cite{Kovar:2011uh,Trova:2018bsf,Tlemissov:2026dyr}).
It is satisfied for any $\Omega$ if $\pi_t=-\emax$ and $\pi_\phi=M\lz$ are constant, which is Eq.~(\ref{eq:canon}).
With $X\equiv\emax+\tfrac{q}{m}A_t$ and $Y\equiv M\lz-\tfrac{q}{m}A_\phi$ we have $u_t=-X/h$ and $u_\phi=Y/h$, and the normalization $g^{tt}u_t^2+2g^{t\phi}u_tu_\phi+g^{\phi\phi}u_\phi^2=-1$ gives
\begin{equation}
h^2=-g^{tt}X^2+2g^{t\phi}XY-g^{\phi\phi}Y^2=1+\zeta^2(\emax,\lz),
\end{equation}
and
\begin{equation}
\Omega_{\rm fl}=\frac{u^\phi}{u^t}=\frac{-g^{t\phi}X+g^{\phi\phi}Y}{-g^{tt}X+g^{t\phi}Y},
\label{eq:Omfl}
\end{equation}
which is independent of $h$ and of the equation of state.
For $\beta=0$, $hu_t=-\emax$ and $u_\phi/u_t=-M\lz/\emax$, i.e., the constant-$\ell$ torus of Refs.~\cite{Abramowicz1978,Kozlowski1978} with $\ell=M\lz/\emax$.

\section{Kinetic versus fluid moments}\label{app:moments}

Equations~(\ref{eq:Jt})--(\ref{eq:Jphi}) can be written as
\begin{equation}
\begin{split}
J_\mu&=\mathcal{P}\,(\emax-\wplus)\left(-\bar X,\,0,\,0,\,Y\right),\\
\bar X&\equiv\bar\varepsilon+\frac{q}{m}A_t,\qquad \bar\varepsilon\equiv\tfrac12(\emax+\wplus),
\end{split}
\end{equation}
while for the fluid $\rho u_\mu=(\rho/h)(-X,0,0,Y)$ with $X=\emax+\tfrac{q}{m}A_t$.
The two currents therefore have the same structure: the kinetic one is evaluated at the mean energy $\bar\varepsilon$ of the particles at that point, the fluid one at the maximal energy $\emax$.
This leads to three exact relations.
First, the kinetic angular velocity $\Omega_{\rm kin}=J^\phi/J^t$ is given by Eq.~(\ref{eq:Omfl}) with $X$ replaced by $\bar X$; since $\wplus=\emax$ on the boundary, $\Omega_{\rm kin}=\Omega_{\rm fl}$ there, whereas inside the disk $\bar\varepsilon<\emax$ and the two differ by the amounts listed in Table~\ref{tab:derived}.
Second, the kinetic number density is $n_{\rm kin}=\sqrt{-J_\mu J^\mu}=\mathcal{P}\,(\emax-\wplus)\sqrt{1+\zeta^2(\bar\varepsilon,\lz)}$.
Third, near the boundary $\zeta^2(\emax)=-g^{tt}(\emax-\wplus)(\emax-w_-)\propto(\emax-\wplus)$, so that $h-1\propto(\emax-\wplus)$ and, for a polytrope, $\rho\propto(\emax-\wplus)^{1/(\Gamma-1)}$.
The first two relations agree with a direct evaluation of Eqs.~(\ref{eq:Jt})--(\ref{eq:Jphi}) to $10^{-14}$, and the third accounts for the steeper kinetic profiles near the inner edge in Fig.~\ref{fig:kinfl}.
In both descriptions the rotation reversal lies on the surface $Y=0$.

\section{Kerr--Schild initial data and force source terms}\label{app:ks}

For a circular flow, $u^r_{\rm BL}=0$ and therefore $u^r_{\rm KS}=0$, $u^t_{\rm KS}=u^t_{\rm BL}$ and $u^\phi_{\rm KS}=u^\phi_{\rm BL}$, with $u^t=g^{tt}u_t+g^{t\phi}u_\phi$ and $u^\phi=g^{t\phi}u_t+g^{\phi\phi}u_\phi$ (BL inverse metric).
The code velocity is $v^i=u^i/W+\beta^i/\alpha$ with $W=\alpha u^t$, so that
\begin{equation}
v^r=\frac{Z}{\sqrt{1+Z}},\qquad v^\theta=0,\qquad v^\phi=\frac{u^\phi}{\alpha u^t}.
\end{equation}
The nonzero $v^r$ is the KS shift: the gas is at rest in $r$, but it moves relative to the normal observers, who fall inward.

The KS components of the force density $f_\mu=(q/m)\rho F_{\mu\nu}u^\nu$ are
\begin{equation}
\begin{split}
f_t&=\rho\left(F_{tr}u^r+F_{t\theta}u^\theta\right),\\
f_r&=\rho\left(-F_{tr}u^t+F_{r\theta}u^\theta+F_{r\phi}u^\phi\right),\\
f_\theta&=\rho\left(-F_{t\theta}u^t-F_{r\theta}u^r+F_{\theta\phi}u^\phi\right),\\
f_\phi&=\rho\left(-F_{r\phi}u^r-F_{\theta\phi}u^\theta\right),
\end{split}
\end{equation}
where $F$ is built from $(q/m)A_\mu$.
They enter the sources as in Eq.~(\ref{eq:forcesrc}); with $g^{tt}=-1/\alpha^2$ and $g^{ti}=\beta^i/\alpha^2$, $\alpha^2\sqrt{\gamma}f^t=\sqrt{\gamma}(-f_t+\beta^if_i)$.
The force is added after the step that sets the geometric azimuthal source to zero, so that the physical torque $f_\phi$ is retained.
It is evaluated in both stages of each of the two source half-steps that bracket the flux update, from the primitive variables of that stage.
For the exact torus the force balances $\rho h\,u^\nu\nabla_\nu u_i+\partial_ip$ up to the truncation error of the differences used to evaluate it, which falls as the square of the step (Sec.~\ref{sec:fluid}), and $u^\mu f_\mu$ vanishes to $10^{-17}$.

\section{Adaptive mesh refinement: model Q3a on an adaptive grid}\label{app:amr}

\begin{figure*}[p]
\centering
\includegraphics[width=0.85\textwidth]{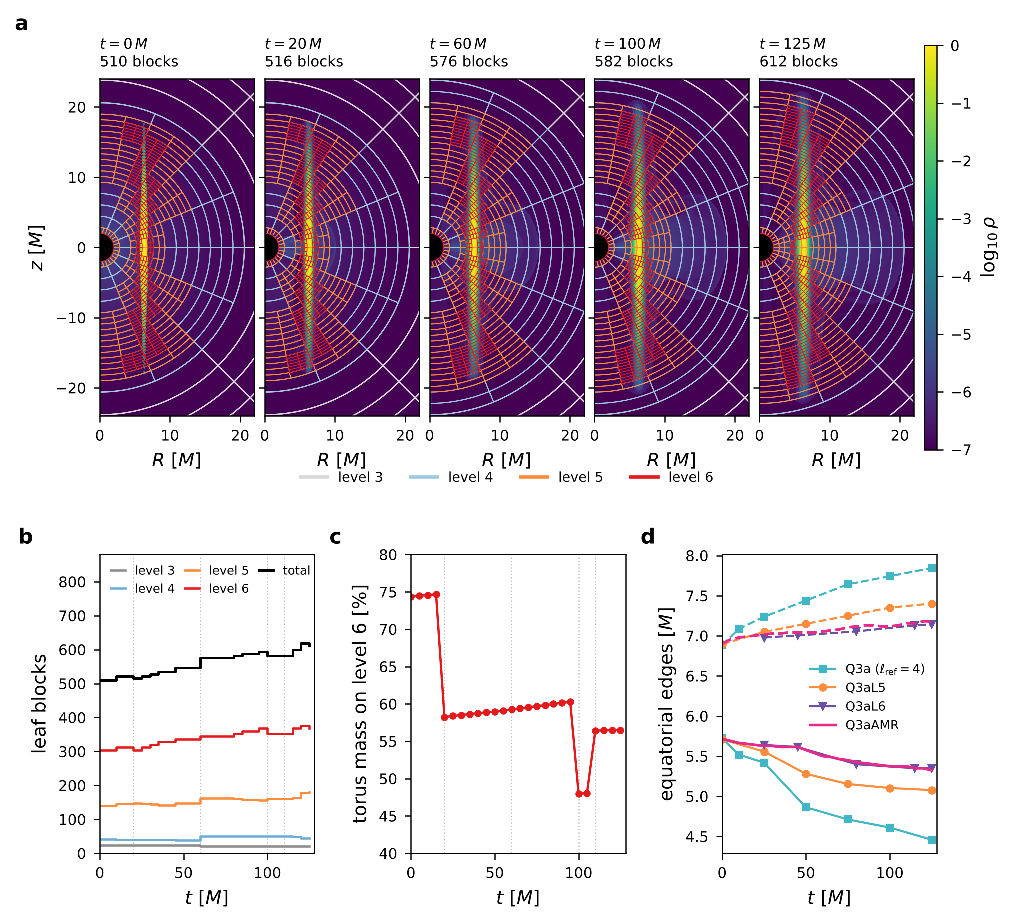}
\caption{Model Q3a on an adaptive grid (Q3aAMR, levels 3--6). (a) Logarithm of the density at $t=0$, $20$, $60$, $100$ and $125\,M$, with the outline of each leaf block of $32\times32$ cells colored by its refinement level and the number of leaf blocks above each panel. (b) Number of leaf blocks on each level and in total. (c) Share of the rest mass of the torus ($\rho>10^{-3}\rho_{\max}$) in level-6 blocks. The dotted lines in (b) and (c) mark the outputs after which blocks in the torus or at the ends of the column changed level. (d) Equatorial inner (solid) and outer (dashed) edges at $\rho=10^{-3}\rho_{\max}$ for Q3aAMR and the uniform runs at $\ell_{\rm ref}=4$, $5$ and $6$.}
\label{fig:amr}
\end{figure*}

\begin{figure*}[p]
\centering
\includegraphics[width=0.85\textwidth]{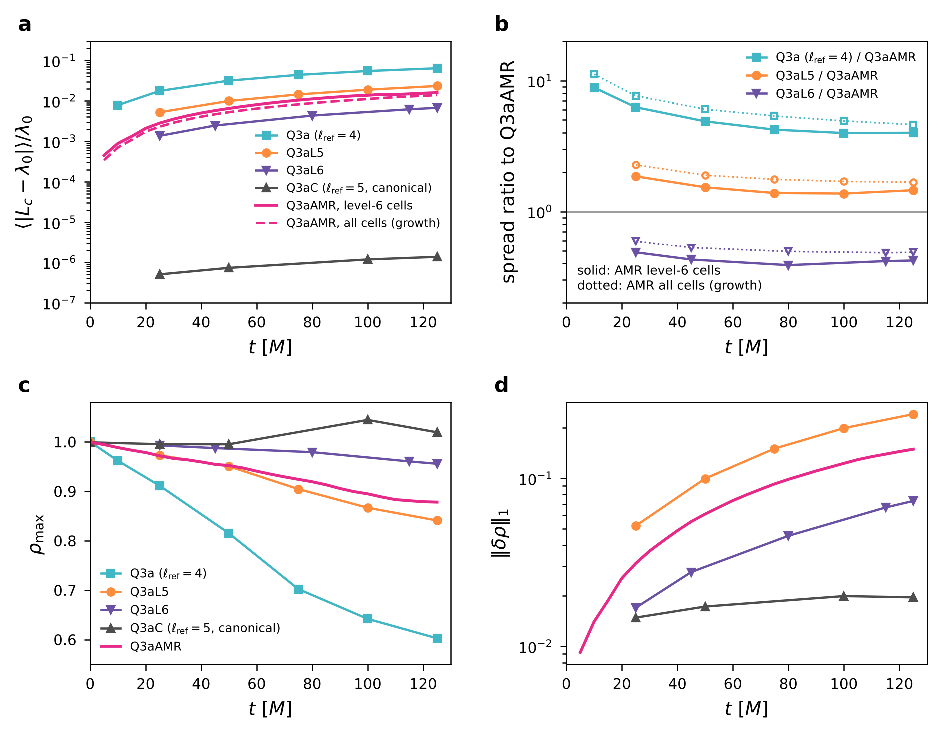}
\caption{Q3aAMR compared with the uniform runs of the Q3a series. (a) Density-weighted spread of the canonical angular momentum relative to $\lz$ over $\rho>10^{-3}\rho_{\max}$ for the uniform runs at $\ell_{\rm ref}=4$, $5$ and $6$ (original formulation) and at $\ell_{\rm ref}=5$ with the canonical formulation, and for Q3aAMR over its level-6 cells (solid) and over all cells after subtraction of the value at $t=0$ (dashed; see text). (b) Spread of each uniform run with the original formulation divided by that of Q3aAMR at the same time, for the level-6 cells (solid) and for the growth over all cells (dotted). (c) Maximum density. (d) Density error $\|\delta\rho\|_1$ with respect to the exact torus.}
\label{fig:amrcmp}
\end{figure*}

All results in the main text were obtained on uniform grids.
Because \mucur\ distributes the grid with \textsc{paramesh}, which supports block-structured adaptive refinement~\cite{MacNeice2000}, we also evolved model Q3a on an adaptive grid (run Q3aAMR in Table~\ref{tab:grid}) and compared it with the uniform runs of the Q3a series.
Q3a was chosen because, with the original formulation of the azimuthal torque, its departure from equilibrium is set mainly by the resolution (Sec.~\ref{sec:resQ3a}), so that any gain in accuracy from the refinement can be measured directly.
Q3aAMR uses the original formulation, the initial state and parameters of Q3a, and the domain of Q3aL6.

The grid is built from blocks of $32\times32$ cells.
The coarsest level, $\ell_{\rm ref}=3$, has $384\times128$ cells, and each further level halves $\Delta r$ and $\Delta\theta$, so that the finest level, $\ell_{\rm ref}=6$, has the spacing of Q3aL6 ($\Delta r=0.013\,M$, $\Delta\theta=0.18^\circ$); all levels are advanced with the same time step.
Every 20 time steps each leaf block is tested with the error estimator of \citet{Lohner1987}, evaluated in each direction as
\begin{equation}
\xi=\frac{|\psi_{i+1}-2\psi_i+\psi_{i-1}|}{|\psi_{i+1}-\psi_i|+|\psi_i-\psi_{i-1}|+\epsilon_{\rm L}\,\bar\psi_i},
\end{equation}
where $\psi_i$ is the density or the pressure in cell $i$, $\bar\psi_i=|\psi_{i+1}|+2|\psi_i|+|\psi_{i-1}|$ and $\epsilon_{\rm L}=10^{-2}$.
A block is refined if the largest $\xi$ in it exceeds $0.8$ and its largest density is at least $10^{-4}$, and it is marked for coarsening if the largest $\xi$ is below $0.2$ or its largest density is below $10^{-4}$.
Blocks that touch the inner boundary are always kept at the finest level.
\textsc{paramesh} coarsens four sibling blocks only when all four are marked, and it keeps neighboring blocks within one level of each other.
At a jump in level the flux through the face of the coarse block is replaced by the sum of the fluxes through the two adjacent faces of the fine blocks, so that rest mass, energy and momentum are conserved to round-off across the jump.
The snapshots are written on the finest level, with the coarser blocks interpolated onto it.

The refinement criteria built the initial grid in three passes, in which only the pressure test and the inner-boundary rule refined blocks.
The resulting grid has 510 leaf blocks, of which 24, 42, 140 and 304 are on levels 3 to 6; it contains $5.2\times10^5$ cells, or 17\% of the $3072\times1024$ cells of Q3aL6.
Level 6 covers the inner and outer edges and the surfaces of the torus, where the density falls by several orders of magnitude over a few cells, and the smooth core of the torus, which contains the density maximum ($6.05\le r\le6.86$, $|\theta-\pi/2|\le0.20$), remains on level 5, because there the second differences are small compared with the first (Fig.~\ref{fig:amr}a).
At $t=0$, 74\% of the rest mass of the torus ($\rho>10^{-3}\rho_{\max}$) lies in level-6 blocks.
The atmosphere is covered by levels 3 to 5, and by level 6 only next to the torus and along the inner boundary.

We followed Q3aAMR to $t=125\,M$, the end time of the uniform runs at $\ell_{\rm ref}=5$ and $6$, with an output every $5\,M$.
At each test about 300 blocks are marked for coarsening, but \textsc{paramesh} removes almost none of them, because nearly every marked block either has a sibling that is not marked or would then border a block two levels finer.
The grid therefore changes only a few times, and the number of leaf blocks grows from 510 to 612 (Fig.~\ref{fig:amr}b).
Between $t=5$ and $10\,M$ the pressure test adds level-6 blocks at the edges of the torus.
Between $t=15$ and $20\,M$ eight level-6 blocks, which cover the smooth body of the torus at $6.86\le r\le7.67$ and $22^\circ$--$34^\circ$ above and below the equator, are coarsened to level 5, and the share of the torus mass in level-6 blocks falls from 75\% to 58\% (Fig.~\ref{fig:amr}c).
Between $t=55$ and $60\,M$, and again between $115$ and $120\,M$, the refinement follows the ends of the column, which extend slowly along the field lines: level-6 blocks are added near the axis at $18.2\le r\le19.0$ and $19.8\le r\le20.6$, and the blocks around them are refined from levels 3 and 4 to levels 4 and 5 out to $r=23.8$ (Fig.~\ref{fig:amr}a).
Between $t=95$ and $100\,M$ sixteen level-6 blocks between $r=5.24$ and $8.47$ and within $45^\circ$ of the equator are coarsened into four level-5 blocks, and the share falls to 48\%.
Between $t=105$ and $110\,M$ eight level-6 blocks are added at the outer edge of the torus ($7.67\le r\le8.47$) and eight blocks at $6.86\le r\le7.67$ within $11^\circ$ of the equator are coarsened, so that the share returns to 56\%, where it stays until $t=125\,M$.
At $t=125\,M$ the grid has 612 leaf blocks, of which 20, 44, 180 and 368 are on levels 3 to 6, and $6.3\times10^5$ cells.

Because the snapshots are written on the finest level, the level-5 core is interpolated in every snapshot.
At $t=0$ this gives a spread of the canonical angular momentum (Sec.~\ref{sec:diag}) of $\langle|L_c-M\lz|\rangle/\lz=5.1\times10^{-4}$ over all cells, which is an artifact of the output; over the level-6 cells alone the spread is $5.8\times10^{-8}$, as on the uniform grids.
We therefore compare the spread over the level-6 cells with that of the uniform runs, and confirm it with the growth of the spread over all cells (Fig.~\ref{fig:amrcmp}a).
Over the level-6 cells the spread is $8.9\times10^{-4}$ at $t=10\,M$, $2.8\times10^{-3}$ at $t=25\,M$, $5.8\times10^{-3}$ at $t=45\,M$ and $1.6\times10^{-2}$ at $t=125\,M$; its growth over all cells is $7.0\times10^{-4}$, $2.3\times10^{-3}$, $4.7\times10^{-3}$ and $1.4\times10^{-2}$ at the same times.
The uniform runs give $1.8\times10^{-2}$, $5.2\times10^{-3}$ and $1.4\times10^{-3}$ at $\ell_{\rm ref}=4$, $5$ and $6$ at $t=25\,M$, $2.5\times10^{-3}$ for Q3aL6 at $t=45\,M$, and $6.4\times10^{-2}$, $2.3\times10^{-2}$ and $6.7\times10^{-3}$ at $\ell_{\rm ref}=4$, $5$ and $6$ at $t=125\,M$.
Q3aAMR therefore lies between the uniform runs at $\ell_{\rm ref}=5$ and $\ell_{\rm ref}=6$ throughout (Fig.~\ref{fig:amrcmp}b).
Its spread is smaller than in Q3aL5 by a factor of 1.9--2.3 at $t=25\,M$ and 1.5--1.7 at $t=125\,M$, where the first number refers to the level-6 cells and the second to the growth over all cells, and smaller than in Q3a at $\ell_{\rm ref}=4$ by a factor of 6.3--7.7 at $t=25\,M$ and 4.0--4.6 at $t=125\,M$.
It is larger than in Q3aL6 by a factor of 1.7--2.1 at $t=25\,M$ and 2.1--2.4 at $t=125\,M$, and by 1.7--2.6 over the whole run.
Between the uniform grids the spread falls by a factor of 3.4 from $\ell_{\rm ref}=4$ to $\ell_{\rm ref}=5$ and 3.8 from $\ell_{\rm ref}=5$ to $\ell_{\rm ref}=6$ at $t=25\,M$, and by 2.7 and 3.5 at $t=125\,M$.

The gain depends on how much of the torus lies on level 6.
During the first $15\,M$, when three quarters of the torus mass is on level 6, the spread over all cells grows by $7.3\times10^{-5}\lz$ per unit time, 1.3 times the rate of Q3aL6 ($5.4\times10^{-5}\lz$ between $t=0$ and $125\,M$).
After the coarsening at $t\approx20\,M$ it grows by $1.2\times10^{-4}\lz$ per unit time between $t=20$ and $125\,M$, about two thirds of the rate of Q3aL5 ($1.8\times10^{-4}\lz$ between $t=25$ and $125\,M$) and 2.2 times that of Q3aL6, so that the advantage over Q3aL5 decreases with time.
The spread over the level-6 cells changes abruptly when blocks in the torus change level, as between $t=95$ and $110\,M$, because the set of cells over which it is evaluated changes; the growth over all cells is not affected.
A coarsening threshold that keeps the body of the torus on the finest level would avoid this loss.

The density error, the density maximum and the edges show the same ordering (Figs.~\ref{fig:amr}d and~\ref{fig:amrcmp}c,d).
At $t=125\,M$ Q3aAMR has $\|\delta\rho\|_1=0.149$, $\rho_{\max}=0.878$, equatorial edges at $r_{\rm in}=5.32$ and $r_{\rm out}=7.18$, and 98.5\% of the rest mass inside the volume of the initial torus, compared with $0.240$, $0.841$, $5.08$, $7.40$ and 95.8\% for Q3aL5 and $0.073$, $0.956$, $5.35$, $7.14$ and 99.0\% for Q3aL6 (Table~\ref{tab:Q3a}).
At $t=45\,M$ the corresponding values are $0.055$, $0.954$, $5.61$, $7.04$ and 99.6\% for Q3aAMR and $0.028$, $0.987$, $5.61$, $7.00$ and 99.7\% for Q3aL6.
The density maximum, which lies in the level-5 core, follows Q3aL5 closely until $t\approx50\,M$ ($0.952$ and $0.950$) and falls more slowly afterwards ($0.895$ and $0.867$ at $t=100\,M$).
The rest mass on the grid changes by at most $2.2\times10^{-6}$ of its initial value, the primitive-variable recovery never failed, and the limit on the Lorentz factor was applied once.
A low-density inflow ($\rho\approx10^{-5}$) on the equator between the inner boundary and $r\approx2.7\,M$, in which the Lorentz factor reaches 5, carries a negligible mass; the same inflow, with $W\le4.6$, is present in Q3aL5, but not in Q3a at $\ell_{\rm ref}=4$.
As in Q3aL5, the outer atmosphere beyond $r\approx25\,M$ begins to drain from $t\approx35\,M$ and is held at the density floor, far from the torus.

Because all levels are advanced with the time step of level 6, Q3aAMR needed 91\,099 steps to reach $t=125\,M$, about as many as Q3aL6 (92\,874; Q3aL5 needed 45\,066).
With $5.2$--$6.3\times10^5$ cells, 17--20\% of the $3.15\times10^6$ cells of Q3aL6, it performed $5.2\times10^{10}$ cell updates, compared with $3.5\times10^{10}$ for Q3aL5 and $2.9\times10^{11}$ for Q3aL6.
All runs of the series used 8 MPI processes on nodes of the same cluster.
Between $t=25$ and $45\,M$, Q3aAMR took 10.9\,h of wall-clock time and Q3aL6 63.1\,h, 5.8 times longer.
The cost per cell update was the same in both runs, 4.7--4.8\,$\mu$s, so that the adaptive grid adds no measurable overhead and the gain follows the reduction of the number of cells.
Q3aAMR reached $t=125\,M$ in 92\,h; after $t\approx65\,M$ its cost per cell update rose to 8--9\,$\mu$s, while the number of cells and the number of time steps per unit time changed little, which points to a slowdown of the computing node rather than of the run, and at the earlier cost the run would have taken about 68\,h.
Q3aL6 took 358\,h from $t=25$ to $125\,M$, at a mean cost of $5.5\,\mu$s per cell update ($4.7$--$5.8\,\mu$s between outputs); at the cost of its interval from $t=25$ to $45\,M$, the run from $t=0$ to $125\,M$ corresponds to about 380\,h, 5.6 times the 68\,h of Q3aAMR at the same cost.
With about one fifth of the cells and cell updates of Q3aL6, the adaptive grid places the finest spacing at the edges and surfaces of the torus, where the departure from equilibrium is generated, follows the edges and the ends of the column as they move, and reduces the error of the original formulation to a level between those of the uniform grids at $\ell_{\rm ref}=5$ and $\ell_{\rm ref}=6$.
It does not change the conclusion of Sec.~\ref{sec:resQ3a}: the remaining error is three to four orders of magnitude larger than with the canonical formulation on the uniform grid at $\ell_{\rm ref}=5$.

\section{Physical units}\label{app:scales}

In Gaussian units $\beta=qB_0r_g/(2mc^2)$ with $r_g=GM/c^2=1.477\times10^5(M/M_\odot)$\,cm, which gives Eq.~(\ref{eq:Bscale}); Table~\ref{tab:scales} lists representative values.
The gyroradius of a particle with perpendicular four-velocity $u_\perp$ in the asymptotic field is $r_L=mc^2u_\perp/(qB_0)=u_\perp\,r_g/(2\beta)$.
For the self-field estimate~(\ref{eq:selffield}), Gauss's law over a region of size $\sim r$ with charge density $(q/m)\rho$ gives $\mathcal{E}_{\rm self}\sim4\pi(q/m)\rho\,r$; eliminating $q/m=2\beta c^2/(B_0r_g)$ gives $\mathcal{E}_{\rm self}/B_0\sim2\beta\,(r/r_g)\,(4\pi\rho c^2/B_0^2)$.

\begin{table}[h]
\centering
\caption{The coupling $\beta=qB_0M/2m$ in physical units}
\label{tab:scales}
\footnotesize
\begin{tabular}{p{4.3cm}p{3.4cm}}
\hline\hline
Quantity & Value\\
\hline
$B_0$ for $\beta=1$, protons & $42.4\,(M_\odot/M)$\,G; $6.5\times10^{-9}$\,G for M87$^*$\\
$B_0$ for $\beta=1$, electrons & $2.3\times10^{-2}\,(M_\odot/M)$\,G; $3.6\times10^{-12}$\,G for M87$^*$\\
$\beta$ of protons, M87$^*$, $B=1$--$30$\,G & $1.5\times10^{8}$--$4.6\times10^{9}$\\
$\beta$ of electrons, M87$^*$, $B=1$--$30$\,G & $2.8\times10^{11}$--$8.5\times10^{12}$\\
$q/m$ for $\beta=0.01$--$1$ ($e/m_p$), M87$^*$, $B=1$--$30$\,G & $2\times10^{-12}$--$6.5\times10^{-9}$\\
Self-consistency of the fixed field at $r\sim10\,M$ & $\sigma_0\gtrsim20\beta$\\
\hline
\end{tabular}
\tablecomments{The M87$^*$ mass is from \citet{EventHorizonTelescope:2019ggy} and the field range from \citet{EventHorizonTelescope:2021srq}.}
\end{table}

\bibliography{references}

\end{document}